\documentclass[a4paper,10pt]{article}
\pdfoutput=1 
\usepackage{jheppub} 
\usepackage{float}
\usepackage{color}
\usepackage[dvipsnames]{xcolor}
\usepackage{newlfont}
\usepackage{graphicx}
\usepackage{amssymb}
\usepackage{amsmath}
\usepackage{float}
\usepackage{amsfonts}
\usepackage{tablefootnote}

\usepackage{booktabs}
\usepackage{longtable}
\usepackage{array}
\usepackage{makecell}
\usepackage{xcolor}
\usepackage{colortbl}
\usepackage{multirow}
\usepackage{tabularx}
\usepackage{hyperref}
\usepackage{caption}

\newcolumntype{C}[1]{>{\centering\arraybackslash}m{#1}}
\newcolumntype{L}[1]{>{\raggedright\arraybackslash}m{#1}}
\newcolumntype{R}[1]{>{\raggedleft\arraybackslash}m{#1}}
 
\definecolor{blockgray}{RGB}{220,225,232}
\definecolor{rowgray}{RGB}{245,246,248}

\renewcommand{\arraystretch}{1.0}

\usepackage{bm}
\usepackage{verbatim}
\usepackage[latin1]{inputenc}
\usepackage{bbm}
\usepackage{multirow}
\usepackage[thinlines]{easytable}
\usepackage{braket}
\usepackage{amsthm}
\usepackage{bbold}
\usepackage{mathrsfs}
\usepackage[varg]{txfonts} 
\usepackage{amsfonts}

\hypersetup{linkcolor=red,          
	citecolor=teal,        
	filecolor=magenta,      
	urlcolor=teal}    

\newcommand{\ba}{\begin{array}}
\newcommand{\ea}{\end{array}}

\newcommand{\mc}{\mathcal}

\newcommand{\mb}{\mathbb}

\newcommand{\td}{\text{d}}

\newcommand{\mcE}{\mathcal{E}}

\newcommand{\mbP}{\mathbb{P}}
\newcommand{\bome}{\bar{\omega}}

\newcommand{\bma}{\bm{a}}
\newcommand{\bmb}{\bm{b}}

\newcommand{\avgc}[1]{\big<\big<\, #1\,\big>\big>}
\newcommand{\ketc}[1]{\big| \, #1\, \big>\big>}

\newcommand{\bift}[1]{\Big( #1\Big)}
\newcommand{\bitd}[1]{\Big[ #1\Big]}
\newcommand{\Bitd}[1]{\Bigg[ #1\Bigg]}
\newcommand{\Bift}[1]{\Bigg( #1\Bigg)}
\newcommand{\tr}{\text{Tr}}

\newcommand{\agpn}{\overline{||\mc{A}||^2}}

\title{On polynomial mappings and spectral measures supported on multiple disjoint intervals: operator growth and adiabatic gauge potential}

\author[a]{Ankit Gill,}
\author[b]{Kunal Pal,}
\author[c]{Kuntal Pal}
\affiliation[a]{A. I. Alikhanyan National Science Laboratory, Yerevan Physics Institute, 2 Alikhayan Brothers St, Yerevan 0036, Armenia}
\affiliation[b]{Asia Pacific Center for Theoretical Physics, Pohang 37673, Republic of Korea}
\affiliation[c]{Department of Mathematics, King's College London, Strand, London, WC2R 2LS, UK }

\emailAdd{ankit.1.gill@gmail.com, kunal.pal@apctp.org,  kuntal.pal@kcl.ac.uk 
}

\abstract{The time autocorrelation function of a quantum mechanical operator has information of the Lanczos coefficients, which in turn characterise the growth of that initial operator under time evolution. On the other hand,  the time-dependent part of this correlation function also determines the sensitivity of the eigenstates of a Hamiltonian, as captured by the fidelity susceptibility or the adiabatic gauge potential, when the operator is added as a perturbation to the Hamiltonian. In the frequency space, the Lanczos coefficients can be determined from the spectral measure associated with this correlation function, while the continuous part of this measure is related to the norm of the adiabatic gauge potential. In this work, we utilise this observation to compute and relate the operator growth of a specific class of operators, namely the derivative of a one-parameter class of Hamiltonians with respect to this parameter,  as quantified by the corresponding Lanczos coefficients, to the norm of the adiabatic gauge potential. As a physical working example, we specifically focus on a recently introduced class of one-parameter local random matrix Hamiltonians whose density of states shows a gap-closing transition at a specific value of the parameter. The spectral measure associated with the operator proportional to the derivative of the Hamiltonian (with respect to the parameter) is directly related to the Hamiltonian density of states, and also has, for generic values of this parameter, support over two disjoint intervals on the real line. We use the mathematical theory of polynomial mappings to compute the exact analytical expressions for the set of Lanczos coefficients and the norm of the adiabatic gauge potential, and show that both of these quantities capture the gap-closing phase transition in the spectrum, respectively, through the closing of the staggering in the Lanczos spectrum and divergence in the adiabatic gauge potential norm. We also illustrate the interrelation between these two quantities by deriving the norm of the adiabatic gauge potential from the Lanczos sequence of the continuous part of the full spectral measure and discuss physical consequences of this relation.}
    
\begin{document}
	\maketitle
\newpage

\section{Introduction}\label{sec_Introduction}

Consider a one-parameter class of quantum mechanical Hamiltonians and its corresponding generalised force operator (GFO), namely, the derivative of the Hamiltonian with respect to this parameter. In this paper, we are interested in understanding the growth of the GFO under Heisenberg time evolution, and the sensitivity of the energy eigenstates with respect to the Hamiltonian parameter, and possible connections between them, since, as we shall elaborate in the following, specific quantifiers of these two notions are closely connected to the autocorrelation function of the GFO. As the quantifier of the growth of an operator under time evolution, we shall compute the Lanczos coefficients associated with the Krylov basis generated by the Liouvillian superoperator starting from the initial GFO, which has been studied extensively in recent years in connection with quantum chaos, specifically after the advent of the so-called \textit{universal operator growth hypothesis} by the authors of \cite{Parker:2018yvk}. On the other hand, as a measure of the sensitivity of eigenstates, we are interested in the adiabatic gauge potential (AGP), which is the generator of the adiabatic evolution of the energy eigenstates (with respect to the Hamiltonian parameter) and its Hilbert-Schmidt norm (AGPN) \cite{kolodrubetz2017geometry, Pandey:2020tru}.  

We shall focus on a specific spectral measure, namely the Fourier transform of the above-mentioned autocorrelation function, which can, in general, contain a continuous part and a discrete mass (atom), where the discrete part comes from the non-zero infinite-time average value of the said correlation function. For the GFO, this infinite-time average value is determined by the derivatives of the energy level with respect to the Hamiltonian parameter \cite{Lrmt1}, the so-called \textit{energy level velocity} \cite{stockmann2007quantum, haakebook, Zakrzewski:2023jpb}.
One of the basic ingredients of the present work is the observation that the Lanczos coefficients and the AGPN are both determined by the spectral function: in the case of the former, the moments of the full spectral measure determine the Lanczos coefficients \cite{viswanath1994recursion, Parker:2018yvk}, whereas, the integral of the continuous part of the spectral measure with inverse quadratic power of the frequency gives the AGPN \cite{Pandey:2020tru,Gill:2025upp}. 

As a specific and concrete analytical example, we shall focus on the Hamiltonian of a generalised version of a class of local random matrix (LRM) Hamiltonians, a version of which was first introduced in \cite{Pollock:2025acf, Pollock:2025uem}, whereas the one-parameter generalisation is due to a recent work of the present authors \cite{Lrmt1}. The local bonds constituting the Hamiltonian are constructed from the so-called Haar-Ising bond operators, which have the property that they satisfy the mathematical property of asymptotic freeness \cite{speicher2019lecture, voiculescu1992free, nica2006lectures}. 
For this class of LRM Hamiltonians, there exists an algebraic relation between the Hamiltonian and the GFO, which essentially determines all the relevant spectral and dynamical properties of this model. 

In a recent work \cite{Lrmt1}, we have studied various spectral and dynamical properties of this one-parameter class of LRM models in detail. As we have shown in that work, the expression for the two-point time correlation function of the GFO ($\braket{X(t)X}$) can be derived in an integral form in terms of the density of states (DOS) of the Hamiltonian, so that the above-mentioned spectral measure (i.e., $\td \mu(\omega)$) corresponding to the GFO ($X$), which is the Fourier transform of the correlation function  $\braket{X(t)X}$, is determined by the DOS. The analytical formula for this spectral measure can then be obtained in terms of the Hamiltonian parameter (which we shall denote as $r$ in the following). 

One of the most interesting properties of this class of LRM Hamiltonians ($H(r)$) under consideration is that, with changing the parameter $r$, the DOS shows a global topology change, indicating a phase transition in the macroscopic ensemble-averaged energy spectrum \cite{Lrmt1}. Specifically, as one can establish directly from the expression for the DOS, whose compact analytical expression can be obtained by employing the free additive convolution \cite{nica2006lectures, mingo2017free, voiculescu1986addition}, that as the parameter $r$ crosses the point $r=1$ from either greater or less than this value, the DOS, which for general $r \neq 1$ has support on two disjoint intervals on the real line, closes to a single continuous interval. The local short-range energy correlations, characterised e.g., by the nearest-neighbour level spacing distribution \cite{Guhr:1997ve, stockmann2007quantum} or the distribution of the ratio of the consecutive level spacing \cite{Oganesyan, PhysRevLett.110.084101}, however, do not capture this change of topology in the macroscopic spectrum, and are given by those of the Gaussian unitary ensemble (GUE) for all finite non-zero values of the Hamiltonian parameter \cite{Lrmt1}.

The corresponding spectral measure $\td \mu (\omega)$ is essentially determined by the DOS of the Hamiltonian, and therefore also inherits this gap-closing phase transition at $r=1$ in the global energy spectrum.  Besides this multiple disjoint interval-supported nature of the spectral function, another property, which we have already mentioned above and which will play an important role in the following discussion, is that the spectral measure, for generic values of $r$ contains not only a continuous part (which in general has support over two disjoint intervals) but also has a discrete delta mass at zero frequency. The magnitude of this discrete delta part is given by the infinite-time average value of the correlation function $\braket{X(t)X}$, and can be shown to vanish at $r=1$, so that at $r=1$, the spectral measure is a single continuous probability density on the real line. 

In this work, our first goal, therefore, is to compute the Lanczos coefficients and the AGPN for this spectral measure analytically.  To find out the set of Lanczos coefficients, which encodes the nature of the growth of the GFO under Heisenberg time evolution, we shall make use of the well-known connection between the Lanczos algorithm, the associated Krylov basis, and the set of polynomials that are orthogonal with respect to the spectral measure \cite{Dehesa, Muck:2022xfc}.  
When $r=1$, since the spectral measure is a single continuous density on the real line, the corresponding polynomials, which are orthogonal with respect to this measure, can be obtained straightforwardly.  However, for general values of the parameter $r \neq 1$, since the spectral measure has support over two disjoint intervals on the real line, the process of calculating the corresponding Lanczos coefficients is more involved. Nevertheless, as we shall elaborate in the sequel (see \S \ref{ssec_Tmap_theory} and \S \ref{ssec_cont_LC}), by employing the method of polynomial mapping of a probability measure supported on several disjoint intervals to one supported on a single interval \cite{geronimo1988orthogonal, geronimo1986orthogonal, bessis1983orthogonality}, we are able to find the exact analytical expressions for the complete set of Lanczos coefficients. The corresponding set of orthonormal polynomials can also be found, and as we shall see, for the specific spectral measure arising in the context of the LRM model, these are related to the Chebyshev polynomials of the second kind. 

The effect of the discrete delta function at zero frequency for $r \neq 1$ on the values of the Lanczos coefficients (on top of those obtained from the continuous part) can be taken into account by using the so-called Ubarov modification procedure \cite{uvarov1969connection}. The final expressions for the Lanczos coefficients are derived in \S \ref{ssec_discre_LC}, and are shown to match excellently with numerical results. The Lanczos coefficients capture the phase transition in the global spectrum in the following way: when $ r\neq 1$, the Lanczos coefficients get divided into two subsequences, i.e., show staggering, while in the limit $r \rightarrow 1$, these two sequences merge into one another so that at $r=1$, all the Lanczos coefficients are equal to a constant. 

Next, in Section \ref{sec_AGPN_mapping}, we use this method of polynomial mapping to derive the expression for the AGPN, which, as we have pointed out above, is determined by the continuous part of the spectral function. By employing the polynomial mapping method, we rewrite the integral expression for the AGPN (which is an integral over two disjoint intervals on the real line for generic values of the parameter $r \neq 1$) as a simpler integral over a continuous distribution supported on $[-1,1]$,\footnote{As we have shown in Appendix \ref{sec_dmu0_MPdist}, the transformed measure, for the spectral function of the $X$ operator of the LRM model, is related to the Marchenko-Pastur (MP) distribution well-known in random matrix theory.} and show that the AGPN is proportional to the Cauchy transform of this transformed distribution. 
This enables us to derive the exact analytical expression for the AGPN for the LRM model, which shows a divergence at $r=1$ signalling the phase transition. 

Since the spectral measure  determines both Lanczos coefficients and the AGPN, it is a natural question to ask if it is possible to see that one can explicitly relate these two quantities.  As we shall show in the first part of Section \ref{sec_AGPN_mapping}, it is indeed possible to establish a direct relationship between the AGPN and the Jacobi matrix constructed from the Lanczos coefficients calculated from the continuous part of the spectral measure. To be specific, the relation we establish indicates that AGPN is proportional to the $l^2$-norm of the inverse of this Jacobi matrix projected on a standard unit vector in $l^2$. 
As an explicit example, we shall use the Lanczos coefficients determined in \S  \ref{ssec_cont_LC} for the LRM model spectral measure to derive the analytical expression for the AGPN for this model (see \S \ref{ssec_AGPN_LC}). 

We summarise the key findings of this work in Section \ref{sec_conclusions}, and also discuss some possible future directions along which the results presented in the current manuscript can be pursued further. This paper also contains a few Appendices where we explain a few technical points that are left out of the main text. Specifically, in Appendix \ref{sec_atom_LC}, we first discuss a generic connection between the three important quantities that played a key role in the main text, namely, the discrete part of the spectral measure, the infinite-time saturation value of the autocorrelation function of the initial operator and the Lanczos coefficients, and then illustrate this relation for the LRM model. A discussion on the connection between this discrete part of the spectral measure, the orthogonal polynomials and the infinite-time average of the discrete Krylov chain wavefunctions is presented in Appendix \ref{sec_inftime_wavefun}.

\section{Local random matrix Hamiltonians: correlation function and spectral measure of the GFO}\label{sec_LRMT}

We begin our discussion in this section by describing the relevant spectral and dynamical properties of the one-parameter class of LRM models introduced in \cite{Pollock:2025acf, Pollock:2025uem} and generalised to \cite{Lrmt1}, which we are going to employ as the primary working example for illustrating the mathematical theory of computation of the Lanczos coefficients and AGPN associated with a spectral measure having support on multiple disjoint intervals on the real line.

We consider a local nearest-neighbour interacting system on a one-dimensional lattice whose Hamiltonian is written as $H=\sum_j c(r)h_j$, where $h_j$ are basic building blocks of the Hamiltonian and $c(r)$ are real coefficients, and are functions of a real parameter $r$. The interacting terms are of the form $h_j=U_j\Lambda_0 U_j^{\dagger} \otimes I_{\bar{j}}$, where the matrices $\Lambda_0$ and $U_j$ are taken to be of dimension $q^2 \times q^2$, and $ I_{\bar{j}}$ denotes an identity matrix which acts on all sites of the one-dimensional lattice, apart from the $ j$-th and $(j+1) $-th. The matrix is constructed in such a way that $\Lambda_0^2=1$ and $\braket{\Lambda_0}=0$,\footnote{We shall use the notation $\braket{\bullet}=\mc{D}^{-1} \mb{E} \text{Tr} [\bullet]$ to denote the normalised expected trace of an operator, where $\mc{D}$ is the Hilbert space dimension. For the LRM Hamiltonian in \eqref{Hamiltonian_local}, $\mc{D}=q^3$. }, while unitary matrices $U_j$ are drawn from Haar-random distributions independently. In this paper, we shall consider a three-site version of this model, constructed from these building blocks, whose Hamiltonian is given by
\begin{equation}\label{Hamiltonian_local}
    H(r) =\alpha(r) \bift{h_0+ r h_1}~,~~\alpha(r)= \frac{1}{\sqrt{r^2+1}}~.
\end{equation}
Therefore, $h_0$ and $h_1$ are overlapping bonds. 
This model with the parameter $r=1$ was first introduced in \cite{Pollock:2025acf}, and many of its spectral and dynamical properties were studied in this work. In our previous work \cite{Lrmt1}, we introduced the one-parameter generalisation written above, and worked out many interesting spectral and dynamical properties of this generalised model which arise due to the introduction of this parameter.  

For our purposes in this paper, we shall require the GFO corresponding to the Hamiltonian \eqref{Hamiltonian_local}, which is given by $V(r):=-\partial_rH(r)= \frac{X(r)}{r^2+1}=\alpha^2 X(r)$, where, 
\begin{equation}
    X(r)=\alpha(r)(r h_0-h_1)~.
\end{equation}
Since we shall mostly use the operator $X(r)$, instead of $V(r)$, from now on, we shall refer to the operator $X(r)$ as the GFO. Two operators, $X(r)$ and $H(r)$, share some important relations from the way they are constructed, the most important of which is the \textit{algebraic constraint}  satisfied by them: $H^2(r)+X^2(r)=h_0^2+h_1^2=2I$. Furthermore, the commutation and the anti-commutation relations satisfied by them take the form \cite{Lrmt1}
\begin{equation}
    [H,X]=- [h_0,h_1]~,~~\text{and}~~~\{H,X\}=\xi(r)(H^2-I)=\xi(r)(I-X^2)~,
\end{equation}
where, $\gamma(r)=(1-r^2)/(1+r^2)$ and $\xi(r)=\frac{r^2-1}{r}$. Therefore, when $r=1$, the Hamiltonian and the GFO anti-commute with each other. 

The Hamiltonian and the GFO share the same DOS for all values of the parameter $r$, whose analytical expression can be derived either by computing the moments of these operators or by directly using the free additive convolution technique   \cite{speicher2019lecture, nica2006lectures, voiculescu1986addition}\footnote{See the recent work \cite{Kim:2025fqw} for an overview of application of this method to compute the DOS of random matrix and realistic quantum mechanical systems.} from free probability theory by noting that in the limit $q \rightarrow \infty$ the operator $h_1$ in the Hamiltonian is asymptotically free from $h_0$ \cite{Pollock:2025acf, Collins:2022klx}. The resulting expression for the DOS is given by (see \cite{Lrmt1} for the derivation),
\begin{equation}\label{DOE_LRMT}
    \rho_{H}(E)=\frac{|E|}{\pi \sqrt{\beta(r)^2-(E^2-1)^2}} = \frac{|E|}{\pi \sqrt{\bift{E^2-\beta_1(r)^2}\bift{\beta_2(r)^2-E^2}}}~,
\end{equation}
with
\begin{equation}
    \beta_1(r)=\frac{|1-r|}{\sqrt{r^2+1}}~, ~\beta_2(r)=\frac{1+r}{\sqrt{r^2+1}}~,~\text{and}~~\beta(r)=\frac{2r}{r^2+1}~.
\end{equation}
When $r \neq 1$, the DOS has support over two disjoint intervals on the real line: $\mc{S}=[-\beta_2,-\beta_1]\cup [\beta_1,\beta_2] $ (alternatively, $\mc{S}=[-\sqrt{1+\beta},-\sqrt{1-\beta}]\cup [\sqrt{1-\beta}, \sqrt{1+\beta}] $). In the limit $r \rightarrow 1 ^\pm$, the two cuts merge into one another, and the DOS becomes an arcsine distribution. Therefore, the macroscopic energy level distribution of the LRM model in \eqref{Hamiltonian_local} shows a gap-closing phase transition at $r=1$ \cite{cicuta2001phase}. 

Next, consider the operator $K=\{h_0,h_1\}$, which, as can be directly verified, commutes with both the Hamiltonian and the GFO, i.e., $[H,K]=[X,K]=0$. This, along with the fact that $H^2=I+\frac{\beta(r)}{2}K$ (where $\beta(r)=2r/(r^2+1)$, indicate that the energy eigenvalues of the Hamiltonian \eqref{Hamiltonian_local} can be written as 
\begin{equation}\label{Enr_LRMT}
    E_n(r)=\pm \sqrt{1+\frac{K_n r}{1+r^2}} \equiv f_r(K_n)~,
\end{equation}
where $f_r(k)=\sqrt{1+\frac{\beta(r)}{2}k}$ and $K_n \in [-2,2]$ denote the eigenvalues of the operator $K$. There are equal numbers of positive and negative energy eigenvalues, and the function $f_r$ maps the ($r$-independent) eigenvalues of the operator $K$ to the energy eigenvalues. For $r \neq 1$, since $\beta(r)<1$, $1+\frac{\beta(r)}{2}k >0$ for all $K_n \in [-2,2]$, and hence, the map $f_r$ is well-defined and a strictly increasing function of $k$. When $r=1$, at the left edge of the $K$ operator spectrum, where $K_n=-2$, $f_1(-2)=0$, and the map is not strictly positive.  

Since the map is monotonic, there are no level crossings in each branch of the energy spectrum; namely, if $K_n<K_m$, then this would imply that $E_n(r) < E_m(r)$ for all values of the parameter $r$ in the positive energy branch. This mapping also indicates that the nature of the level repulsion in the spectrum does not depend on the parameter $r$, so that, unlike the macroscopic spectral density \eqref{DOE_LRMT}, there is no change in, e.g., the level spacing distribution across $r=1$. This can be easily seen from the fact that, since $f_r$ is monotonic, the cumulative distribution function corresponding to the DOS of the Hamiltonian is related to that of the DOS of the operator $K$ as\footnote{Note that under the mapping $f_r$, the pair of degenerate eigenvalues of the operator $K$ is mapped to one eigenvalue in each branch of the energy spectra. In other words, the correspondence between the eigenspectra of the operator $K$ and $H$ is as: $\{K_n,K_n\} \leftrightarrow$ $\{f_r(K_n), -f_r(K_n)\}$. Therefore, if we compute, e.g., the level spacing distribution of the unfolded positive half of the energy spectrum, then it is the same as that of the unfolded distinct eigenvalues of the $K$ operator, and hence is independent of the parameter $r>0$. }
\begin{equation}
    \mc{N}_H^r(E) =\begin{cases} \frac{1}{2}+\frac{1}{2}\mc{N}_K\bift{f_r^{-1}(E)}~,& ~\text{for}~~E>0~\\
    \frac{1}{2}-\frac{1}{2}\mc{N}_K\bift{f_r^{-1}(E)}~,~& ~\text{for}~~E<0~.
    \end{cases}
\end{equation}
so that, when evaluated at the exact energy levels, we have $ \mc{N}_H^r(E_n(r))=\frac{1}{2} \pm \mc{N}_K(K_n)$ (for positive and negative branches of the energy spectra, respectively), and the positions of the unfolded levels remain the same for all values of the parameter $r$.  The level spacing distribution of the 
LRM model is therefore given by the Wigner-Dyson distribution of the GUE in the large dimension limit (see \cite{che2019local} for related discussion). Similarly, the distribution of the ratio of successive spacings \cite{Oganesyan, PhysRevLett.110.084101} also does not change with the parameter $r>0$. 

The two-point correlation function $C_X(t,r)=\braket{X(t)X}$, where $X(t)=e^{i Ht}X e^{-i Ht}$, can be evaluated as an integral over the DOS \cite{Lrmt1}. For latter purposes, we separate this correlation function into time-dependent and time-independent parts, where the time-independent part is given by the infinite-time average value of the correlation function,
\begin{equation}\label{CX_t}
C_X(t,r)=\braket{X(t)X}=\braket{X(t)X}_c+C_X^\infty(r)~.
\end{equation}
The expressions for the time-dependent part can be derived to be given by,
\begin{equation}\label{CX_cone_int}
    \braket{X(t,r)X}_c = \frac{1}{N} \mb{E} \Bitd{\sum_n F(2E_n) e^{-2i t E_n}}=\int_\mc{S} \td E~F(2 E) \rho_H(E) ~e^{- 2 it E}~,
\end{equation}
where we have introduced the function
\begin{equation}\label{Fx_function}
    F(x)=2-\frac{x^2}{4}-\frac{\xi^2}{x^2}\Bitd{\frac{x^2}{4}-1}^2~=\frac{1}{x^2}\bift{4+\xi^2(r)}\bift{\beta_2^2(r)-x^2/4}\bift{x^2/4-\beta_1^2(r)}~.
\end{equation}
Similarly, the expression for the infinite-time average can be written in terms of the parametric derivatives of the energy levels as
\begin{equation}\label{C_inf_velocity}
    C_{X}^\infty(r)= \frac{1}{N \alpha^4(r)} \mb{E} \sum_{n} \bift{\partial_rE_n(r)}^2~=\frac{1}{\alpha^4(r)}\int_{\mc{S}} \td E~\mb{V}^2(E,r) \rho_H(E)~,
\end{equation}
where $\mb{V}(E_n,r)=\partial_rE_n(r)$ is the so-called energy level velocity \cite{stockmann2007quantum, haakebook, Zakrzewski:2023jpb}, which for the LRM Hamiltonian \eqref{Hamiltonian_local} can be seen to be given by the following expression
\begin{equation}\label{En_dot}
    \partial_r E_n(r)= \frac{1-r^2}{2r(1+r^2)} \frac{E_n^2(r)-1}{E_n(r)}~.
\end{equation}
The explicit expression for the infinite-time saturation value, as a function of the parameter $r$, can be derived to be given by
\begin{equation}\label{CX_saturation}
    C_{X}^\infty(r)=\begin{cases} \frac{1-r^2}{2}~, & ~\text{for}~~~r<1~\\
    0~,~& ~\text{for}~~r=1~\\
    \frac{r^2-1}{2r^2}~,~& ~\text{for}~~r>1~.
    \end{cases}
\end{equation}

\subsection{Norm of the adiabatic gauge potential}
Before moving on, here we briefly recall the expression of the AGPN and its relation with the spectral function of the GFO, which we shall study extensively for the LRM model in Section \ref{sec_AGPN_mapping}. TO begin with, consider a one-parameter class of Hamiltonians $H(r)$, whose eigenvalue equation is given by $H(r)\ket{n(r)}=E_n(r)\ket{n(r)}$. The generator of an adiabatic evolution of the energy eigenstates with respect to the parameter $r$ is the AGP \cite{kolodrubetz2017geometry}, $\mc{A}_r (r) \ket{n(r)} = i \partial_r \ket{n(r)}$. The off-diagonal elements of the AGP in the energy basis are $ \braket{m(r)|\mc{A}(r)|n(r)}=-\frac{i}{E_m(r)-E_n(r)} \braket{m(r)|\partial_r H(r)|n(r)}, m \neq n$, whereas the diagonal elements are set to zero as a gauge choice. The AGPN, the Hilbert-Schmidt norm of the AGP, therefore can be written as \cite{Pandey:2020tru}
\begin{equation}\label{AGPN_def}
    ||\mc{A}||^2(r)= \frac{1}{\mc{D}} \tr (\mc{A}^\dagger \mc{A})=\frac{1}{\mc{D}}\sum_{j\neq n} \frac{|\braket{j(r)|\partial_rH(r)|n(r)}|^2}{(E_j(r)-E_n(r))^2}~.
\end{equation}
An alternative expression for the AGPN, which will be used throughout the paper, can be derived by transforming to the Fourier representation and can be written in terms of the spectral function (defined below) as 
\begin{equation}
  \agpn(r)=  \int_{-\infty}^{\infty}~\frac{\td \omega}{\omega^2} ~\mathcal{S}(\omega,r)~,
\end{equation}
where the expression for the spectral function (which is written in an ensemble-averaged form to take account of the fact that the Hamiltonian might be drawn from some random matrix ensemble) is given by
\begin{align}\label{S_omega}
    \mathcal{S}(\omega,r) &= \frac{\alpha^4(r)}{2\pi}\int_{-\infty}^{\infty}~\td t ~e^{i \omega t}~ \Bigg(\braket{X (r,t)X(r)}-\frac{1}{N} \mathbb{E} \Bitd{\sum_n|\braket{n(r)|X(r)|n(r)}|^2}\Bigg)\\
    &=\frac{\alpha^4(r)}{N} \mb{E} \sum_{m \neq n} |X(r)_{mn}|^2~\delta\bift{E_m-E_n-\omega}~,
\end{align}
Note that the spectral function is proportional to the Fourier transform of the time-dependent part of the two-point autocorrelation function of GFO (which we have previously denoted as $\braket{X(t)X}_c$). Whereas, as we have discussed in the introduction, the Lanczos coefficients, which we shall compute in the next section, are determined by the full spectral measure, which is the Fourier transform of the full autocorrelation $C_X(t)$, not just the time-dependent part.

\section{Lanczos coefficients and operator growth from spectral function}\label{ssec_Lanczos}
In this section, we shall now turn our attention to the measure of operator growth in this model, namely, compute the Lanczos coefficients associated with the time evolution of the GFO,\footnote{We shall also briefly discuss the behaviour of the resulting Krylov complexity \cite{Parker:2018yvk} towards the end of the present section.} as described in the Krylov basis, which has recently become much popular due to its connection with the description of chaos in quantum systems through the so-called universal operator growth hypothesis \cite{Parker:2018yvk}.

In the following, we shall examine the nature of the growth of the GFO under time evolution from the perspective of the Lanczos coefficients, not as a characterisation of quantum chaos, but rather to understand how the topology of the spectral support is encoded in these coefficients. As far as we are aware, the growth of the GFO associated with a given system Hamiltonian, through the lens of Lanczos coefficients and the Krylov basis, has not been studied in the literature before.  As we shall show in the sequel, it is possible to determine the exact analytical expressions for the Lanczos coefficients of all orders when $X=\alpha(rh_0-h_1)$ is taken to be the initial operator at the start of the dynamics. We already have one of the main ingredients of the analysis, namely, the autocorrelation function of the $X$ operator with respect to the Hilbert-Schmidt inner product (the two-point correlation function $C_X(t)$, which has been used to derive the AGPN in \cite{Lrmt1}), from which the corresponding spectral measure can be found. There are different methods one can employ to calculate Lanczos coefficients. When the autocorrelation function of an initial operator under consideration is known, in numerical implementations of the Lanczos algorithm, one typically computes the moments of this correlation function, and then subsequently utilises the well-known connection between the moments and the Lanczos coefficients \cite{viswanath1994recursion, Parker:2018yvk}. Alternatively, one can try to find the set of polynomials that are orthogonal with respect to the spectral measure (which is a positive real measure, since we shall assume that the inner product in the operator Hilbert space is given by the Hilbert-Schmidt norm), and use the three-term recurrence relation satisfied by either the monic or orthonormal version of these polynomials. 

For completeness, in the following, we describe the underlying mathematical procedure to be followed in sufficient detail and then proceed to apply it to the specific case of our interest. A few additional references, where interested readers can find more of the technical details on the polynomial mapping method and the Uvarov modifications, are also pointed out in appropriate places in the text. 

\subsection{Spectral measure, orthogonal polynomials and the recurrence (Lanczos) coefficients}\label{ssec_Lanzos_measure}

We first briefly review the description of quantum dynamics in the Krylov basis, the notions of the autocorrelation function and the spectral function, and subsequently discuss their connection to the theory of orthogonal polynomials \cite{viswanath1994recursion, Parker:2018yvk, Muck:2022xfc, Dehesa}.  Consider writing the standard Heisenberg evolution of an initial operator $O$ under a time-independent Hamiltonian $H(r)$ (here $r$ is a real parameter) in terms of the Liouvillian superoperator (a linear map acting on the space of operators), $\mc{L} O=[H,O]$, such that the time-evolved operator can be written as 
\begin{equation}
    O(t)=e^{i t H} O e^{-i Ht}=\sum_{n}\frac{(it)^n}{n!}\mc{L}^nO~.
\end{equation}
Denoting a state in the Hilbert space of operators as $\ketc{O}$, the time-evolved operator takes a form analogous to the Schrodinger evolution of quantum states: $\ketc{O(t)}=e^{i \mc{L} t}\ketc{O}$. We shall assume that the Hilbert space of operators (also known as the Liouville space) is equipped with a positive inner product $\avgc{O_1|O_2}$. 

In the operator growth and Krylov complexity literature, when the system is at infinite temperature, the normalised version of the Hilbert-Schmidt norm is taken as the inner product, namely, $\avgc{O_1|O_2}=\text{Tr}[O_1^\dagger O_2]/\text{Tr}[\mb{I}]$, with $\mb{I}$ denoting the identity operator \cite{Parker:2018yvk}. This choice, along with the fact that the Hamiltonian for the system under consideration is Hermitian, ensures that the spectral measure corresponding to the autocorrelation function defined below is a positive probability measure. We also note that, in the context of random matrix Hamiltonians, we perform an additional ensemble average when using this inner product in constructing, say, the autocorrelation function of an initial operator.\footnote{In the following, we shall often omit explicitly writing the ensemble-averaging sign to avoid cluttering the notation.} Therefore, the Lanczos coefficients we compute below for the LRM Hamiltonian $X$ operator growth correspond to an ensemble-averaged spectral measure, which may not be the same as the averaging of the $b_n$ of a single realisation. The analytic formulas for the $b_n$ that we derive below are thus, strictly speaking, valid in the limit $q \rightarrow \infty$; however, as we shall verify through numerical computations, these analytical expressions match very well with the finite $q$ Lanczos coefficients.

When the Liouvillian is repeatedly applied to the initial operator $\ketc{O}$, it generates a set of operators $\{\mc{L}^n O\}$, which is not orthogonal with respect to the inner product chosen in the operator Hilbert space. Nevertheless, from this set of operators, the standard Gram-Schmidt algorithm can be applied, and a set of orthonormal operators can be obtained. This procedure is commonly known as the Lanczos algorithm, and the resulting orthonormal basis is known as the Krylov basis.

The action of the Liouvillian on an element of the resultant Krylov basis (denoted as $\ketc{O_n}, n \geq 0$, with $\ketc{O_0}\equiv \ketc{O}$), takes the following form
\begin{equation}
    \mc{L}\ketc{O_n} =a_n\ketc{O_n}+ b_{n+1}\ketc{O_{n+1}}+b_n\ketc{O_{n-1}}~.
\end{equation}
where $b_n(>0)$ and $a_n$ are two sets of constant coefficients which are generated from the algorithm, and are known as the Lanczos coefficients. Therefore, the Liouvillian takes a tridiagonal form in the Krylov basis, where the diagonal elements are the $a_n$ coefficients and the sub-diagonal elements are the $b_n$ coefficients. It is usually assumed that $b_0=0$. 

Denoting the autocorrelation function of the initial operator as $C_0(t)=\avgc{O|e^{i t \mc{L}}|O}$, according to the spectral theorem, we can write it as the Fourier transform of a positive probability measure on the real line as (here ${\mc{S}_\omega}$ denotes the support of the spectral measure on the real line)
\begin{equation}\label{autocorrelation}
    C_0(t)=\int_{\mc{S}_\omega} \td \mu(\omega)~e^{ i \omega t}~,
\end{equation}
so that the spectral function is just the inverse Fourier transform of the autocorrelation function. To see the connection of this spectral measure  $\td \mu(\omega)$ with the Liouvillian and the Krylov basis construction, consider the spectral decomposition of the Liouvillian $\mc{L}=\int \omega ~\td \mc{P}(\omega)$, where $\td \mc{P}(\omega)$ is a projector-valued spectral measure, so that it corresponds to the following measure associated with the initial operator $\td \mu(\omega)=\avgc{O|\td \mc{P}(\omega)|O}$. In terms of the matrix elements of the initial operator $O$, this measure is just 
\begin{equation}\label{measure_sum}
    \mu(\omega)=\frac{1}{\mc{D}} \mb{E}\sum_{m,n}|\braket{m|O|n}|^2 ~\delta(\omega-(E_m-E_n))~.
\end{equation}
This also shows that the sum of diagonal matrix elements squared is the value of the spectral measure at the origin, $\mu(\{0\})=\mc{D}^{-1} \mb{E}\sum_{n}|\braket{n|O|n}|^2$. This quantity is nothing but the infinite-time saturation value of the autocorrelation function  \cite{Lrmt1} -- a fact which will be used in the latter part of this paper. 

We also note that the moments of this measure are given by the moments of the Liouvillian superoperator
\begin{equation}\label{spectral_moments}
    m_n=\int_{\mc{S}_\omega} \omega^n ~\td \mu(\omega)=\avgc{O|\mc{L}^n|O}~,
\end{equation}
and hence are related to the Taylor series expansion coefficients of the autocorrelation function in \eqref{autocorrelation}. 

We are interested in the set of polynomials $P_n(\omega)$ which are orthogonal with respect to this spectral measure, since the elements of the Krylov basis are related to the initial operator through the relation $\ketc{O_n}=P_n(\mc{L})\ketc{O}$. 
The monic orthogonal polynomials satisfy the following three-term recurrence relation 
\begin{equation}\label{recurrence_monic}
    x\mb{P}_n(x)=\mb{P}_{n+1}(x)+a_n\mb{P}_n(x)+b_n^2 \mbP_{n-1}(x)~,
\end{equation}
where $a_n$ and $b_n$ are two sets of recurrence coefficients, which are the Lanczos coefficients in the context of the Lanczos algorithm.\footnote{Since, in the Krylov basis, the Liouvillian takes a symmetric tridiagonal form (a Jacobi matrix), these coefficients are also called the Jacobi coefficients: $a_n$ are the diagonal Jacobi coefficients and $b_n$ are the off-diagonal Jacobi coefficients.}
On the other hand, the orthonormal polynomials (denoted as $P_n(x)$, to distinguish them from the monic ones, which are denoted as $\mb{P}_n(x)$) satisfy the recurrence relation 
\begin{equation}\label{recurrence_orthonormal}
    xP_n(x)=a_nP_n(x)+b_{n+1}P_{n+1}(x)+b_nP_{n-1}(x)~.
\end{equation}
As is the commonly employed convention, we shall assume in the following that the initial conditions are such that $P_0(x)=1$ and $b_0=0$ (also $P_{-1}(x)=0$). 

\subsubsection{Static part of the initial operator and infinite-time average}\label{ssec_inf_av}
After reviewing the basic definitions of the autocorrelation function, the corresponding spectral measure, its moments and the associated orthogonal polynomials, we now look more closely at the dynamics of the initial operator, specifically isolating the part of this operator which does not change under the Liouvillian from the one which does. 
To this end, in the first part of the present subsection, we shall discuss a connection between the decomposition of the initial operator in the Hamiltonian eigenbasis and the infinite-time saturation value of the autocorrelation function $C_0(t)$, denoted as $ C^\infty_O$. Then, in the next part, we shall relate this quantity to, we shall relate this quantity to the spectral measure itself as well as its Cauchy transform. These relations will prove to be useful in the rest of the paper.

Consider decomposing the initial operator $O$ as $\ketc{O}=\ketc{\bar{O}}+\ketc{O_c}$, where the first part is the infinite-time average of the Heisenberg picture evolved operator\footnote{This infinite-time average is defined whenever the limit exists with respect to the chosen operator Hilbert-space norm, which is assumed to be the Hilbert-Schmidt norm in the present section.}
\begin{equation}\label{inf_time_avg}
    \bar{O}\equiv\lim_{T \rightarrow \infty} \frac{1}{T} \int_0^T O(t) ~\td t  = \mc{P} (\{0\}) O~.
\end{equation}
The final expression indicates that $\bar{O}$ is the orthogonal projection of the initial operator onto the kernel of the Liouvillian $\mc{L}$, so that $\mc{L}\ketc{\bar{O}}=0$. The remaining part $\ketc{O_c}$ is therefore orthogonal to this part: $\avgc{\bar{O}|O_c}=0$.   For a non-degenerate spectrum, the kernel $\mc{L}$ consists of operators which are diagonal in the energy eigenbasis, so that $\bar{O}$ is the diagonal part of the initial operator in the energy basis.

Note that $\bar{O}$ is the part of the initial operator which does not change under time evolution, i.e, the static part. Therefore, the time-evolved operator can be written as 
\begin{equation}
    \ketc{O(t)}=\ketc{\bar{O}}+e^{i t \mc{L}}\ketc{O_c}~,
\end{equation}
and $\bar{O}$ remains orthogonal to the time-dependent part: $\avgc{\bar{O}|e^{i t \mc{L}}O_c}=0$. This also indicates that the squared norm of the time-evolved operator separates: $||O(t)||^2=||\bar{O}||^2+||O_c||^2$. The autocorrelation function $C_0(t)=\avgc{O|e^{i t \mc{L}}|O}$ can be decomposed as 
\begin{equation}
    C_0(t)=\avgc{O|e^{i t \mc{L}}|O} = \avgc{\bar{O}|\bar{O}}+ \avgc{O_c|e^{i t \mc{L}}O_c}~.
\end{equation}
Now taking the infinite-time average of both sides of this equation, we see that the second term on the right-hand side does not contribute, \textit{so that the squared norm of the static part of the initial operator is equal to the infinite-time average of the autocorrelation function, $||\bar{O}||^2=C^\infty_O$}, where $C^\infty_O$ denotes the infinite-time average of the autocorrelation function of the initial operator $O$ (as in \eqref{inf_time_avg}, but for the time-dependent scalar function $C_0(t)$),
\begin{equation}\label{CO_infty}
    C^\infty_O \equiv\lim_{T \rightarrow \infty} \frac{1}{T} \int_0^T C_0(t) ~\td t
\end{equation}
As we shall see in a moment, this infinite-time average of the correlation function is equal to the weight of the discrete part of the spectral measure $\mu(\omega)$. Therefore, the static part ($\bar{O}$) of the initial operator gives rise to the discrete part of the spectral measure, and in the case when the initial operator is fully off-diagonal in the energy eigenbasis, i.e., the static part is zero, and hence, the spectral measure contains only a continuous part. 

It is also interesting to consider the decomposition of the Krylov chain wavefunctions \cite{Parker:2018yvk} in terms of the static part and time-evolving part of the initial operator that we are discussing. Since, $\ketc{O(t)}=\ketc{\bar{O}}+e^{i t \mc{L}}\ketc{O_c}$, we can decompose $\phi_n(t)$
as $\phi_n(t)=i^{-n}\avgc{O_n|O(t)}=i^{-n}\bift{\avgc{O_n|\bar{O}}+\avgc{O_n|e^{i t \mc{L}}O_c}}$. 
Now, since $\ketc{O_n}=P_n(\mc{L})\ketc{O}$ and $\mc{L}\ketc{\bar{O}}=0$, we have 
$\avgc{O_n|\bar{O}} = P_n(0) \avgc{O|\bar{O}}=P_n(0)||\bar{O}||^2=P_n(0)C^\infty_O$, where we have used the facts that $\avgc{\bar{O}|O_c}=0$ and $||\bar{O}||^2=C^\infty_O$. Collecting these results, we can write the Krylov chain wavefunctions as
\begin{equation}
    \phi_n(t)=i^{-n}\bift{\underbrace{P_n(0)C^\infty_O}_{:=\phi_n^{stat}}+\underbrace{\avgc{O|P_n(\mc{L)}e^{i t \mc{L}}O_c}}_{:=\phi_n^c(t)}}~.
\end{equation}
The first term is the static part of the wavefunction and comes from the static part of the initial operator, whereas the second term is the time-dependent part denoted as $\phi_n^c(t)$ and comes from the part orthogonal to the static one and can be rewritten as $\phi_n^c(t)=i^{-n}\avgc{O_c|P_n(\mc{L)}e^{i t \mc{L}}O_c}$. 

Consider now the infinite-time limit of these wavefunctions. Assuming that the continuous part of the spectral measure is absolutely continuous, the Riemann-Lebesgue lemma indicates that $\lim_{t \rightarrow \infty}\phi_n^c(t)=0 $ (see the discussion in Appendix \ref{sec_inftime_wavefun} for details). This indicates that the infinite-time limit of the wavefunctions is given by $\lim_{t \rightarrow \infty}\phi_n(t)=i^{-n}P_n(0)C^\infty_O$. Therefore, the squared norm of the static part of the wavefunctions is  nothing but the infinite-time average value of the autocorrelation function
\begin{equation}
    \sum_{n=0}^{D_K} |\phi_n^{stat}|^2 = (C^\infty_O)^2 \sum_{n=0}^{D_K} |P_n(0)|^2=C^\infty_O~,
\end{equation}
where, in writing the final expression, we have used the fact that $C^\infty_O=\bift{\sum_{n=0}^{D_K} |P_n(0)|^2}^{-1}$ (see eq. \eqref{mu0_psi} for a derivation of this relation). \textit{This relation shows that the static component of the Krylov chain wavefunctions carries a total weight equal to the discrete part of the spectral measure (or the infinite-time saturation value of the autocorrelation function) and the remaining time-dependent part has the total weight $M_c=1-C^\infty_O$.} 

Finally, we also point out that, in the case when the initial operator $O=X(r)$, the GFO of a parametric Hamiltonian $H(r)$, the infinite-time saturation value of the autocorrelation function and hence the static component of the Krylov chain wavefunction is related to the so-called \textit{energy level velocity} \cite{haakebook, stockmann2007quantum, Zakrzewski:2023jpb}. This can be established by noting that the diagonal matrix elements of GFO in the energy eigenbasis are $\braket{n(r)|X(r)|n(r)}=-\partial_rE_n(r)/\alpha^2(r)$, and hence the infinite-time average of $C_X(t)$ can be expressed as \cite{Lrmt1}
\begin{equation}\label{C_inf_velocity}
    C_{X}^\infty(r)= \frac{1}{N \alpha^4(r)} \mb{E} \sum_{n} \bift{\partial_rE_n(r)}^2~=\frac{1}{\alpha^4(r)}\int_{\mc{S}} \td E~\mb{V}^2(E,r) \rho_H(E)~.
\end{equation}
The final expression is written in terms of the DOS of the Hamiltonian and the velocity function: $\mb{V}(E_n,r)=\partial_rE_n(r)$. Therefore, \textit{we see that for this initial operator, the total weight of the static component of the Krylov chain wavefunctions (or equivalently, the norm of the static part of the GFO, since $||\bar{X}||^2=C^\infty_X=\sum_{n=0}^{D_K} |\phi_n^{stat}|^2$) depends only on the energy levels, not on the eigenfunctions.}

\textbf{Infinite-time average and the Cauchy transform of spectral measure.}
In this paper,  we shall consider the probability measure $\td \mu(\omega)$ arising from the Fourier transform of the autocorrelation function $C_0(t)$ of some initial quantum mechanical operator $O$ (see eq.  \eqref{autocorrelation}). This measure has two different parts: a continuous part $\hat{\mu}_{c}(\omega)$ and a discrete delta term of mass $C^\infty_O(r)$, so that it has the following form
\begin{equation}\label{spectral_X_norm}
    \td \mu(\omega)=\td \hat{\mu}_{c}(\omega)+C^\infty_O(r)\delta(\omega) ~\td \omega = M_c(r)\bift{\td \mu_{c}(\omega)+\Lambda(r)\delta(\omega) ~\td \omega}~,
\end{equation}
and its support on the real line will be denoted as $\mc{S}_\omega$. We shall denote the support of the continuous part of the measure on the real line as $\mc{E}$. There are a few points worth explicitly pointing out about this form of the spectral measure. 
\begin{itemize}
    \item Firstly, the infinite-time average of the autocorrelation function (defined as the Cesaro limit of the time-dependent autocorrelation function, analogous to \eqref{inf_time_avg}) is the spectral weight at zero frequency. This can be easily shown as follows: substitute \eqref{autocorrelation} into the definition of the infinite-time average (eq. \eqref{CO_infty}) and notice that the time integral is given by the function
    \begin{equation}\label{gT_omega}
    g_T(\omega) = \frac{1}{T}\int_{0}^T e^{i \omega t} \td t =\begin{cases} 1~,& ~\text{for}~~\omega=0~\\
    \frac{1}{i \omega T} \bift{e^{i \omega T}-1}~,~& ~\text{for}~~\omega \neq 0~.
    \end{cases}
  \end{equation}
  For $\omega \neq 0$, the absolute value of this quantity $g_T(\omega)$ is bounded by $|g_T(\omega)| =\frac{2 |\sin (\omega T/2)|}{|\omega| T}<1 $. Therefore, $|g_T(\omega)| \leq 1$ for all values of the frequency. Furthermore, in the limit of infinite time, $T \rightarrow \infty$, since $|e^{i T \omega}-1|\leq 2$, it can be seen that for $\omega \neq 0$, $\lim _{T \rightarrow \infty} g_T(\omega) =0$. On the other hand, for $\omega=0$, in the limit $T \rightarrow \infty $, $g_T(\omega=0)=1$, hence, for each fixed real value of the frequency, in the infinite-time limit the function $g_T(\omega)$ converges pointwise to the indicator function 
   \begin{equation}\label{indicator}
    \chi_{(0)}(\omega)=\begin{cases} 1~,& ~\text{for}~~\omega=0~\\
    0~,~& ~\text{for}~~\omega \neq 0~,
    \end{cases}
   \end{equation}
   i.e., the infinite-time limit of the resulting time integral is equal to the indicator function pointwise, $\lim _{T \rightarrow \infty} g_T(\omega) =\chi_{(0)}(\omega)$. Therefore, we can apply the dominated convergence theorem \cite{royden1988real, rudin}, interchange the infinite-time limit and spectral integral and arrive at the desired relation
   \begin{equation}\label{C0_inf_mu0}
       C^\infty_O=\lim_{T \rightarrow \infty} \int_{\mc{S}_\omega} g_T(\omega) ~\td \mu(\omega) = \int_{\mc{S}_\omega} \lim_{T \rightarrow \infty} g_T(\omega) ~\td \mu(\omega)=\int_{\mc{S}_\omega} \chi_{(0)}(\omega) ~\td \mu(\omega)=\mu(\{0\})~,
   \end{equation}
    where we have denoted the total spectral weight at zero frequency by $\mu(\{0\})$. 
    
    \item Secondly, we shall assume, unless specified otherwise, that the spectral measure (which is a symmetric function of the frequency) in \eqref{spectral_X_norm} is such that the support of the continuous part does not extend to zero frequency (i.e., ${\mc{S}_\omega}=\mc{E}\cup \{0\}$), and hence there is a gap in the support of the spectral measure.\footnote{Note that, since the absolutely continuous part assigns zero weight to any single point, this assumption is not required for the spectral weight at $\omega=0$ to be equal to the weight of the discrete part only, which is $C^\infty_O$. } However, this may not be true for all values of the Hamiltonian parameter.\footnote{Recall that in this paper we have in mind closed quantum systems that are described by a one-parameter class of Hamiltonians $H(r)$. This is also why we have indicated explicitly that $C^\infty_O$ (and hence, $\mu(\{0\})$) is a function of this parameter, which, in general, is the case.} There can be specific values of this parameter for which the support of the continuous part  $\mc{E}$ actually extends to (or encompasses)  zero frequency, i.e., the initial gap in the support closes. In this paper, we shall deal with those spectral functions which have the property that if $\mc{E}$ gets extended to zero frequency for a specific value of the Hamiltonian parameter, then the weight of the discrete part vanishes, and hence the full measure becomes absolutely continuous.\footnote{This, needless to mention, is an operator- and Hamiltonian-dependent statement which, as we shall see in a moment, is true for the GFO of the LRM model.} This, along with \eqref{C0_inf_mu0}, then indicates that the infinite-time average value of the autocorrelation also vanishes for these values of the parameter $r$. As we shall see below, for the LRM model, which is the main working example in this work, the spectral measure satisfies these properties.
    
    \item  Thirdly, in the second expression of $\td \mu(\omega)$ we have normalised each of the continuous and discrete parts of the total distribution by noticing that the integral of the continuous part of the distribution over its support $\mcE$, i.e., the total mass of this part, is related to the infinite-time average and is given by $M_c(r)=\int_{\mc{E}}\td \hat{\mu}_{c}(\omega)=1-C^\infty_O(r)$. Also, $\Lambda(r)=C^\infty_O(r)/M_c(r)$.

    \item  The expression in \eqref{spectral_X_norm}, of course, is not the most general form the spectral function $\td \mu(\omega)$ can have. In the limit $\mc{D} \rightarrow \infty$ or $N \rightarrow \infty $ (which we have assumed to be the case here), the general form for the full spectral measure can be written as 
   \begin{equation}\label{measure_generic}
    \td \mu(\omega) = \td \hat{\mu}_{c}(\omega)+C^\infty_O\delta(\omega) ~\td \omega  + \sum_{k} c_k \bitd{\delta(\omega-\omega_k)+\delta(\omega+\omega_k)}~\td \omega ~.
     \end{equation}
where $c_k (\geq 0)$s denote the weights of the discrete atoms away from the origin,\footnote{See e.g., \cite{PhysRevE.98.062140} for an example of such spectral measures with atoms away from origin. In this work the measure comes from the so-called velocity autocorrelation function.} which are located at $\pm \omega_k$ (where $\omega_k>0$). The coefficients are constrained by normalisation
\begin{equation}
    \int_{\mcE}  \td \hat{\mu}_{c}(\omega) + C^\infty_O + 2 \sum_{k}c_k=1~.
\end{equation}
The absolutely continuous part of the measure $ \hat{\mu}_{c}(\omega)$ should be a symmetric function $ \hat{\mu}_{c}(-\omega)= \hat{\mu}_{c}(\omega)$ (where $\td \hat{\mu}_{c}(\omega)= \hat{\mu}_{c}(\omega) \td \omega$). In this general expression, the support of the (absolutely) continuous part $\hat{\mu}_{c}(\omega)$ can encompass the zero frequency (for any arbitrary value of the parameter, not necessarily corresponding to a phase transition). We also note that a finite positive measure on $\mb{R}$ can also have a singular-continuous part; however, we have omitted showing it here. From now on, we shall confine ourselves to the spectral measure in \eqref{spectral_X_norm}, not the more general version.

 Similar to the relation \eqref{C0_inf_mu0} between the infinite-time average of $C_0(t)$ and spectral weight at zero frequency, for atoms at a non-zero frequency, say $\omega_0$, one can relate the infinite-time average of the demodulated autocorrelation function to spectral weight at $\omega_0$ by following a procedure entirely analogous to the one leading to \eqref{C0_inf_mu0}. We omit the details here, but rather write the final relation, which is given by
\begin{equation}
    (C_o^\infty)_{\omega_0}:= \lim_{T \rightarrow \infty} \frac{1}{T} \int_0^T e^{-i \omega_0 t} C_0(t) ~\td t =\mu(\{\omega_0\})~=||P_{\omega_0}O||^2~,
\end{equation}
where $P_{\omega_0}$ denotes the spectral projector of the Liouvillian superoperator onto the eigenspace with eigenvalue $\omega_0$, i.e., $\mc{L}P_{\omega_0}=\omega_0P_{\omega_0}$. The final relation can be derived easily by transforming into the energy eigenspace. Noting that the projectors $\ket{m}\bra{n}$ are the eigenoperators of the Liouvillian, we see that the projection of the initial operator onto the Liouvillian eigenspace with frequency $\omega_0$ is 
\begin{equation}
    P_{\omega_0}O=\sum_{m,n: E_m-E_n=\omega_0} O_{mn}\ket{m}\bra{n}
\end{equation}
so that we have $||P_{\omega_0}O||^2=\mc{D}^{-1} \text{Tr}[(P_{\omega_0}O)^\dagger (P_{\omega_0}O)]=\mc{D}^{-1}\sum_{m,n: E_m-E_n=\omega_0} |O_{mn}|^2=\mu(\{\omega_0\})$. In other words, the spectral measure has an atom when the Liouvillian has $\omega_0$ as an eigenvalue, and the initial operator has nonzero overlap with that eigenspace. Note that the spectral weight at the frequency $\omega_0$ is nothing but the total squared matrix elements of the initial operator corresponding to all transitions with frequency $\omega_0$ (see \eqref{measure_sum}), and the previous relation establishes that this is the Hilbert-Schmidt norm of the projection of the initial operator onto the Liouvillian eigenspace with eigenvalue (frequency) $\omega_0$.

As mentioned, the spectral measures that we shall encounter in the rest of the paper do not have atoms away from the origin. Hence we shall not pursue the significance of the above relations further at this point, but rather refer the reader to Appendix 
\ref{sec_inftime_wavefun}, where some interesting comments and discussions related to these discrete parts are presented.
\end{itemize}

We now discuss an important relation between the Cauchy transform of the spectral measure $\mu(\omega)$, the infinite-time saturation value of the correlation function and the discrete part of the spectral measure. To obtain this, substitute $\td \mu(\omega)=M_c\td \mu_{c}(\omega)+C^\infty_O\delta(\omega) ~\td \omega $ into the definition of this function, so that we have,
\begin{equation}
    G_{\mu}(z)=\int_{\mc{S}_\omega}\frac{\td \mu(\omega)}{z-\omega}=\frac{C^\infty_O}{z}+M_cG_{\mu_c}(z)~.
\end{equation}
First, as we have mentioned in the second point above, let us assume that the support of the continuous part does not include the origin, and if it does, for some specific value of the Hamiltonian parameter, the discrete part vanishes for that value of the parameter. For the LRM model spectral measure, this is actually the case. In this situation, $G_{\mu_c}(z)$ is analytic at the origin $z=0$, and one immediately has the result that the  \textit{residue of $G_{\mu}(z)$ at the origin is the infinite-time saturation value of the correlation function $C_0(t)$, i.e., the discrete part of the spectral measure.}

For completeness, we also discuss the other possibility, namely, the case when the support of the continuous part $\mu_c(0)$ extends to $\omega=0$;\footnote{We emphasise that unless specified explicitly, we shall assume that this is not the case for the spectral measures considered in the rest of the paper.} then $G_{\mu_c}(z)$ may not be analytic at $z=0$ due to the presence of a branch cut. In that case, $z=0$ may not be an isolated pole of $G_{\mu}(z)$ and the above relation between $C^\infty_O$ and the residue of the Cauchy transform need not be true. Nevertheless, the contribution of the $1/z$ can be extracted unambiguously as follows. Approaching the origin along the positive imaginary axis: $z=i \epsilon$, $\epsilon>0$, we get, 
\begin{equation}
    i\epsilon G_{\mu}(i \epsilon)=\int_{\mc{S}_\omega}\frac{i \epsilon}{i \epsilon-\omega}\td \mu(\omega)~.
\end{equation}
Now, since $\omega$ is real, we have $|\frac{i \epsilon}{i \epsilon-\omega}|=\frac{\epsilon}{\sqrt{\epsilon^2+\omega^2}}\leq 1$. Furthermore, $\lim_{\epsilon \rightarrow 0} \frac{i \epsilon}{i \epsilon-\omega}=\chi_{(0)}(\omega) $, where $\chi_{(0)}(\omega)$ is the indicator function (see eq. \eqref{indicator}). These enables us to use the dominated convergence theorem \cite{royden1988real, rudin} when the limit $\epsilon \rightarrow 0$ of $i\epsilon G_{\mu}(i \epsilon)$ is taken, and we arrive at the relation,
\begin{equation}
    \lim_{\epsilon \rightarrow 0} i\epsilon G_{\mu}(i \epsilon)= \int_{\mc{S}_\omega} \chi_{(0)}(\omega) \td \mu(\omega) =\mu(\{0\})(r)=C^\infty_O(r)~.
\end{equation}
This is the generic version of the relation between the discrete part of the spectral measure and its Cauchy transform. We also note that since the measure $\mu(\omega)$ is symmetric, we can simplify the preceding relation to take the following two alternative forms 
\begin{equation}
    C^\infty_O = \lim_{\epsilon \rightarrow 0} \int_{\mc{S}_\omega}  \frac{\epsilon^2}{\epsilon^2+\omega^2} \td \mu(\omega)=\lim_{\epsilon \rightarrow 0} \epsilon\int_{0}^\infty e^{- \epsilon t} C_0(t)~\td t~,
\end{equation}
where the final equality is obtained using the Laplace transform representation of the Cauchy transform
\begin{equation}
    G_{\mu}(z)=-i\int_{0}^\infty e^{i z t} C_0(t)~\td t~,~~~ \text{Im}(z)>0~.
\end{equation}

\subsubsection{LRM model and GFO spectral measure}
As we have stated in the Introduction, from the perspective of the present paper, we are primarily interested in the operator growth in the Krylov basis and the associated Lanczos spectrum of a specific initial operator, namely the GFO corresponding to a one-parameter class of Hamiltonians. Thus, we take the operator $X$  as the initial operator of the algorithm: $\ketc{O}=\ketc{X}=\alpha(rh_0-h_1)$.
The formula for the autocorrelation function of this operator has already been given in the previous section, \eqref{CX_t}, and see eqs. \eqref{CX_cone_int} and \eqref{C_inf_velocity}, respectively, for the explicit expressions for the time-dependent part and the infinite-average value of this correlation function.

From the autocorrelation function of the $X$ operator (see eq. \eqref{CX_t}), it can be seen that the corresponding spectral measure is given by the following expression:\footnote{This is the spectral measure associated with GFO of the LRM model Hamiltonian. Since, in this paper, this is the only operator whose spectral function we are interested in, we shall often refer to it simply as the LRM model spectral measure, without explicitly repeating that this is the one corresponding to the GFO. }
\begin{align}\label{spectral_X}
   \td \mu(\omega)&=\frac{1}{2}F(\omega)\rho_H(\omega/2) ~\td \omega+ C^\infty_X(r)\delta(\omega) ~\td \omega\\&=\frac{(1+r^2)^2|\omega|}{4 \pi r^2 \omega^2}~\sqrt{\Bift{\bift{\frac{\omega}{2}}^2-\beta_1^2}\Bift{\beta_2^2-\bift{\frac{\omega}{2}}^2}} ~\td \omega +C^\infty_X(r)\delta(\omega) ~\td \omega~.
\end{align}
The continuous part of the measure has support over $\omega \in [-2\beta_2,-2\beta_1] \cup   [2\beta_1,2\beta_2] $. 
The total spectral measure has an `atom', i.e., a Dirac mass at $\omega=0$, weighted by the 
infinite-time average value of the two-point correlation function, alongside the continuous part. Therefore, for $r=1$, where the infinite-time average value is zero, the spectral measure consists solely of the continuous part.\footnote{For more complete discussion on the weight of the discrete part of the spectral measure and the polynomials orthonormal with respect to the full measure, as well as the Lanczos coefficients, we refer to Appendix \ref{sec_atom_LC}.} As in the DOS of the Hamiltonian, (the continuous part of the) spectral measure corresponding to the $X$ operator correlation function has a two-cut support on the real line for general values of $r \neq 1$, and the gap closes when $r=1$. Compared with the function $\mc{S}(\omega,r)$ which determines the AGPN (see eq. \eqref{FS_to_correl} below), we see that apart from an overall scaling difference in the continuous part, the discrete delta function part is absent from that expression. 

As we shall see later on in this section, the discrete part plays a crucial role in determining the Lanczos coefficients. If the autocorrelation function of an operator is such that the infinite-time average value is zero, then the coefficient of the discrete part is zero, so that exactly the same spectral function (apart from an overall scaling) determines the AGPN and the Lanczos coefficients. As we have seen above, the squared norm of the static part of the initial operator is the weight of the discrete part. For the GFO, the diagonal elements in the energy basis are given by $X_{nn}=\xi(r) (E_n^2(r)-1)/(2E_n(r))$. Therefore, the static part of the GFO is given in terms of the Hamiltonian by the expression (for $r \neq 1$), 
\begin{equation}
    \bar{X}(r)=\frac{\xi(r)}{2} \bitd{H(r)-H^{-1}(r)}~.
\end{equation}

We also note that, for this spectral measure, the corresponding Cauchy transform can be computed analytically, and the expression is given by
\begin{equation}\label{Gz_dmuomega}
    G_{\mu}(z)=\int_{\mc{S}_\omega}\frac{\td \mu(\omega)}{z-\omega} =\frac{C^\infty_X(r)}{z}+ \frac{(1+r^2)^2}{4 r^2 z}\Bitd{\frac{z^2}{4}-\beta_1(r)\beta_2(r)-\sqrt{\Bift{\frac{z^2}{4}-\beta_1^2(r)}\Bift{\frac{z^2}{4}-\beta_2^2(r)}}}~,
\end{equation}
where the first $1/z$ term comes from the delta function part of the spectral function, whereas the second term is the contribution of the continuous part of the distribution. We have chosen the branch so that in the limit $|z| \rightarrow \infty$, the Cauchy transform vanishes as $1/z$.

\subsubsection{Lanczos coefficients and moments.}
To begin with the computation of the Lanczos coefficients and the orthogonal polynomials corresponding to the LRM spectral measure, we note that for generic values of the Hamiltonian parameter, the spectral measure corresponding to the $X$ operator in \eqref{spectral_X} is of the form \eqref{spectral_X_norm} (here $O=X$ is the initial operator).
Since the Lanczos coefficients remain the same under an overall constant rescaling of the spectral measure, we shall use the second form in \eqref{spectral_X_norm} to compute these.

A standard method of computing the Lanczos coefficients numerically is to compute them from the moments of the spectral measure \cite{viswanath1994recursion, Parker:2018yvk}. For the measure under consideration, it is useful
to write this measure in the angular variables by writing $\omega^2/4=1+\beta(r)\cos \theta$. In terms of this angular variable, the two cuts on the $\omega$ plane map to $\theta \in [0,\pi]$. Taking into account both the cuts of the measure, which map to the same distribution in terms of the angular variable, the final expression for the continuous part of the spectral measure in \eqref{spectral_X} can be written as (note that this is not normalised)
\begin{equation}\label{muc_theta}
    \td \hat{\mu}_{c}(\omega) = \frac{1}{\pi}\frac{\sin^2\theta}{1+\beta \cos\theta} \td \theta~,~~ \theta \in [0,\pi]~.
\end{equation}
Since the spectral measure is symmetric, the odd moments of the distribution vanish, and the even moments are given by 
\begin{equation}
    m^c_{2n}(r)=\frac{4^n}{\pi} I_n~, ~~\text{where}~~ I_n(r)=\int_{0}^\pi (1+\beta(r) \cos 
    \theta)^{n-1} \sin^2\theta ~\td \theta~.
\end{equation}
The expression for the integral $I_n$ for the first few values of $n$ are given by: $I_0=\frac{\pi}{\beta^2(r)}\bift{1-|\gamma(r)|}, I_1=I_2=\frac{\pi}{2}$, where $\gamma(r)=\frac{1-r^2}{1+r^2}$.  For general $n \geq 1$, the expression for the moments can be written in terms of the Catalan numbers,
\begin{equation}
    m^c_{2n}(r)= 4^n \sum_{j=0}^{\lfloor(n-1)/2\rfloor} \binom{n-1}{2j}\binom{2j}{j} \frac{\beta^{2j}(r)}{4^j (2j+2)} = \frac{4^j}{2}\sum_{j}\binom{n-1}{2j}\Bift{\frac{\beta(r)}{2}}^{2j}\mc{C}_j~,
\end{equation}
where $\mc{C}_j=\frac{1}{j+1}\binom{2j}{j}$ are the Catalan numbers.

The first few $b_n$ Lanczos coefficients can be calculated explicitly from the expression for moments written above\footnote{The other set of Lanczos coefficients $a_n=0$, $\forall n$. This follows directly from the fact that, for a Hermitian initial operator, the auto-correlation function $C_0(t)$, defined through the Hilbert-Schmidt inner product (i.e., the infinite-temperature thermal correlation function), is real and an even function. The corresponding spectral measure is therefore even and hence, $a_n=0$.}, however, we first note that the $m^c_n$ above are the moments computed only from the continuous part of the full spectral measure, and we also need to take into account the atom at $\omega=0$. This delta function contributes only to $m^c_0$, and it can be checked that $m^c_0+C^\infty_X(r)=1$, as should be due to the normalisation of the spectral measure, whereas the higher moments $n \geq 1$ remain unchanged ($m_n^c=m_n $, for $n \geq 1$). The expressions for the next two order moments are given by $m_2=2$ and $m_4=8$, and both are independent of the parameter $r$. This indicates that the first two $b_n$ coefficients are independent of $r$, and are equal: $b_1=\sqrt{m_2}=\sqrt{2}$ and $b_2=\sqrt{\frac{m_4}{m_2}-b_1^2}=\sqrt{2}$.  

We can also derive the following bound on the value of the $b_n$ coefficients. Noticing that $b_{n}=\avgc{O_{n}|\mc{L}|O_{n-1}}$, we have,
\begin{equation}
    b_n=\int_{\mc{S}_\omega} \omega P_{n}(\omega)P_{n-1}(\omega) ~\td \mu(\omega) \leq \text{sup}~|\omega|~,
\end{equation}
since $P_n(\omega)$ are the  polynomials orthogonal with respect to the measure $\td \mu(\omega) $, and in the above formula, $\omega$ is in the support of the spectral function. Noting that the endpoints of the support of the spectral functions are located at $\omega \in [-2\beta_2,-2\beta_1] \cup   [2\beta_1,2\beta_2] $ (including zero, in the case when $r=1$), we have the following bound $0<b_n\leq 2\beta_2(r)$. Furthermore, noting that $\beta_2^2=1+\beta$, and $\beta \leq 1$, so that $\beta_2 \leq \sqrt{2}$, we have $0<b_n\leq 2\sqrt{2}$. We can also determine a sharper bound as follows: since $a_n=0$, we have the following relation 
\begin{equation}
    b_n^2+b_{n+1}^2=\avgc{\mc{L}O_n|\mc{L}O_n} = ||\mc{L}O_n||^2=\int_{\mc{S}_\omega} \omega^2 P_n^2(\omega) ~\td \mu(\omega) \leq 4 \beta_2^2(r)~.
\end{equation}

In the following, we shall describe a general mathematical procedure based on orthogonal polynomials which will be used to derive the expression for the Lanczos coefficients of all orders, and compare with the numerical results obtained from the moments of the spectral measure.\footnote{When we were working on the material presented in this section, the work \cite{Murugan:2026rfa} appeared, which studied in detail how the global topology of the spectral measure determines the structure of the Lanczos coefficients sequence. By employing the Riemann-Hilbert formulation of orthogonal polynomials,  the authors showed that a gapped spectrum gives rise to a quasiperiodic sequence of Lanczos coefficients, and verified this in the SSH model and its variants. 
However, as far as we are aware, this work has not used the polynomial mapping from polynomials that are orthogonal with respect to a measure supported on several intervals to polynomials orthogonal with respect to a measure supported on a single interval -- a very powerful and well-known method in the theory of orthogonal polynomials that we utilise in this paper to derive the exact expression for the Lanczos coefficients. Furthermore, we apply this mathematical procedure to a one-parameter generalised LRM model which was introduced in our previous work \cite{Lrmt1}, generalising the model proposed in \cite{Pollock:2025acf}. In this context, we also refer to \cite{turchi1982band, pettifor2012recursion} for related older works.}

\subsection{Lanczos coefficients and orthogonal polynomials for $r=1$}\label{ssec_lanczos_r1}
We first consider the case with $r=1$, for the reason that in this case the spectral measure in \eqref{spectral_X_norm} has support on a single interval on the $\omega$ axis, and furthermore, since $C^\infty_X(r=1)=0$, the measure is fully continuous. In the next subsection, we shall discuss the general mathematical theory of polynomial mappings to deal with measures and hence orthogonal polynomials supported on several cuts on the real line.
However, for tackling the $r=1$ case, we do not need this general theory. 

When $r=1$, the spectral measure reduces to a Wigner semicircle distribution 
\begin{equation}\label{spectral_r1}
    \td \mu_{c}(\omega) = \frac{1}{4 \pi } \sqrt{8-\omega^2} ~\td \omega~,
\end{equation}
with the radius $R=2\sqrt{2}$. The orthogonal polynomials associated with the semicircle measure are the Chebyshev polynomials of the second kind \cite{szeg1939orthogonal, chihara2011introduction}. The standard Chebyshev polynomials of the second kind $U_n(x)$ satisfy the following orthogonality condition 
\begin{equation}
    \int_{-1}^{1}U_n(x)U_m(x) \sqrt{1-x^2} ~\td x=\frac{\pi}{2}\delta_{nm}~,
\end{equation}
and the corresponding recurrence relation
\begin{equation}\label{Ch2nd_recurrence}
    U_{n+1}(x)=2xU_n(x)-U_{n-1}(x)~.
\end{equation}
For the spectral measure under consideration, \eqref{spectral_r1}, we consider the polynomials $\mbP_n(\omega)=\frac{R^n}{2^n}U_n(\omega/R)$, where $R=2\sqrt{2}$. These satisfy the following orthogonality and recurrence relations, inherited from the Chebyshev polynomials,
\begin{equation}
    \int_{-R}^{R} \mbP_n(\omega) \mbP_m(\omega) ~\Bitd{\frac{2}{\pi R^2}\sqrt{R^2-\omega^2}} ~\td \omega=\frac{R^{2n}}{2^{2n}}\delta_{mn}~,
\end{equation}
and 
\begin{equation}
   \omega \mbP_{n}(\omega) =\mbP_{n+1}(\omega)+\frac{R^2}{4}\mbP_{n-1}(\omega)~.
\end{equation}
Comparing this relation with the general formula for the recurrence relation for the monic polynomials in \eqref{recurrence_monic}, we see that the diagonal Lanczos coefficients all vanish, $a_n=0$, and the off-diagonal Lanczos coefficients are all equal to a constant $b_n=R/2=\sqrt{2}$. 

We note that the constant Lanczos sequence also appears in the context of the $N \rightarrow \infty $ limit of random matrix theories, such as a Hamiltonian drawn from the GUE, and the initial operator is a traceless normalised operator, which can be a fixed operator or a random Hermitian matrix drawn independently from a GUE \cite{Tang:2023ocr}. The constant value of the $b_n$ sequence is fixed by the radius of the semicircle DOS of the GUE. We refer to this reference for comparison of  Lanczos coefficients of RMT with realistic chaotic systems, such as the one- or two-dimensional Ising model with longitudinal and transverse magnetic field.

\subsection{Polynomial mapping method and multi-cut spectral measure}\label{ssec_Tmap_theory}
Having discussed the simpler $r=1$ case above, we now turn to the more general case of $r \neq 1$, where the spectral function has support over two disjoint intervals on the real line. In the following, we first elaborate on the general theory of polynomial mapping, which reduces the problem of dealing with polynomials orthogonal with respect to a measure supported over multiple disjoint intervals to the polynomials orthogonal with respect to a simpler measure supported on a single interval. We then apply this general mathematical theory to the specific case of the spectral measure obtained from the autocorrelation function $C_X(t)$ (see eq. \eqref{spectral_X}), and derive the expression for the associated Lanczos coefficients in \S \ref{ssec_cont_LC}.

\textbf{Theory of polynomial mapping: Spectrum with continuous support.}
Consider a set of polynomials that are orthogonal with respect to a measure ($\mu_c(y)$) having a support on several intervals on the real line (let us denote this support as $y \in \mc{E}$). Our goal, from the perspective of the present paper, will be to find the recurrence coefficients for this set of polynomials. An approach to tackle this problem, which has been studied widely in mathematics literature, is to find a polynomial function $T(x)$ (of degree, say, $N$) which maps the support $\mc{\mc{E}}$ to a convenient set, such as $\mc{E}_0 = [-1,1]$, and therefore obtain polynomials orthogonal with respect to the latter measure. Then, using the relation between the orthogonal polynomials before and after the transformation, the required Lanczos coefficients can be obtained. 

In the following, we shall describe this procedure in general terms, and then apply it for the measure in \eqref{spectral_X_norm} under consideration, which has support over two disjoint intervals on the frequency for generic values of $r$. In our discussion, we shall primarily follow the well-known work \cite{geronimo1988orthogonal}. We also refer to \cite{geronimo1986orthogonal, marcellan1999orthogonal, aptekarev1986asymptotic, bessis1983orthogonality, barrucand1966cubic, bessis1988function} for some related works from the mathematics literature. 

\begin{figure}[h!]
		\centering
          \begin{tabular}{c}
		\includegraphics[width=0.7\textwidth]{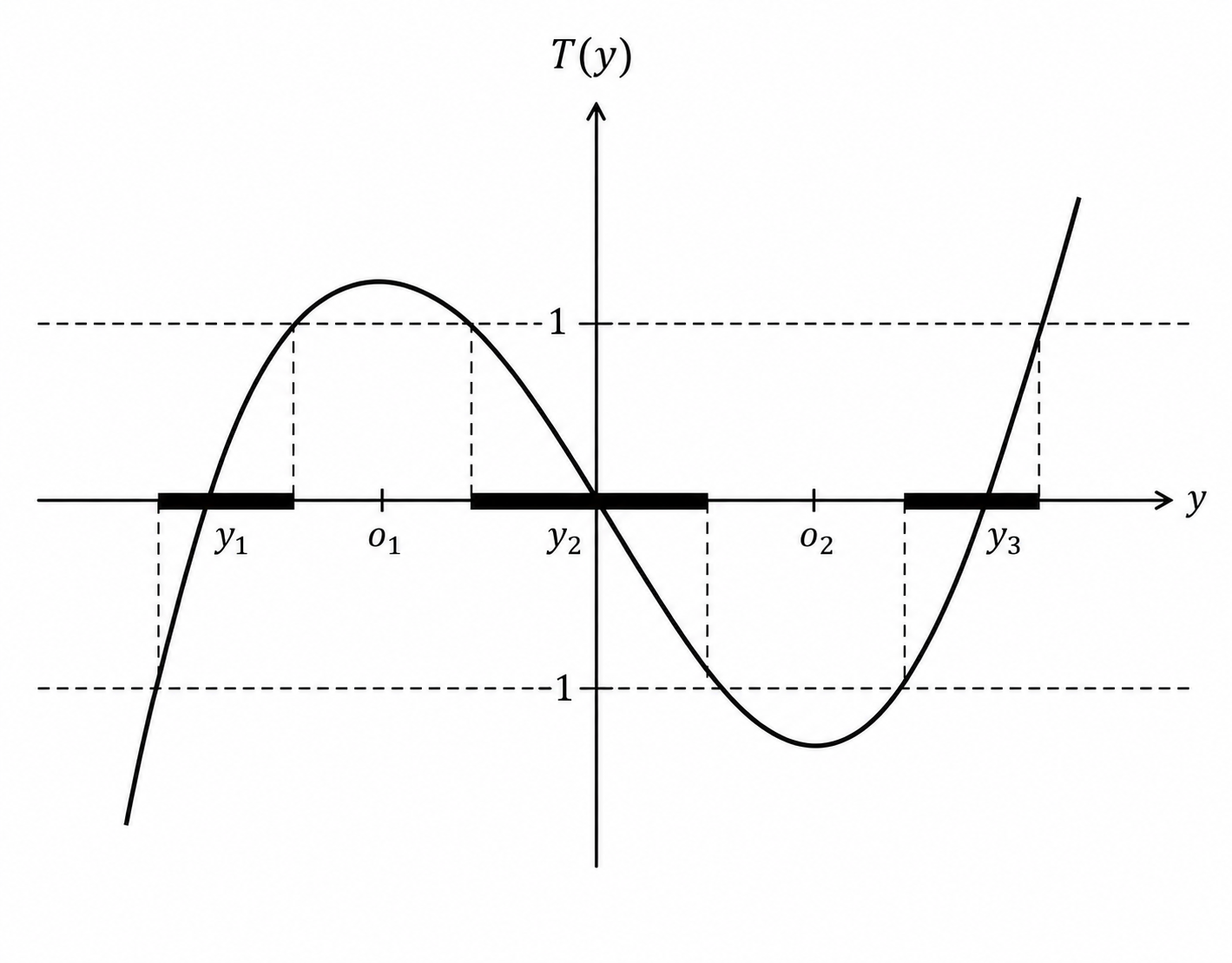}
        \end{tabular}
		\caption{An illustration of the polynomial function mapping $T$ (adapted from Fig. 1 of \cite{geronimo1988orthogonal}). The set $\mcE=T^{-1}([-1,1])$ is shown by bold black lines, and $o_i$ indicate the zeros of the derivative of the polynomial function. For the spectral function of the $X$ operator in the present context of the LRM model, the polynomial mapping $T(y)$ is a quadratic even function which maps the two-cut continuous part of the distribution to a continuous distribution supported on $\mcE_0=[-1,1]$.} 
		\label{fig:polynomial_map}
	\end{figure}

Let us denote the probability measure supported on the interval $\mc{E}_0$ to be $\mu_0(x)$, $x \in \mc{E}_0$. For the purposes of the present paper, we shall assume that this distribution is continuous and normalised to unity. The sequence of polynomials defined in this interval and orthonormal with respect to $\mu_0(x)$ is denoted as $p_n(x, \mu_0)$,\footnote{As is common in mathematics literature, we write in the argument of the polynomials which are orthogonal with respect to a given measure, both the variable and the measure. However, when it is clear from the context what the underlying measure is, we shall often omit the measure from the argument. } i.e., 
\begin{equation}\label{orthogonality_pn}
    \int_{\mc{E}_0} p_n(x, \mu_0)p_m(x, \mu_0) ~\td \mu_0(x) = \delta_{mn}~,~~m,n \geq 0~.
\end{equation}
Next, consider a polynomial $T$ of degree $N$ having real and simple zeros on the real line. If $|T(o_j)|\geq1$, where $o_j, j=1,2,\cdots N-1$ denote the (ordered) zeros of the derivative $T^\prime(y)$, then it is easy to see from Fig. \ref{fig:polynomial_map} that there exists 
a unique sequence of closed intervals $\{\mc{E}_i\}, i=1,2, \cdots N$, such that (i) $T(y)=[-1,1]$ for $y \in \mc{E}_i$ (i.e., $y=T^{-1}(x), x\in \mc{E}_0$, the map $T$ maps each interval $\mcE_i$ monotonically onto $[-1,1]$), (ii) $y_i \in \mc{E}_i$, (iii) and $E_i \cap E_{i+1}, i=1,2 \cdots N-1$ contains at most one point \cite{geronimo1988orthogonal}. Here, $y_i$ denote the zeros of the polynomial function $T(y)$, and $\mcE_i, i=1,2, \cdots N$ denote the inverse branches of $T^{-1}(\mc{E}_0)$ (which we shall collectively denote as $\mcE$, see the illustration in Fig. \ref{fig:polynomial_map}). The class of functions $T(y)$ we need to consider will therefore need to be such that the inverse mapping of $\mc{E}_0$ is a real set. 

Using this mapping, we can now construct a new measure (which we denote as $\mu_c$) having support on several intervals (which are the inverse branches of  $T^{-1}(\mc{E}_0)$) from the original measure $\mu_0$ supported on $\mc{E}_0$ as follows \cite{bessis1983orthogonality, bessis1988function, geronimo1988orthogonal}. Consider a polynomial $W(z)$ of degree $N-1$, so that the rational function $W(z)/(T(z)-x)$ has $N$ simple poles located at $z=z_i=T_i^{-1}(x)$, where $T_i^{-1}, i=1, 2, \cdots N$ denote the complete set of inverse branches of the function $T$, with $T_i^{-1}(\mcE_0)=\mcE_i$. Writing $W(z)/(T(z)-x)$ in partial fraction decomposition, we have\footnote{Since $T(z)$ is a polynomial of degree $N$, while $W(z)$ is a polynomial of degree $N-1$, there is no polynomial part in the expansion, and the LHS goes as $1/z$ with $z \rightarrow \infty$.}
\begin{equation}\label{Wfunction_def}
    \frac{W(z)}{T(z)-x}=\sum_{i=1}^{N}\frac{w_i(x)}{z-z_i}= \sum_{i=1}^{N}\frac{w_i(x)}{z-T_i^{-1}(x)}~,~~~x \in \mcE_0, ~ z \in \mb{C}\setminus \mcE~.
\end{equation}
Here $w_i(x)>0$ and $\sum_{i=1}^{N}w_i(x)=1, i=1,2, \cdots N$. From the expression in \eqref{Wfunction_def}, the weights $w_i(x)$ can be obtained by evaluating the residues to be\footnote{For a given measure $\mu_c$, and the mapping function, the weights $w_i$ can be determined from them. We discuss more on this in the Appendix \ref{sec_weights}} 
\begin{equation}\label{weights1}
    w_i(x)=\frac{W(T_i^{-1}(x))}{T^\prime(T_i^{-1}(x))}~,~~i=1,2, \cdots N.
\end{equation}
A convenient choice for the function $W(z)$ is to set it proportional to the derivative of the polynomial function $T(z)$: $W(z)=N^{-1}T^\prime(z)$, so that the weights are constants and all are equal to $w_i=1/N$. Unless specified otherwise, when we apply this procedure to some specific examples, this is the choice for $W(z)$ that will be used.

With this definition, the measure $\mu_c$ supported on the inverse branches of $T$ is defined such that for all functions $f \in L_1(\mu_c)$ the following relation for the integral of the function $f$ is satisfied \cite{geronimo1988orthogonal}:
\begin{equation}\label{mapping_def}
    \int_{\mcE} f(y) ~\td \mu_c(y)=\sum_{i=1}^{N} \int_{\mcE_0} w_i(x) f\bift{T_i^{-1}(x)} ~\td \mu_0(x)~.
\end{equation}
Therefore, the relation between the new and the old measures under the mapping can be written explicitly as (note that since $\mu_0$ is continuous, here $\mu_c$ also consists only of a continuous part)
\begin{equation}\label{dmu_dmu0}
    \td \mu_c(y)|_{\mcE_i}=w_i(T_i(y)) \td \mu_0(T(y))=\frac{W(y)}{T^\prime(y)}\td \mu_0(T(y))~,~~~y \in \mcE_i~.
\end{equation}
In other words, we have the following relation between the spectral measures before and after the polynomial transformations induced by $T(y)$:
\begin{equation}\label{mu_mu0}
    \mu_c(y)=w_i\bift{T_i(y)}|T^\prime(y)|\mu_0(T(y))~= |W(y)| \mu_0(T(y)),~~~y \in \mcE_i~.
\end{equation}

Next, one can ask how the sets of polynomials that are orthogonal to $\mu_0$ and $\mu_c$ are related to each other. The polynomials orthonormal with respect to $\mu_0(x)$ satisfy the relation \eqref{orthogonality_pn}, whereas the polynomials (denoted as $P_n$) orthonormal with respect to the measure $\mu_c$ satisfy the relation:
\begin{equation}\label{orthogonality_pn2}
    \int_{\mc{E}} P_n(y, \mu_c)P_m(y, \mu_c) ~\td \mu_c(y) = \delta_{mn}~,~~m,n \geq 0~.
\end{equation}
The relation between $p_n$ and $P_n$ is established through the following theorem \cite{bessis1983orthogonality, bessis1988function, geronimo1988orthogonal}:  \textit{Suppose the measures before and after a polynomial transformation $T(y)$ of degree $N$ are related by \eqref{mu_mu0}. Then  two sets of orthonormal polynomials are related by }
\begin{equation}\label{Pn_from_pn}
    P_{Nn}(y,\mu_c)=p_n(T(y),\mu_0)~,~~~n=0,1,2 \cdots~.
\end{equation}
Another interesting relation that can be easily established from the definition is between the Cauchy transforms of the distributions $\mu_c$ and $\mu_0$ that we have defined previously. Putting $f(x)=\frac{1}{z-x}, z \notin \mcE$, in \eqref{mapping_def}, we have the following:
\begin{equation}\label{Gmuc_Gmu0}
  G_{\mu_c}(z)=  \int_{\mcE} \frac{\td \mu_c}{z-y}=\sum_{i=1}^{N} \int_{\mcE_0} w_i(x) \frac{\td \mu_0(x)}{z-T^{-1}(x)} = W(z)G_{\mu_0}(T(z))~.
\end{equation}
Here we have used the relation in \eqref{Wfunction_def} to arrive at the final expression.

Before proceeding further, we note that $T(y)$ being a polynomial of degree $N$, the relation in \eqref{Pn_from_pn} between the two sets of polynomials orthonormal with respect to the two measures does not determine all the new polynomials $P_n(y)$.  As an example, which is directly relevant to our purpose, consider that $T(y)$ is a polynomial of degree two, i.e., $N=2$. In that case, the said relation only determines the even-number polynomials, not the odd ones. Next, we focus on this case and describe how the odd polynomials can be determined in terms of the mapping function $T$.

\textbf{Mapping from two-cut spectral function.}
Let us now focus on the case of the LRMT model, where the spectral function of the $X$ operator, written in \eqref{spectral_X_norm}, has support over two different intervals on the real line when $r \neq 1$. Therefore, the polynomial function $T(y)$ is a quadratic function. Note that to be consistent with the notation used in the general theory of polynomial mapping described above, we shall denote by $y$ the variable before the mapping, which is the frequency for the spectral function of the GFO ($X$), i.e., $\td \mu_c(y)\equiv\td \mu_c(\omega)$. Since this measure is symmetric ($\td \mu_c(-y)=\td \mu_c(y)$), we expect the polynomial function to be also symmetric: $T(-y)=T(y)$.\footnote{Not only the continuous part, but the full spectral measure, including the delta function, is also symmetric.} This furthermore indicates that the corresponding orthogonal polynomials have definite parity: $P_{2n}(-y)=P_{2n}(y)$ and $P_{2n+1}(-y)=-P_{2n+1}(y)$. The even-indexed polynomials are given by the formula in \eqref{Pn_from_pn}: $P_{2n}(y)=p_n(T(y))$. To find out the odd polynomials, we note that since $P_{2n+1}(y)/y$ must be an even function, it can be written as a function of $T(y)$. Therefore, we write the odd-indexed polynomials orthogonal with respect to the measure $\td \mu_c(y)$ to be 
\begin{equation}\label{Pn_odd}
    P_{2n+1}(y, \mu_c)=y Q_n(T(y))~,
\end{equation}
where $Q_n(y)$ is some unknown function to be determined. 

To understand the nature of the functions $Q_n(y)$, we consider the orthogonality relation for the odd-indexed polynomials:
\begin{equation}\label{orthogonality_pn_ODD}
    \int_{\mc{E}} P_{2n+1}(y, \mu_c)P_{2m+1}(y, \mu_c) ~\td \mu_c(y) = \delta_{mn}~,~~m,n \geq 0~.
\end{equation}
By using the formula in \eqref{mapping_def}, along with the choice $w_i=1/2$ (here $N=2$) for convenience, we can rewrite the above integral as 
\begin{equation}
    \int_{\mc{E}} y^2 Q_n(T(y)) Q_{m}(T(y)) ~\td \mu_c(y) =\delta_{mn} \rightarrow  \int_{\mc{E}_0} \bift{T^{-1}(x)}^2 Q_n(x) Q_{m}(x) ~\td \mu_0(x) =\delta_{mn}~,~~ m,n \geq 0~.
\end{equation}
The final equality indicates that the functions $Q_n(x)$ are nothing but polynomials that are orthogonal with respect to a new measure $\td \tilde{\mu}_c(x)= \bift{T^{-1}(x)}^2\td \mu_0(x)$. Denoting these polynomials to be $\tilde{P}_n(x,\tilde{\mu}_c) $, we have that the odd-indexed polynomials that are orthogonal with respect to the measure $\td \mu_c(y)$ are given by
\begin{equation}\label{odd_Pnc}
    P_{2n+1}(y, \mu_c)=\mc{N}_n y \tilde{P}_n(T(y),\tilde{\mu}_c)~,
\end{equation}
where $\mc{N}_n$ are normalisation constants. 

This concludes our discussion on the general theory of polynomial mapping to study the properties of polynomials orthogonal with respect to the measure supported on several intervals, here streamlined for the specific case where the support of the measure is over two distinct intervals over the real frequency line. We now apply this procedure for the LRMT case, where the spectral function of the $X$ operator is given in \eqref{spectral_X}. 

\subsection{Lanczos coefficients for the continuous part of the spectral measure}\label{ssec_cont_LC}
In the above discussion, we had assumed that the measure $\td \mu_0$ has a single continuous support, without any discrete Dirac masses. Therefore, the transformed measure $\td \mu_c$ also has the same property. In this section, therefore, we shall calculate the Lanczos recurrence coefficients associated with the continuous part $\td \mu_c(y=\omega)$ of the LRM model $X$ operator spectral measure, whose explicit expression can be read off from eq. \eqref{spectral_X}.\footnote{A comment on the notation is in order here. From the previous subsection, we labelled the variable in the argument of the spectral measure to be $y$. It is to be kept in mind that this is the same as the frequency variable $\omega$ we have used earlier. These two shall be used interchangeably in the rest of the paper.} In the next section, we shall take into account the delta function at $y=0$ through the so-called Uvarov modification procedure, and derive the corrected Lanczos coefficients associated with the full measure $\td \mu$. 

To begin with, we first find the quadratic mapping function, whose inverse function maps $\mcE_0=[-1,1]$ to $\mcE=[-2\beta_2,-2\beta_1] \cup   [2\beta_1,2\beta_2] $. Therefore, the mapping should satisfy the conditions $T(\pm 2 \beta_1)=-1$ and $T(\pm2\beta_2)=1$. Starting from a general quadratic function of $y$, a little inspection incorporating these conditions shows that the required function is given by 
\begin{equation}\label{T_map_LRMT}
    T(y)=\frac{1}{\beta_2(r)^2-\beta_1(r)^2}\Bitd{\frac{y^2}{2}-\bift{\beta_1(r)^2+\beta_2(r)^2}}=\frac{1}{4 \beta(r)} \bitd{y^2-4}~.
\end{equation}
The mapping condition $T(y)=x$ implies that $y^2=4(\beta(r)x+1)$, and hence $T^\prime(y)=y/(2\beta(r))=\pm \sqrt{\beta(r)x+1}/\beta(r)$ for two branches. 

Next, start from the continuous part of the spectral measure under consideration, which is given, in the notation used in the present section, by 
\begin{equation}\label{muc_LRMT_z}
    \td \mu_c(y)=\frac{1}{ \pi M_c(r) \beta(r)^2 |y|}~\sqrt{\Bift{\bift{\frac{y}{2}}^2-\beta_1^2(r)}\Bift{\beta_2^2(r)-\bift{\frac{y}{2}}^2}} ~\td y~.
\end{equation}
Since the functional form of the infinite-time average of the correlation function $C^\infty_X(r)$ and hence the function $M_c(r)$ depends on whether $r$ is greater or less than unity, it is convenient to introduce a variable $v=\text{min}(r, r^{-1})$ (note that $v\leq 1$), so that the expression for these two quantities can be written compactly as 
\begin{equation}\label{C_int_Mc}
    C^\infty_X(v)=\frac{1-v^2}{2}~,~~\text{and}~~M_c(v)=\frac{1+v^2}{2}~,~~\text{where }~~v=\text{min}(r, r^{-1})~.
\end{equation}

Now, with the mapping function in \eqref{T_map_LRMT}, and the above spectral function, using the relation \eqref{mu_mu0} between the old and new measures\footnote{As we have mentioned before, here we shall set $W(z)=N^{-1}T^\prime(z)$, with $N=2$. }, after a bit of algebra, we arrive at the following expression for the measure $\td \mu_0$ supported on the interval $\mcE_0=[-1,1]$
\begin{equation}\label{BS_measure}
    \td \mu_0(x)=\frac{2}{\pi} \frac{\sqrt{1-x^2}}{1+2vx+v^2}~\td x~.
\end{equation}
Note that, since the measure $\td \mu_c(y)$ has support on two intervals, we need to consider the contribution of both of them in calculating $\td \mu_0(x)$. In the present case, since the continuous part is symmetric around $y=0$, both the intervals contribute equally to the measure $\td \mu_0(x)$.\footnote{As we shall show in Appendix \ref{sec_dmu0_MPdist}, this distribution is related to the Marchenko-Pastur (MP) distribution under a scaling of the variable $x$.} As a special case, when $r=1$, we have $v=1$, and hence the above transformed measure reduces to $\td \mu_0(x)|_{r=1}=\frac{1}{\pi}\sqrt{\frac{1-x}{1+x}}$. This is known as the Jacobi weight. We also note that the Cauchy transform of the distribution in \eqref{BS_measure} can be calculated analytically, and its final expression is given by\footnote{Note that the function $\beta(r)$ is unchanged under the mapping $r \rightarrow 1/r$,  $\beta(r)=\beta(1/r)=2v/(1+v^2)\equiv \beta(v)$. Also, even though it might seem that there is a pole in the Cauchy transform at $z=-1/\beta$ indicating an atom, a transformation to a new coordinate $w=z-\sqrt{z^2-1} $ shows that the $G_{\mu_0}$ transform to $G_{\mu_0}(w)=2w/(1+vw)$. }
\begin{equation}\label{Cauchy_BS}
    G_{\mu_0}(z)=\frac{2}{v^2+1}\frac{1}{\beta(v)z+1}\bift{v+z-\sqrt{z^2-1}}~.
\end{equation}

For general values of $r \neq 1$, the spectral measure in \eqref{BS_measure} belongs to a general class of measures, which is known in the mathematics literature as the Bernstein-Szego weight, and the orthogonal polynomials orthogonal with respect to this measure are known as the Bernstein-Szego polynomials \cite{szeg1939orthogonal} (see also \cite{peherstorfer1990bernstein, peherstorfer1991bernstein, milovanovic2023symbolic} for some works related to our present discussion). 

For our purposes in the present section, we are interested in finding the polynomials $p_n(x, \mu_0)$ which are orthonormal with respect to this measure, and the recurrence coefficients from the three-term recurrence relation satisfied by these polynomials
\begin{equation}\label{pnx_recurrence}
    xp_n(x)=a_n^{(0)}p_n(x)+b_{n+1}^{(0)}p_{n+1}(x)+b_{n}^{(0)}p_{n-1}(x)~,
\end{equation}
where we have denoted the corresponding recurrence coefficients with a superscript to distinguish them from those of the orthonormal polynomials associated with the measure $\td \mu(z)$.

As before, it is useful to introduce an angular variable, through the definition $x=\cos \vartheta$, so that the measure in \eqref{BS_measure} reduces to 
\begin{equation}\label{mu0_theta}
    \td \mu_0(\vartheta)=\frac{2}{\pi} \frac{\sin^2 \vartheta}{|1+ve^{i\vartheta}|^2} \td \vartheta~, ~~~\vartheta \in [0,\pi]~,
\end{equation}
and hence the orthonormality condition is given by 
\begin{equation}
    \frac{2}{\pi} \int_{0}^{\pi} \td \vartheta~\frac{\sin^2 \vartheta}{|1+ve^{i\vartheta}|^2} p_n(\cos \vartheta) p_m(\cos \vartheta)=\delta_{mn}~,~~m,n \geq 0~.
\end{equation}

As is known, the BS polynomials in this case can be written in terms of the Chebyshev polynomials of the second kind $U_n(\cos \vartheta)=\frac{\sin[(n+1)\vartheta]}{\sin \vartheta}$, which are orthonormal with respect to the measure $\td \mu_{W}=\frac{2}{\pi} \sqrt{1-x^2} \td x=\frac{2}{\pi} \sin^2\vartheta ~\td \vartheta$. For the present measure in 
\eqref{mu0_theta}, the polynomials $p_m(\vartheta)$ are given in terms of the Chebyshev polynomials of the second kind through the relation
\begin{equation}
    p_n(x)=U_n(x)+vU_{n-1}(x) ~~~\rightarrow~~ p_m(\vartheta)=\frac{1}{\sin \vartheta} \Bitd{\sin\bitd{(n+1)\vartheta}+v \sin (n \vartheta)}~.
\end{equation}

As can be directly checked, these polynomials $p_m(\vartheta)$ satisfy the correct orthonormality relation, since, 
\begin{equation}
    \braket{p_m(\vartheta),p_n(\vartheta)}= \frac{2}{\pi} \int_{0}^{\pi} \td \vartheta~\frac{1}{|1+ve^{i\vartheta}|^2} \Bitd{\sin\bitd{(n+1)\vartheta}+v \sin (n \vartheta)}\Bitd{\sin\bitd{(m+1)\vartheta}+v \sin (m \vartheta)} = \delta_{mn}~.
\end{equation}

From the recurrence relation for the $U_n(x)$, we can derive the following recurrence relation for the polynomials $p_n(x)$:
\begin{equation}
    2xp_n(x)=p_{n+1}(x)+p_{n-1}(x)~,~~n \geq 1~,~~\text{and}~~p_0(x)=1~.
\end{equation}
We can determine the Lanczos recurrence coefficients from this relation by comparing with the general form \eqref{pnx_recurrence}. To determine $a_0^{(0)}$, we note that when $n=0$, the recurrence relation gives, $xp_0(x)=a_0^{(0)}p_0(x)+b_1^{(0)}p_1(x)$. Now taking an inner product with $p_0(x)$, we have 
\begin{equation}
    a_0^{(0)}=\frac{2}{\pi} \int_{0}^{\pi} \td \vartheta~\frac{\sin^2 \vartheta \cos \vartheta}{|1+ve^{i\theta}|^2} =-\frac{v}{2}~.
\end{equation}
Therefore, the final expressions for the Lanczos recurrence coefficients associated with the BS class of polynomials $p_n(x)$ under consideration are given by
\begin{equation}\label{Lanczos_mu0}
  a_n^{(0)}=0~,~~b_n^{(0)}=\frac{1}{2}~,~~\text{for}~~n \geq 1~,~~\text{and}~~a_0^{(0)}=-\frac{v}{2}~.
\end{equation}
This completes our first task of determining the Lanczos coefficients for the polynomials orthonormal with respect to the measure $\td \mu_0$. The next step is to find out the new polynomials under the mapping function $T(y)$ in \eqref{T_map_LRMT}, and the corresponding Lanczos coefficients. 

To this end, we denote the polynomials orthonormal with respect to the continuous part of the full spectral measure (i.e., $\td \mu_c(y)$) of the LRM model $X$ operator as $P^c_n(y, \mu_c(y))$, and write the corresponding recurrence relation as 
\begin{equation}\label{Pnc_recurrence}
    yP^c_n(y, \mu_c(y))=l_{n+1}P^c_{n+1}(y, \mu_c(y))+l_nP^c_{n-1}(y, \mu_c(y))~.
\end{equation}
Note that since the measure $\td \mu_c(y)$ is symmetric, we have set the diagonal Lanczos coefficients to zero. Next, we connect the new Lanczos coefficients $l_n$ with the old ones $a_n^{(0)}$ and $b_n^{(0)}$ using the following procedure.

Using the recurrence relation \eqref{Pnc_recurrence} for these even polynomials, multiplying both sides by $y$ and finally substituting $yP^c_{2n+1}(y)$ and $yP^c_{2n-1}(y)$ from the recurrence relation \eqref{Pnc_recurrence}, we arrive at the following relation\footnote{As before, we omit explicitly writing the measure in the argument of the orthogonal polynomials to simplify the notation.}
\begin{equation}
    y^2P^c_{2n}(y)=l_{2n+1}l_{2n+2}P^c_{2n+2}(y) + (l_{2n+1}^2+l_{2n}^2)P^c_{2n}(y)+l_{2n}l_{2n-1}P^c_{2n-2}(y)~.
\end{equation}
Another expression for $y^2P^c_{2n}(y)$ can be derived as follows. From the relation in \eqref{Pn_from_pn}, the even polynomials associated with the continuous measure are given by $P^c_n(y, \mu_c(y))=p_n(T(y), \mu_0)$. Using this relation, and noting that $y^2=4(\beta(v)T(y)+1)$ (from \eqref{T_map_LRMT}), we have 
\begin{equation}
    y^2P^c_{2n}(y)= 4 \beta(v) b_{n+1}^{(0)}P^c_{2n+2}(y)+4(\beta(v) a_n^{(0)}+1)P^c_{2n}(y)+ 4 \beta(v) b_n^{(0)}P^c_{2n-2}(y)~.
\end{equation}
Now, comparing the last two expressions for $y^2P^c_{2n}(y)$, we have the following relations between the old and new Lanczos coefficients: 
\begin{equation}
    l_{2n+1}l_{2n+2}=4 \beta(v) b_{n+1}^{(0)}~,~~l_{2n+1}^2+l_{2n}^2=4(\beta(v) a_n^{(0)}+1)~,~~l_{2n}l_{2n-1}= 4 \beta(v) b_n^{(0)}~.
\end{equation}
These relations can be used to determine the new Lanczos coefficients from the knowledge of the old ones, which we have already obtained in \eqref{Lanczos_mu0}. For $n \geq 1$, since, $b_n^{(0)}=\frac{1}{2}$ and $a_n^{(0)}=0$, we have, 
\begin{equation}\label{ln_constraints}
     l_{2n+1}l_{2n+2}=2 \beta(v)~,~~~l_{2n+1}^2+l_{2n}^2=4~,~~ n \geq 1~.
\end{equation}
On other hand, setting $l_0=0$, as is convenient, we have for $n=0$, $l_1^2+l_0^2=4(1+\beta a_0^{(0)})$, and hence, $l_1=2/\sqrt{1+v^2}$. This indicates that $l_2=(2v)/\sqrt{1+v^2}$. All the subsequent $l_n$, as constrained by the conditions in \eqref{ln_constraints}, therefore, are alternating for even and odd values of $n$, and selected by the initial values $l_1$ and $l_2$, are  given by
\begin{equation}\label{ln_final}
    l_{2n+1}(v)=\frac{2}{\sqrt{1+v^2}}=\beta_2+\beta_1~,~~~l_{2n+2}(v)=\frac{2v}{\sqrt{1+v^2}}=\beta_2-\beta_1~,~~n=0,1,2\cdots~.
\end{equation}
These expressions already show that the even- and odd-index Lanczos coefficients, associated with the polynomials which are orthogonal with respect to the measure $\td \mu_c$, get split into two different constant sequences.\footnote{Note that the even-indexed coefficients for $r<1$ are the same as the odd-indexed ones with $r>1$, and vice versa.} However, as we have mentioned previously, we have not taken into account the discrete delta function in the full spectral measure, \eqref{spectral_X}. We shall show below that, when this is properly taken into account, even though the even- and odd-index Lanczos coefficients split into two different sequences, they are not constants, but rather depend on the index $n$. Only for large values of $n$, these two sequences asymptotically go to the constant values in \eqref{ln_final}. 

As a consistency check, when $r=v=1$, the discrete part of the spectral measure vanishes, and the expressions in \eqref{ln_final} should reproduce the exact result we derived in \S \ref{ssec_lanczos_r1}. Indeed, we see that when $v=1$, both the even and odd sequences of Lanczos coefficients merge into the constant $\sqrt{2}$, thereby reproducing the result derived in \S \ref{ssec_lanczos_r1}. Furthermore, it can be checked that the set of Lanczos coefficients derived above \eqref{ln_final} reproduces the correct expression for the Cauchy transform computed from the continuous part of the measure. To see this, we use the well-known representation of the Cauchy transform as a continued fraction in terms of the Lanczos coefficients \cite{viswanath1994recursion, Parker:2018yvk}. Denoting, $g_c(z)=G_{\mu_c}(z)/M_c(v)$, we see that the quadratic equation satisfied by $g_c(z)$ is given by,
\begin{equation}
    g_c(z)=\frac{1}{z-\frac{l_1^2(v)}{z-l_2^2(v) g_c(z)}}~ \rightarrow ~~l_2^2(v)z g^2_c(z) - \bift{z^2+l_2^2(v)-l_1^2(v)} g_c(z)+z=0~.
\end{equation}
Now using that $l_1^2-l_2^2=4 |\gamma|=4 \beta_1\beta_2$, and choosing the correct branch that decays at infinity, it can be seen that $G_{\mu_c}(z)=M_c(v)g_c(z)$ reproduces the second term in \eqref{Gz_dmuomega}, which is the Cauchy transform of the (unnormalised) continuous part of the measure.

\textbf{Orthogonal polynomials.}
We can find the polynomials orthonormal with respect to the $\td \mu_c(y)$ in terms of the Chebyshev polynomials of the second kind. The even-indexed polynomials $P_{2n}^c(y)=p_n(T(y))=U_n(T(y))+vU_{n-1}(T(y))$, where $U_n(x)$ are the Chebyshev polynomials of the second kind. 
To determine the odd polynomials, we recall that, as we have shown towards the end of \S \ref{ssec_Tmap_theory}, the odd orthogonal polynomials $P_{2n+1}^c(y, \mu_c)$ are related to the polynomials which are orthogonal with respect to a modified measure: $\td \tilde{\mu}_c(x)= \bift{T^{-1}(x)}^2\td \mu_0(x)$. For the quadratic mapping function $T(y)$ used in the present subsection, it can be seen that this modified measure is actually related to the Wigner semicircle distribution, namely, 
\begin{equation}
    \td \tilde{\mu}_c(x) = \frac{4}{1+v^2} \frac{2}{\pi} \sqrt{1-x^2} \td x = l_1^2(v) \td \mu_{W}(x)~.
\end{equation}
Therefore, the polynomials, which are orthonormal with respect to $\td \tilde{\mu}_c(x)$, are the rescaled Chebyshev polynomials of the second kind, $\tilde{P}_n(x,\tilde{\mu}_c) = U_n(x)/l_1$, and hence, the odd-indexed polynomials, which are orthonormal with respect to $\td \mu_c(y)$, are given by $P_{2n+1}^c(y)=\frac{y}{l_1}U_n(T(y))$. To summarise, the orthonormal polynomials are
\begin{equation}
    P_{2n}^c(y)=p_n(T(y))=U_n(T(y))+vU_{n-1}(T(y))~,~~\text{and}~~~P_{2n+1}^c(y)=\frac{y}{l_1}U_n(T(y))~.
\end{equation}

\subsection{Addition of Dirac mass: the Uvarov modification procedure}\label{ssec_discre_LC}
We now take into account the Dirac mass at $y=0$ in the full spectral function of the $X$ operator, and derive the corrected Lanczos coefficients from \eqref{ln_final}. This procedure of finding the connection between two different systems of polynomials, and the corresponding recurrence coefficients, which are orthogonal with respect to two different spectral measures, is known as the Uvarov modification procedure \cite{uvarov1969connection}. For our purposes here, we are interested in a special case where a delta function is added to a continuous distribution as the modification:\footnote{It is important to note that we are changing the notation for spectral measure slightly here. The spectral measure denoted as $\td \mu(y)$ here, unlike the one in \eqref{spectral_X_norm}, is not normalised to unity, but rather has a total mass $(1+\Lambda)=1/M_c$. An overall normalisation constant does not change the Lanczos coefficients. We shall comment on the effect of this normalisation on the orthonormal polynomials towards the end of this subsection, after deriving the modified orthonormal polynomials.}
\begin{equation}\label{mu_z}
    \td \mu(y)=\td \mu_c(y)+ \Lambda(v) \delta(y) ~\td y~.
\end{equation}
For the spectral function under consideration, the expression for the continuous part, having support on two intervals, is given in \eqref{muc_LRMT_z}, and $\Lambda(v)=(1-v^2)/(1+v^2)$. Our goal is to find the new set of polynomials $P_n(y)$ which are orthogonal with respect to the full measure $\td \mu$, from the known ones, $P^c(y)$, which are orthogonal with respect to the continuous part. 

\textbf{Orthogonal polynomials and Lanczos coefficients with Uvarov modification.}
In the following, for completeness, we first describe the Uvarov procedure for the measure in \eqref{mu_z}, without assuming any specific form for it, and then use it to compute the Lanczos coefficients for the specific case of the LRM model with two-cut continuous plus a discrete Dirac mass as the spectral function. 

We start by noticing that the inner products of two functions $f(y)$ and $g(y)$, with respect to the full measure $\td \mu$ and  its continuous part $\td \mu_c(y)$, are  related by the following relation 
\begin{equation}
    \braket{f(y),g(y)}_\mu=\braket{f(y),g(y)}_{\mu_{c}}+\Lambda f(0)g(0)~.
\end{equation}

Next, we derive the relation between two sets of orthogonal polynomials. In the following, we actually use monic polynomials (denoted as $\mbP_n(y)$), and the orthonormal ones ($P_n(y)$) can be easily obtained from the monic ones by scaling with a constant factor. Since the polynomials $\mbP_n(y)$ must be orthogonal to every polynomial of degree $<n$, the `correction' to $\mbP_n^c(y)$ (the monic polynomials orthogonal with respect to $\td \mu_c(y)$), must be a polynomial of degree $<n$. Therefore, we can write
\begin{equation}
    \mbP_n(y)=\mbP_n^c(y)+R_{n-1}(y)~,
\end{equation}
where $R_{n-1}(y)$ is a polynomial of degree at most $n-1$. Both of these sets of monic polynomials satisfy individual recurrence relations of the form \eqref{recurrence_monic}.

We want the condition $\braket{\mbP_n(y), u(y)}_{\mu}=0$ to be satisfied for every polynomial $u(y)$ of degree $<n$.  Substituting 
$\mbP_n(y)$ from above, we have the following condition
\begin{equation}\label{R_n1_inner}
    \braket{R_{n-1}(y), u(y)}_{\mu_c}=-\Lambda \mbP_n(0)u(0)~.
\end{equation}
Now the idea is to write $u(0)$ in terms of the Christoffel-Darboux kernel associated with the monic polynomials $\mbP_n^c(y)$, which satisfy the orthogonality condition
\begin{equation}
    \int_\mcE \mbP_n^c(y) \mbP_m^c(y)~ \td \mu_c(y) = h_n^c \delta_{nm}~. 
\end{equation}
The corresponding \textit{Christoffel-Darboux kernel} is defined as\footnote{If one uses the orthonormal polynomials to define the Christoffel-Darboux kernel, then $h_j^c=1$, and we need to replace the monic polynomials by orthonormal ones.}
\begin{equation}\label{CD_kernel}
    K^c_{n}(y_1,y_2):=\sum_{j=0}^{n} \frac{1}{h^c_j} \mbP_j^c(y_1)\mbP_j^c(y_2)~.
\end{equation}
Expanding the polynomial $u(y)$ in the monic polynomial basis ($\mbP_n^c(y)$), it can be easily seen that it has the following value at $y=0$ in terms of the Christoffel-Darboux kernel, 
\begin{equation}
    u(0)=\int_{\mcE} K^c_{n-1}(y,0)u(y) ~\td \mu_c(y)~.
\end{equation}
Substituting this expression for $u(0)$ in \eqref{R_n1_inner}, we have 
\begin{equation}
    R_{n-1}(y)=-\Lambda \mbP_n(0) K^c_{n-1}(y,0)~,
\end{equation}
so that the required expression for the monic polynomials orthogonal with respect to the full measure is given by  
\begin{equation}
    \mbP_n(y)=\mbP_n^c(y)-\Lambda \mbP_n(0) K^c_{n-1}(y,0)~.
\end{equation}
Computing the value of the polynomials at $y=0$, and eliminating $\mbP_n(0)$, we have the following expression for the monic polynomials:
\begin{multline}
\label{Pnc_to_Pn}
   \hspace{2 cm} \mbP_n(y)=\mbP_n^c(y)-\Lambda \frac{\mbP_n^c(0)}{1+\Lambda K^c_{n-1}(0,0)}K^c_{n-1}(y,0)=\mbP_n^c(y)-\Lambda \frac{\mbP_n^c(0)}{\mc{F}_{n-1}}K^c_{n-1}(y,0)~,\\~~\text{with}~~\mc{F}_{n}:=1+\Lambda K^c_{n}(0,0)~.
\end{multline}
This expression shows that since $\mbP_{2k+1}^c(0)=0$, we have $\mbP_{2k+1}(y)=\mbP_{2k+1}^c(y)$, i.e., the odd polynomials are unchanged; only the even polynomials are modified due to the addition of the discrete part.

The modified Lanczos coefficients associated with the polynomials $\mbP_n(y)$ (we denote them as $a_n$ and $b_n$, see the recurrence relation \eqref{recurrence_monic}) can be expressed in terms of those associated with the polynomials $\mbP_n^c(y)$ (we denote the diagonal and off-diagonal coefficients as $l^d_{n}$ and $l_n$, respectively)\footnote{This notation is used to be consistent with the discussion of the previous subsection. Note that here we have in mind the general cases, where the measure is not necessarily symmetric, and hence the associated Jacobi matrix can have non-zero diagonal coefficients, denoted as $l^d_{n}$.} as follows. First, we want to find a relation between the normalisation constants for the two sets of monic polynomials, given respectively as 
\begin{equation}
    h_n^c=\braket{\mbP_n^c(y),\mbP_n^c(y)}_{\mu_c}=\int (\mbP_n^c(y))^2 \td \mu_c(y)~,~~~\text{and}~~~h_n=\braket{\mbP_n(y),\mbP_n(y)}_{\mu}=\int (\mbP_n(y))^2 \td \mu(y)~.
\end{equation}
Using these definitions of $h_n^c$ and $h_n$, and the relation \eqref{Pnc_to_Pn} between the two sets of monic polynomials, after a bit of algebra, we arrive at the following relation
\begin{equation}
    h_n=h_n^c+\Lambda \frac{(\mbP_n^c(0))^2}{\mc{F}_{n-1}}=h_n^c+\Lambda \frac{(\mbP_n^c(0))^2}{1+\Lambda K^c_{n-1}(0,0)}~.
\end{equation}
The constant $\mbP_n^c(0)$ can be eliminated in favour of the Kernel by noting that, from the definition of Kernel (eq. \eqref{CD_kernel}), $K_n^c(0,0)=K_{n-1}^c(0,0)+\frac{(\mbP_n^c(0))^2}{h_n^c}$. Therefore, we have\footnote{If orthonormal polynomials are used to define the Christoffel-Darboux kernel, rather than the monic ones, then the same relation as the following is valid; one just needs to use $h_n^c=1$.  } 
\begin{equation}
    \frac{h_n}{h_n^c}=\frac{\mc{F}_n}{\mc{F}_{n-1}}~ \rightarrow h_n=h_n^c \frac{1+\Lambda K^c_{n}(0,0)}{1+\Lambda K^c_{n-1}(0,0)}~.
\end{equation}
We shall set $K_{-1}^c(0,0)=0$, which is according to convention, so that $\mc{F}_{-1}=1$

The final expression for the off-diagonal $b_n$ Lanczos coefficients is given by
\begin{equation}\label{ln_to_bn}
    b_n=\sqrt{\frac{h_n}{h_{n-1}}}=l_n\frac{\sqrt{\mc{F}_n\mc{F}_{n-2}}}{\mc{F}_{n-1}}=l_n\frac{\sqrt{\bift{1+\Lambda K^c_{n}(0,0)}\bift{1+\Lambda K^c_{n-2}(0,0)}}}{1+\Lambda K^c_{n-1}(0,0)}~.
\end{equation}
This expression shows that, knowing the Christoffel-Darboux kernel at $(0,0)$, we can derive the Uvarov-modified $b_n$ Lanczos coefficients from the Lanczos coefficients associated with the continuous part of the measure. 

The previous relation gives the $b_n$ Lanczos coefficients. The $a_n$ Lanczos coefficients can be derived as follows. Consider expanding the monic polynomials $\mbP_n^c(y)=y^n+c_{n}y^{n-1}+ \cdots$, and substitute in the recurrence relation \eqref{recurrence_monic}. Comparing coefficients of $y^n$ on both sides of the recurrence relation, we see that $a_n=c_n-c_{n+1}$. Therefore, we only need to know the coefficient of $y^{n-1}$ in the monic polynomial expansion to find out the $a_n$ Lanczos coefficients.   To this end, we use the relation \eqref{Pnc_to_Pn}  between the two sets of monic polynomials, and note that since $K^c_{n-1}(y,0)=\sum_{j=0}^{n-1} \mbP_j^c(y)\mbP_j^c(0)/h_n^c$, only the term with $j=n-1$ can have $y^{n-1}$ in this sum. Furthermore, since $\mbP_{n-1}^c(y)$ is monic, we can write $K^c_{n-1}(y,0)=\frac{1}{h_{n-1}^c}\mbP_{n-1}^c(0)y^{n-1}+\cdots$, so that the coefficient of $y^{n-1}$ in $\mbP_{n}(y)$ is given by
\begin{equation}
    c_n=c_n^c-\Lambda \frac{\mbP_{n}^c(0)}{\mc{F}_{n-1}}\frac{\mbP_{n-1}^c(0)}{h_{n-1}^c}~,
\end{equation}
where $c_n^c$ denotes the coefficient of $y^{n-1}$ in the monic polynomial $\mbP_{n}^c(y)$. Therefore, the $a_n$ Lanczos coefficients are given, in terms of the old diagonal recurrence coefficients $l^d_n$, through the formula
\begin{equation}\label{lnd_to_an}
    a_n=l^d_n + \Lambda \frac{\mbP_{n+1}^c(0)}{\mc{F}_{n}}\frac{\mbP_{n}^c(0)}{h_{n}^c}-\Lambda \frac{\mbP_{n}^c(0)}{\mc{F}_{n-1}}\frac{\mbP_{n-1}^c(0)}{h_{n-1}^c}~.
\end{equation}

The relation we derived in \eqref{Pnc_to_Pn} relates the monic orthogonal polynomials. For completeness, we note that the relation between the orthonormal polynomials can be determined following a similar method, or directly from \eqref{Pnc_to_Pn} by dividing both sides by $\sqrt{h_n^c}$ and normalising. As in the monic polynomials case, the odd-indexed orthonormal polynomials $P_n(y)$, $n=2k+1$
remain unchanged, i.e., $P_{2k+1}(y)=P_{2k+1}^c(y)$. On the other hand, the even-indexed polynomials after the addition of the discrete part are  given by
\begin{equation}\label{Pn_Pnc_norma}
    P_{2k}(y)= \frac{1}{\sqrt{\mc{F}_{2k-1}\mc{F}_{2k}}}\Bitd{\mc{F}_{2k-1} P_{2k}^c(y)+\frac{\Lambda l_{2k}}{y} \bift{P_{2k}^c(0)}^2 P_{2k-1}^c(y)}~.
\end{equation}
Before proceeding further to apply the above procedure for the LRM model, here we comment on one further relevant point. The polynomials $P_n(y)$ we have obtained here are normalised with respect to the spectral measure \eqref{mu_z}, which has a total mass of $(1+\Lambda)=1/M_c$. On the other hand, the LRM model spectral function in \eqref{spectral_X_norm} contains an overall $M_c$ factor, which makes it normalised to unity. Let us denote the polynomials orthonormal with respect to this unit mass measure by $P_n^N(y)$, which are therefore related to the above-determined ones through the relation $P_n^N(y)=P_n(y)/\sqrt{M_c}$.  

\textbf{Application for the $X$ operator spectral function of the LRM model. }
We now apply the Uvarov modification procedure described above for the full spectral function of the $X$ operator of the LRM model given in \eqref{mu_z}, and derive the final expressions for the Lanczos coefficients. 

We begin by noticing that, since the spectral measure $\td\mu_c(y)$ in an even function of $y$, the corresponding monic polynomials have definite parity, namely, $\mbP_{2n}(-y)=\mbP_{2n}(y)$, and $\mbP_{2n+1}(-y)=-\mbP_{2n+1}(y)$. Therefore, the odd monic polynomials $\mbP_{2n+1}(y)$ vanish at $y=0$. Now, from the relation in \eqref{lnd_to_an}, we see that the `modification' terms, namely, the second and third terms in the said equation, depend on the value of the odd monic polynomials $\mbP_{2n+1}(y)$ at $y=0$ for all values of $n$. Hence, $a_n=l_n^d=0$ for the $X$ operator spectral measure due to its symmetry. 

Next, we note that, for the same reason that the odd-indexed monic polynomials associated with the continuous measure $\td \mu_c$ vanish at zero, the corresponding 
Christoffel-Darboux kernel, evaluated at $y_1=0, y_2=0$ changes only when an even-indexed polynomial is added, i.e., 
\begin{equation}
    K_{2n}^c(0,0)=K_{2n+1}^c(0,0)~,~~\text{and}~~K_{2n}^c(0,0)=K_{2n-1}^c(0,0)+\frac{1}{h_{2n}^c}(\mbP_{2n}^c(0))^2~.
\end{equation}
According to the formula \eqref{ln_to_bn}, we need to evaluate the value of $K_{n}^c(0,0)$, which, in turn, can be obtained knowing the values of the monic polynomials at $y=0$: $\mbP_{n}(0)$.  However, since we already know the explicit expressions for the recurrence coefficients $l_n$, it is easier to employ the corresponding orthogonal polynomials which satisfy a recurrence relation of the form \eqref{recurrence_orthonormal}, with the diagonal coefficients zero, and the off-diagonal ones given by \eqref{ln_final}. 

Substituting $y=0$ in the three-term recurrence relation for the orthonormal polynomials, and using the Lanczos coefficients derived in \eqref{ln_final}, we have 
\begin{equation}
    P^c_{2m}(0)=-\frac{l_{2m-1}}{l_{2m}} P^c_{2m-2}(0) = -\frac{1}{v}P^c_{2m-2}(0)~.
\end{equation}
Now since, $P^c_{0}(y)=1$, repeating the above relation, we have $P^c_{2m}(0)=(-1/v)^m$, so that the Christoffel-Darboux kernel evaluated at $y_1=0, y_2=0$ is given by
\begin{equation}
    K_{2n}^c(0,0)=K_{2n+1}^c(0,0)=\sum_{j=0}^{n} \bift{P^c_{2j}(0)}^2=\sum_{j=0}^{n}(-1/v)^{2j}=\frac{v^{-2n}-v^2}{1-v^2}~.
\end{equation}
Therefore, 
\begin{equation}
    \mc{F}_{2n}=\tilde{\mc{F}}_n=1+\Lambda K^c_{2n}(0,0)=\frac{1+v^{-2n}}{1+v^2}~,
\end{equation}
and the relation between two sets of off-diagonal Lanczos coefficients, from \eqref{ln_to_bn} is (the square brackets denote the floor function)
\begin{equation}
    b_n=l_n\frac{\sqrt{\tilde{\mc{F}}_{[n/2]}\tilde{\mc{F}}_{[(n-2)/2]}}}{\tilde{\mc{F}}_{[(n-1)/2]}}~.
\end{equation}
Note that $\mc{F}_0=\tilde{\mc{F}}_0=2/(1+v^2)$.

Now setting $n=2m+1$, we see that the odd-indexed Lanczos coefficients are given by 
\begin{equation}\label{bn_odd}
    b_{2m+1}(v)=l_{2m+1}\sqrt{\frac{\tilde{\mc{F}}_{m-1}}{\tilde{\mc{F}}_m}}=\frac{2v}{\sqrt{v^2+1}}\Bitd{\frac{1+v^{2m-2}}{1+v^{2m}}}^{1/2}~,~~~m \geq 1~,~~\text{and}~~v=\text{min}(r, r^{-1})~.
\end{equation}
On the other hand, setting $n=2m$, we have the following expression for the even-indexed $b_n$ Lanczos coefficients:
\begin{equation}\label{bn_even}
    b_{2m}(v)=l_{2m}\sqrt{\frac{\tilde{\mc{F}}_{m}}{\tilde{\mc{F}}_{m-1}}}=\frac{2}{\sqrt{v^2+1}}\Bitd{\frac{1+v^{2m}}{1+v^{2m-2}}}^{1/2},~~~m \geq 1~,~~\text{and}~~v=\text{min}(r, r^{-1})~.
\end{equation}
Finally, when $m=0$, since $\mc{F}_{-1}=1$, we have\footnote{Note that substituting $m=0$ in \eqref{bn_odd} we get back $b_1=\sqrt{2}$. So that \eqref{bn_odd} is the formula for the odd Lanczos coefficients ($b_{2m+1}$) for all $m\geq 0$. }
\begin{equation}
    b_1=l_1\frac{1}{\sqrt{\mc{F}_0}}=\sqrt{2}~.
\end{equation}
This value of $b_1=\sqrt{2}$, and $b_2=\sqrt{2}$, obtained from \eqref{bn_even}, shows that for generic values of $r$, the first two $b_n$ Lanczos coefficients are constant and equal to each other, which is consistent with the conclusion we obtained from direct computation of the moments of the spectral function at the end of \S \ref{ssec_Lanzos_measure}. The final expressions for the even and odd Lanczos coefficients remain unchanged under the $v \rightarrow 1/v$, hence, these are also the expressions for the Lanczos coefficients $b_n(r)$ for all $r>0$.\footnote{For the specific spectral measure in the LRM model \eqref{spectral_X_norm}, it is actually possible to obtain the expressions for the Lanczos coefficients without employing the Uvarov procedure. We illustrate this in Appendix \ref{sec_LC_altn}.} 

	\begin{figure}[h!]
		\centering
          \begin{tabular}{c}
		\includegraphics[width=0.65\textwidth]{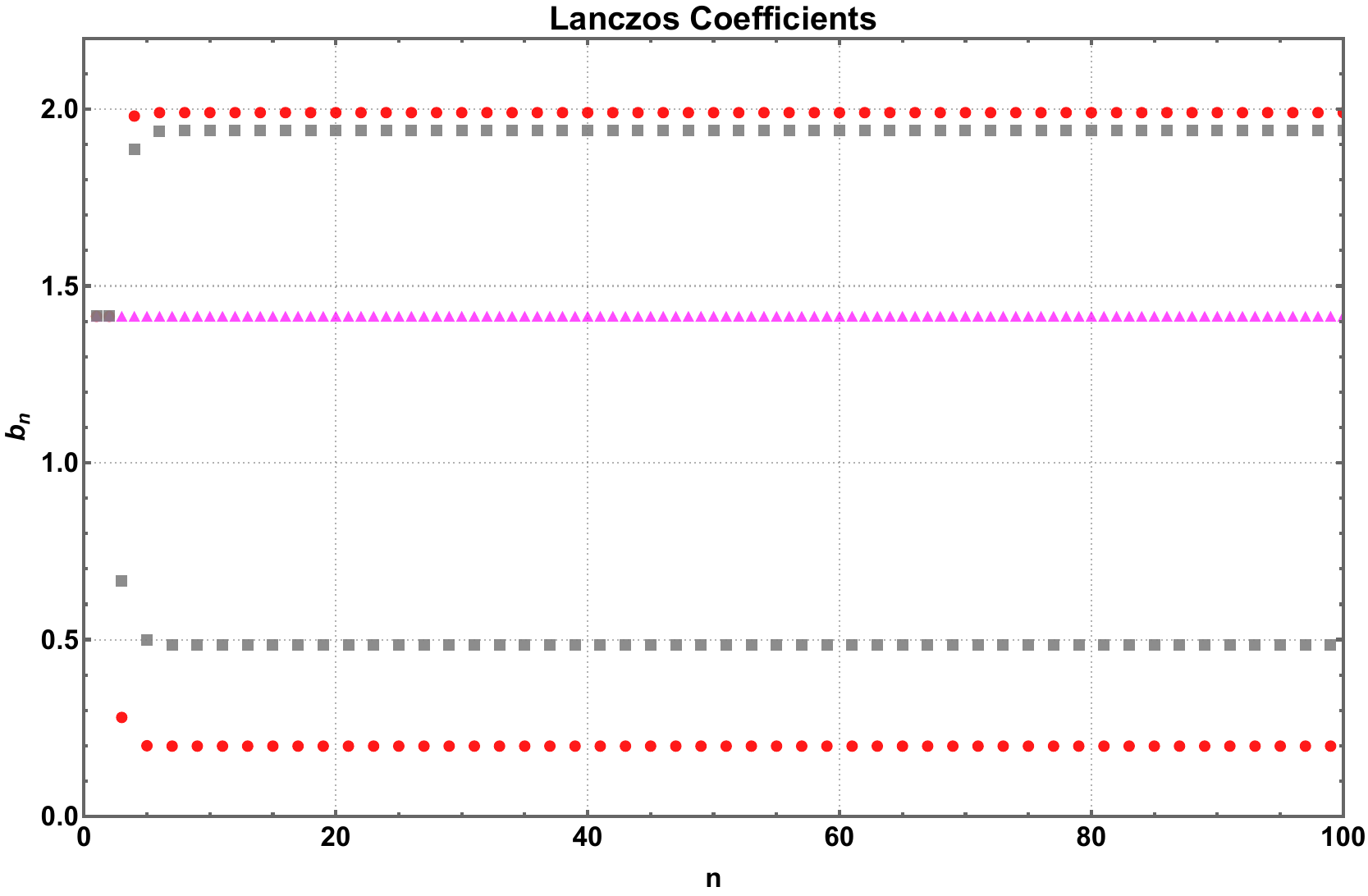}
        \end{tabular}
		\caption{Plot of the first few Lanczos coefficients $b_n$ evaluated numerically from the autocorrelation function of the $X$ operator for different values of the parameter: $r=0.1$ (red), $r=1$ (magenta), $r=4$ (grey). When $r=1$, all the Lanczos coefficients are equal to a constant $\sqrt{2}$, whereas for $r \neq 1$, they separate into two different subsequences for even and odd values of the index $n$. Here, to clearly show how the first few $b_n$ coefficients for $r \neq 1$ quickly merge into the constant asymptotic large-$n$ value, we have presented up to $n=100$ coefficients only.}
		\label{fig:bn_LRMT}
	\end{figure}

We can verify the analytical predictions for the Lanczos coefficients by directly evaluating these coefficients numerically from the moments of the autocorrelation function (and hence the spectral measure) \cite{viswanath1994recursion, Parker:2018yvk}. The plot of the first few of these coefficients is shown in Fig. \ref{fig:bn_LRMT}, where we see the periodic nature of the even- and odd-indexed coefficients can be seen clearly, and it can be easily checked that the numerical values of these coefficients match perfectly with the expressions derived in \eqref{bn_even} and \eqref{bn_odd}. 

At this point, a few comments on the $b_n$ and $l_n$ coefficients as well as the effect of the discrete atom are in order. 
\begin{itemize}
    \item First note that when $m \gg 1$, the odd and even $b_n$ Lanczos coefficients asymptotically merge into  two separate constant values, respectively,
\begin{equation}
    b_{2m} \rightarrow \frac{2}{\sqrt{v^2+1}}\equiv l_o~,~\text{and}~~~b_{2m+1} \rightarrow \frac{2v}{\sqrt{v^2+1}}\equiv l_e~.
\end{equation}
These are just the odd- and even-sequences, respectively, obtained from the continuous part of the total spectral measure in \eqref{ln_final} (denoted as $l_o$ and $l_e$ above). 

 \item The gap-closing phase transition in the global DOS of the LRM model that we discussed previously is captured by the Lanczos coefficients $b_n$ in the following way. As the parameter $r$ passes through the phase transition point $r=1$ in the parameter space, the even and odd $b_n$ coefficients, which are for general values of $r \neq 1$, asymptotically give two different constants and merge into a single constant value $\sqrt{2}$. The first two coefficients, $b_1$ and $b_2$, remain unaffected under a change of $r$, while the $a_n$ coefficients are always zero.    

This staggering of the Lanczos coefficients (i.e., the fact that the even and odd coefficients follow different subsequences) due to the presence of a spectral gap has been observed previously in studies of operator growth in the context of quantum field theories with an effective finite Hilbert space dimension \cite{Avdoshkin:2022xuw, Camargo:2022rnt}. This can be achieved, e.g., by either introducing an ultraviolet cutoff (placing the field theory on a lattice) or placing the quantum field theory on a compact manifold.\footnote{We also refer to \cite{Murugan:2026rfa, Iizuka:2023fba, Angelinos:2025drf} for some recent works related to the staggering of the Lanczos coefficients, gapped spectra and associated quantum dynamics in the Krylov subspace.}

\item  Both the $b_n$ and $l_n$ Lanczos sequences (i.e., the recurrence coefficients corresponding to the full spectral measure including the discrete part and those associated with the continuous part of the measure only) satisfy the relations  $ b_{2k+1}^2+b_{2k+2}^2 =l_{2k+1}^2+l_{2k+2}^2= 4~,~b_{2k+2}b_{2k+3}=l_{2k+2}l_{2k+3}=2\beta,~~\forall k \geq 0$. Therefore, the recursion is the same for both sets of coefficients; only the initial conditions of the sequences are different due to the atom. As we have mentioned previously, the atom only changes the zeroth-order moment $m_0$ of the spectral measure, so that $b_1=\sqrt{m_2/m_0}$ (which is equal to $\sqrt{2}$ here, and hence is independent of the parameter $v$) differs from $l_1$ (which is a $v$-dependent number, $l_1=2/\sqrt{1+v^2}$). 

\item  Continuing from the previous point, we can gain more insights into the two Lanczos sequences as follows. Denote $x_k=b^2_{2k+1}$, so that we have $b^2_{2k+2}=4-x_k$, and hence $x_{k+1}=4\beta^2/(4-x_k)$. This indicates that the recursion is given by the map\footnote{This is a Mo\"bius map. This map has this form since the two conditions on $b_{2k+1}$ are reciprocal and translations. See Appendix \ref{sec_LC_altn} for further discussion on this map and its relation with the $b_n$ Lanczos sequence.} $x_{k+1}=F(x_k)$ where $F(x)=4\beta^2/(4-x)$. The fixed points of this map are given by $x_{+}=\frac{4}{1+v^2}=l_o^2$ and $x_{-}=\frac{4v^2}{1+v^2}=l_e^2$, which are exactly the Lanczos coefficients associated with $\mu_c(\omega)$. Furthermore, since, $F^\prime(x_{+})=v^{-2}>1$ and 
$F^\prime(x_{-})=v^{2}<1$, the fixed point $x_{+}$ us repelling, while the other fixed point $x_-$ is attractive. 

Therefore, the Lanczos sequence associated with the continuous part starts from $l_1^2=x_+$ and stays there exactly to generate the same higher-order odd coefficients. The even-index coefficients are $l_e^2=4-l_o^2$, also therefore constants. Note also that this periodic chain of period two has two alternating bond strengths (as in the Su-Schrieffer-Heeger (SSH) model), $l_0=\beta_2+\beta_1$ and $l_e=\beta_2-\beta_1$. Therefore, the bonds are strong-weak, i.e., the first bond $(0,1)$ is the strong one  ($l_e/l_o=v<1$), and the next is weak and so on. 

On the other hand, the Lanczos sequence associated with the full spectral measure starts from $b_1^2=2$ (this lies between two fixed points, since, $x_+-2=\frac{2(1-v^2)}{1+v^2}=2-x_-$), and it is subsequently `pushed away' from $x_+$ and converges to $x_-$. For large values of the index, the even and odd sequences asymptotically converge to $b_{2k+1} \rightarrow \beta_2-\beta_1=l_e$ and $b_{2k+2}=\beta_2+\beta_1=l_o$. Therefore, the bond strength is weak-strong in nature in this case.

\end{itemize}

	\begin{figure}[h!]
		\centering
          \begin{tabular}{cc}
		\includegraphics[width=0.5\textwidth]{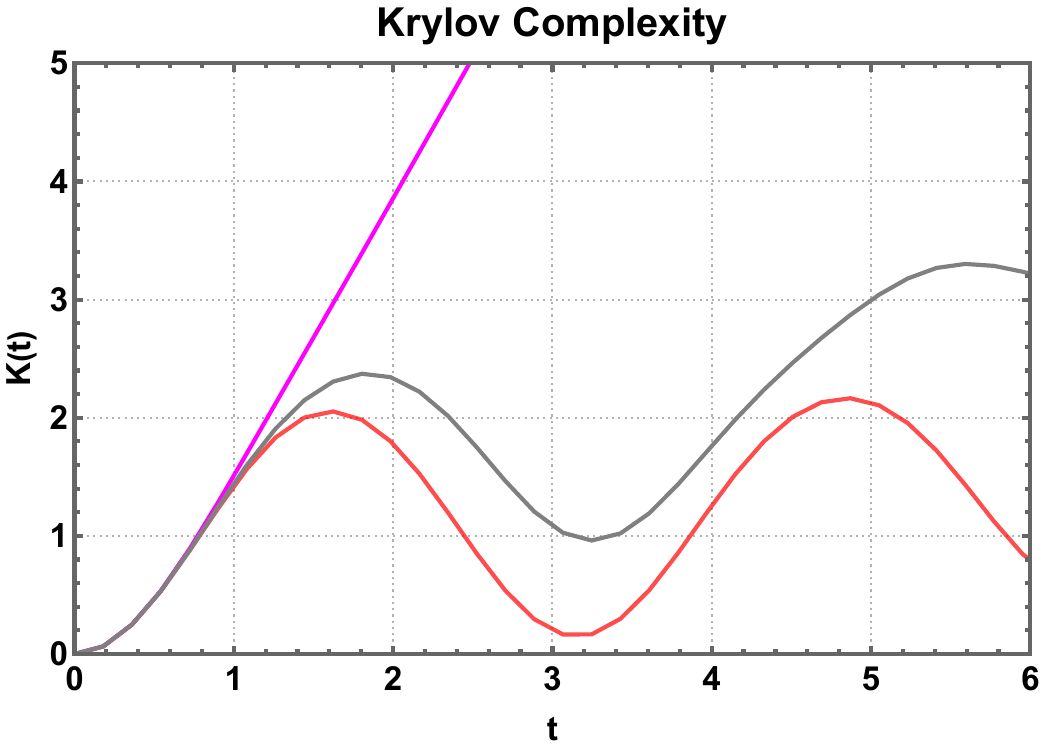}&
        \includegraphics[width=0.5\textwidth]{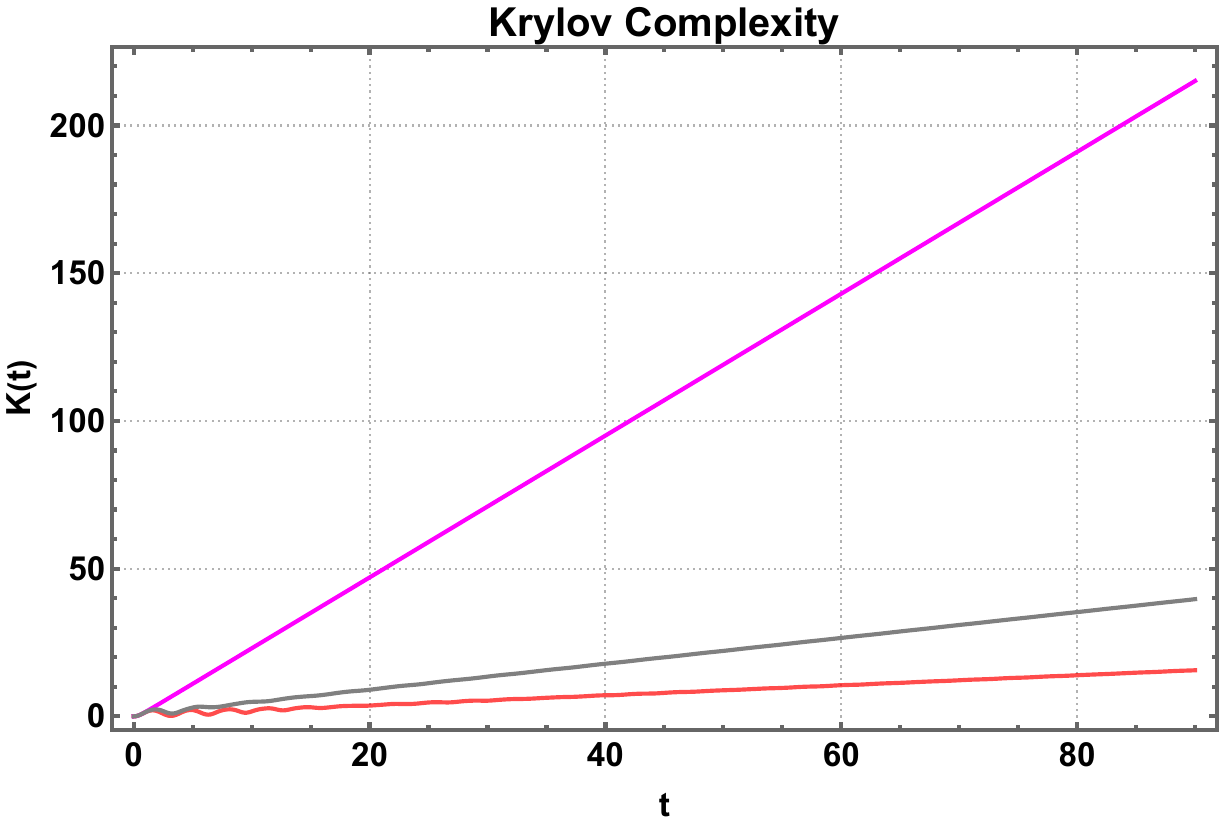}
        \end{tabular}
		\caption{Plot of the time evolution of the Krylov complexity of the GFO of the LRM model at early (left panel) and late times (right panel) for different values of the parameter: $r=0.1$ (red), $r=1$ (magenta), $r=4$ (grey). After an initial quadratic growth, for $r=1$, the Krylov complexity grows linearly with time at later times, whereas for $r \neq 1$, the Krylov complexity exhibits oscillations.}
		\label{fig:KC_LRMT}
	\end{figure}

Besides the recurrence coefficients, we can find the orthonormal polynomials as well. From eq. \eqref{Pn_Pnc_norma}, and the discussion after it, the orthonormal polynomials (normalised with respect to the unit mass spectral measure) are given in terms of the  Chebyshev polynomials of the second kind by
\begin{align}
    P_{2k+1}^N(y) &= \frac{y}{\sqrt{2}}U_{k}(T(y))~,\\
    P_{2k}^N(y)&= \frac{\sqrt{2}\beta(v)}{b_{2k}(v)} \Bitd{U_{k}(T(y))+\frac{1+v^{2k}}{v(1+v^{2k-2}) }U_{k-1}(T(y))}~. 
\end{align}
In Table \ref{tab:krylov-polys}, we have summarised the expressions for the polynomials which are orthonormal with respect to the normalised continuous part of the spectral measure and the (unit mass) full measure, as well as the corresponding Lanczos coefficients. 

\begin{table}[t]
\centering
\small\renewcommand{\arraystretch}{2.0}
\begin{tabular}{@{}lll@{}}
\toprule
$n$ & Continuous part ($d\mu_c(y)$) & Full measure ($d\mu(y)$)\\
\midrule
\multicolumn{3}{@{}l}{\emph{Orthonormal polynomials}}\\
$0$ & $P^c_0(y)=1$ & $P_0(y)=1$\\
$2k\ (k\ge1)$ & $P^c_{2k}(y)=U_k(T(y))+v\,U_{k-1}(T(y))$ &
$P_{2k}^N(y)=c_k\Big[U_k(T(y))+w_k\,U_{k-1}(T(y))\Big]$\\
$2k+1\ (k\ge0)$ & $P^c_{2k+1}(y)=\dfrac{\sqrt{1+v^2}}{2}\,y\,U_k(T)$ & $P_{2k+1}^N(y)=\dfrac{y}{\sqrt2}\,U_k(T)$\\
\midrule
\multicolumn{3}{@{}l}{\emph{Lanczos coefficients} (all diagonal coefficients vanish)}\\
$2k+1\ (k\ge0)$ & $l_{2k+1}=\dfrac{2}{\sqrt{1+v^2}}$ &
$b_{2k+1}=\dfrac{2v}{\sqrt{1+v^2}}\sqrt{\dfrac{1+v^{2k-2}}{1+v^{2k}}}$\\
$2k\ (k\ge1)$ & $l_{2k}=\dfrac{2v}{\sqrt{1+v^2}}$ &
$b_{2k}=\dfrac{2}{\sqrt{1+v^2}}\sqrt{\dfrac{1+v^{2k}}{1+v^{2k-2}}}$\\
\bottomrule
\end{tabular}
\caption{Summary of the polynomials orthonormal with respect to the normalised continuous part $d\mu_c$ and of the full unit-mass spectral measure $d\mu=M_c\,d\mu_c+C^\infty\delta(y)\,dy$ corresponding to the GFO of the LRM model, and the associated  Lanczos coefficients.
Here $T\equiv T(y)=(y^2-4)/(4\beta)$ is the quadratic mapping function, $\beta=2v/(1+v^2)$, $v=\min(r,r^{-1})$, and $U_k$ are the Chebyshev polynomials of the second kind ($U_{-1}\equiv0$). We have also denoted
$w_k=(1+v^{2k})/\big[v\,(1+v^{2k-2})\big]$ and $c_k=\sqrt2\,\beta/b_{2k}=\sqrt{2}\,v\,(1+v^2)^{-1/2}\big[(1+v^{2k-2})/(1+v^{2k})\big]^{1/2}$, which are related to coefficients of $P_{2k}^N$.
The recurrence relation is $yP_n^N=b_{n+1}P_{n+1}^N+b_nP_{n-1}^N$ (and likewise with $l_n$ and $P^c_n$).
The formula for $b_{2k+1}$ at $k=0$ gives $b_1=\sqrt2$, and $b_2=\sqrt2$; in the limit $k\to\infty$, $b_{2k}\to l_{2k+1}$ and $b_{2k+1}\to l_{2k}$.}
\label{tab:krylov-polys}
\end{table}

\textbf{Krylov chain wavefunctions and complexity.}
For completeness, we also plot the Krylov complexity of the $X$ operator, a measure of complexity of an initial operator under Heisenberg time evolution,  introduced in \cite{Parker:2018yvk}.\footnote{See the recent reviews \cite{Nandy:2024evd, Rabinovici:2025otw, Jeong:2026gdc} for a more detailed overview of this topic and further references.} In terms of the wavefunction on the discrete Krylov chain $\phi_n(t)=i^{-n} \avgc{O_n|O(t)}$, the Krylov complexity is defined as $\mc{K}(t)=\sum_{n=0}^{D_K} n |\phi_n(t)|^2$.  
The numerical results are shown in Fig. \ref{fig:KC_LRMT} for three different values of the parameter $r$. For $r=1$, since all the coefficients of the Lanczos sequence are constant, the Krylov complexity grows linearly at late times (after an initial quadratic growth, which is true for all values of the parameter), whereas for $r \neq 1$, the complexity shows oscillations at early times followed by growth at later times. 

From the orthonormal polynomials we have derived above (see Table \ref{tab:krylov-polys}), it is in fact possible to obtain a one-dimensional integral representation of the Krylov chain wavefunctions in terms of elementary functions. Employing the variable change $\omega(\theta)=2 \sqrt{1+\beta(v) \cos \theta}$, $\theta \in [0,\pi]$ that we have used previously in Appendix \S \ref{ssec_Lanzos_measure}, it can be checked after a few lines of algebra that the integral representations of the odd- and even-indexed polynomials are given by, respectively, \footnote{One also needs to make use of the integral representations of the Krylov chain wavefunctions discussed in Appendix \ref{sec_inftime_wavefun} and eq. \eqref{muc_theta}, which is the expression for the continuous part of the spectral measure in the angular variable.}
\begin{align}
    \phi_{2k+1}(t)=\frac{2\sqrt{2}i^{2k} }{\pi} \int_{0}^\pi \frac{1}{\omega(\theta)}\sin \bift{(k+1)\theta} \sin \theta \sin 
    \bift{\omega(\theta) t} ~\td \theta~,~k \geq 0~,
\end{align}
and 
\begin{equation}
    \phi_{2k}(t) = i^{-2k}C^\infty_X(v)\psi_{2k}+\frac{4\sqrt{2}i^{-2k}\beta(v)}{\pi b_{2k}(v)}\int_{0}^\pi \frac{1}{\omega^2(\theta)} \Bitd{\sin \bift{(k+1)\theta}+w_k \sin (k\theta)}\sin \theta \cos 
    \bift{\omega(\theta) t} ~\td \theta~, ~~k \geq 1~,
\end{equation}
here $w_k=(1+v^{2k})/\big[v\,(1+v^{2k-2})\big]$, and 
\begin{equation}
    \psi_{2k}(v)=(-1)^kv^{k-1}\sqrt{\frac{2(1+v^2)}{(1+v^{2k-2})(1+v^{2k})}}~,
\end{equation}
denote the components of the zero mode of the Jacobi matrix constructed from the Lanczos coefficients (see Appendix \ref{sec_atom_LC} for the derivation of this expression). Note that the even-indexed wavefunction with $k=0$ is the autocorrelation function itself, whose integral representation, previously given in eqs. \eqref{CX_t}, \eqref{CX_cone_int} and \eqref{C_inf_velocity}, can be rewritten in terms of the angular variable as
\begin{equation}
    \phi_0(t)=C^{\infty}_X+\frac{4}{\pi}\int_{0}^\pi \frac{1}{\omega^2(\theta)} \cos \bift{\omega(\theta) t} \sin^2\theta ~\td \theta~.
\end{equation}

\section{Norm of the adiabatic gauge potential from the Lanczos coefficients and polynomial mapping}\label{sec_AGPN_mapping}

In the previous section we discussed the computation of the Lanczos coefficients associated with a spectral measure consisting of a continuous part, which shows a gap-closing phase transition, and in addition has a discrete delta function at the origin (which is in the gap) when there is a gap in the continuous part. In this section we shall turn our attention to another quantity related to this spectral measure, namely, the AGPN, which, as we have pointed out in the Introduction, depends only on the continuous part of the spectral measure of the GFO associated with a given parametric Hamiltonian. The purpose of the present section is to discuss mathematical procedures for computing the AGPN when the spectral function that determines it has support on multiple disjoint intervals on the real line (for generic values of the Hamiltonian parameters), by using the formalism of polynomial mapping that we have used in Section \ref{ssec_Lanczos} to compute the Lanczos coefficients associated with this type of probability measures.

We begin in \S \ref{ssec_AGPN_def} by briefly recalling the definition of the AGP and its Hilbert-Schmidt norm, and their connection with the spectral function of the GFO. We shall then proceed to derive some interesting connection between the Cauchy transform of the spectral measure and the AGPN, which will be utilised in the rest of this section.

Proceeding further, in \S \ref{ssec_AGPN_LC}, we establish a direct connection between the AGPN and the Lanczos coefficients. This can, of course, again be anticipated following the observation that both the Lanczos coefficients and the AGPN are essentially determined by the spectral function associated with the GFO of a parameter-dependent Hamiltonian. To this end, in the following, we shall first derive a generic expression for the AGPN in terms of the Jacobi matrix constructed from the Lanczos coefficients,\footnote{To the best of our knowledge, these relations have not appeared in the literature before.} and subsequently, as an example, derive the expression for the AGPN in the LRM model from the Lanczos coefficients (of the continuous part of the full spectral measure) that we have obtained in the previous section.

Alternatively, one can, of course, calculate the AGPN directly from its integral expression (see below), without having to first obtain the Lanczos coefficients. In the present case of interest, when the relevant spectral measure has support on multiple disjoint intervals on the real line, direct evolution of the AGPN integral can be challenging. This can nevertheless be handled by directly applying the theory of polynomial mappings that we have used extensively in \S \ref{ssec_Tmap_theory} to rewrite the AGPN integral as a simpler integral over a measure having support over a single interval.  To this end, in \S \ref{ssec_AGPN_Tmap}, we shall first derive the general formula for the AGPN as an integral over a single continuous interval over $\mcE_0=[-1,1]$, then discuss the case where the spectral function is symmetric and has support on two symmetric intervals on the real line around zero and specialise to the LRM model spectral function. For the symmetric spectral measure having support on two disjoint intervals, as we shall show, the AGPN admits a very simple expression in terms of the Cauchy transform of the transformed measure $\td \mu_0(x)$.

As we shall see, the resulting analytical expression for the AGPN of the LRM model diverges when the gap in the spectral function closes. This fact motivates us to investigate the connection between the gap-closing transition in a spectral function and the divergence in the corresponding AGPN in more detail. Our analysis, presented in \S \ref{ssec_gap_divergence}, shows that a gap-closing transition in a symmetric spectral function having support over two disjoint intervals does not necessarily imply a divergence in the corresponding AGPN.

\subsection{Adiabatic gauge potential norm and spectral function}\label{ssec_AGPN_def}
We start from the general formula for the AGPN, written in terms of the spectral function, $\mathcal{S}(\omega,r)$, 
\begin{equation}\label{FS_to_correl}
  \agpn(r) = \int_{\mcE}~\frac{\td \omega}{\omega^2} ~\mathcal{S}(\omega,r)~=\alpha^4(r) M_c(r) \int_{\mcE}~\frac{\td\mu_c(\omega)}{\omega^2}~,
\end{equation}
where $\mcE$ denotes the support of the spectral function on the real line, and for the present discussion, we shall assume that $\mcE=\cup_{i=1}^N \mcE_i$, i.e., consists of $N$ disjoint intervals $\mcE_i$ on the real line. Furthermore, $\td\mu_c(\omega)$ is the continuous part of the spectral measure, $M_c(r)$ is a constant which normalises this measure (see eq. \eqref{C_int_Mc}), and $\alpha^4(r)$ is a factor which contributes to an overall scaling of the AGPN (this is not very relevant in the following discussion).

Now consider the Cauchy transform of the continuous part of the spectral measure $\td\mu_c(\omega)$,
\begin{equation}
    G_{\mu_c}(z) = \int_{\mcE} \frac{\td \mu_c(\omega)}{z-\omega} ~,
\end{equation}
which we have already considered previously in \S \ref{ssec_cont_LC}. In terms of $ G_{\mu_c}(z)$, the expression for the AGPN can be written as
\begin{equation}\label{AGPN_Gmuc}
    \agpn(r) = \alpha^4(r) M_c(r) \int_{\mcE}~\frac{\td\mu_c(\omega)}{\omega^2}=\alpha^4(r) M_c(r) G_{\mu_c}^\prime(z=0)~,
\end{equation}
which shows that the AGPN is proportional to the derivative of the Cauchy transform of $\mu_c(\omega)$ at the origin of the complex plane.

We can gain more insight into this mathematical relation by considering the Cauchy transform of the full spectral measure $\mu(\omega)$. In fact, it can be seen quite straightforwardly that this quantity naturally contains information about both the AGPN and the discrete part of the measure coming from the infinite-time saturation value of the correlation function $C_X(t)$. We have already shown the last part to be true in \S \ref{ssec_inf_av}, where we showed that for the class of spectral measures we are considering (i.e., those having a gap at the origin where the discrete atom lies), the residue of its Cauchy transform at the origin is $C_X^\infty(t)$. We now discuss the connection between the AGPN and $G_{\mu}(z)$.

Substituting $\td \mu(\omega) = M_c\td \mu_{c}(\omega)+C^\infty_X\delta(\omega) ~\td \omega $ into the definition of the Cauchy transform of $\mu(\omega)$, we have
\begin{equation}
    G_{\mu}(z)=\frac{C^\infty_X(r)}{z}+M_c(r)G_{\mu_c}(z)~.
\end{equation}
Now, as before, assume that the symmetric spectral measure $\mu_c(\omega)$ has a gap around zero for generic values of the parameter, i.e., write its support on the real line to be $\mc{E}=[-\bmb, -\bma]\cup [\bma,\bmb]$ (with $0<\bma <\bmb$). Then the kernel $1/(z-\omega)$ in $G_{\mu_c}(z)$ can be expanded in a convergent geometric series for $|z|<\bma$, and we have the following expansion (only odd powers of $z$ survive due to symmetry of the measure),
\begin{equation}
    G_{\mu_c}(z)=-\sum_{k=0}^\infty z^{2k+1} \int_{\mcE} \frac{\td \mu_c(\omega)}{\omega^{2k+2}}~.
\end{equation}
Substituting back into the previous relation, we see that
\begin{equation}\label{Gmu_Cinf_AGPN}
    G_{\mu}(z)=\frac{C^\infty_X(r)}{z}-\frac{\agpn(r)}{\alpha^4(r)}+ \mc{O}(z^3)~,
\end{equation}
namely, the expansion of the Cauchy transform contains information about both the infinite-time average and the AGPN. In other words, the two ends of the Cauchy transform series contain two different pieces of information. At large $|z|$, its expansion generates the positive moments, $G_{\mu}(z)=\sum_n m_n/z^{n+1}$, where the moments are defined in \eqref{spectral_moments}, which are also the Taylor series coefficients of the autocorrelation function. These moments, as discussed, fix the Lanczos coefficients \cite{viswanath1994recursion, Parker:2018yvk}, and hence describe the operator growth \cite{Parker:2018yvk}. On the other hand, for small $|z|$, the expansion of $G_{\mu}(z)$ generate the negative moments $m_{-2k}=\int  \td \mu_c(\omega)/\omega^{2k}$, which describe the low frequency and hence long-time behaviour. The AGPN is nothing but (proportional to) the first negative moment $m_{-2}$.\footnote{The small $|z|$ expansion \eqref{Gmu_Cinf_AGPN} is analytic inside the disk $|z| <\bma$. When the gap closes, i.e., $\bma \rightarrow 0$, the radius of Taylor series expansion also shrinks to zero. At the same time, the slope of $G_{\mu_c}(z)$ at $z=0$ can diverge, which will give rise to divergence in AGPN (see the next three subsections).}

\subsection{AGPN from the Lanczos coefficients}\label{ssec_AGPN_LC}
To proceed further in the computation of the AGPN, let us also denote, as we have done in \S \ref{ssec_cont_LC},  the second set of Lanczos coefficients associated with the continuous part of the spectral measure\footnote{A note on terminology used in the rest of the present section. By spectral function, we refer to the function $\mc{S}(\omega)$, which is proportional to the continuous part of the full measure, i.e., $\mc{S}(\omega)=\alpha^4(r) M_c(r) \td\mu_c(\omega)$. Moreover, since in this section mainly the continuous part of the full measure is relevant, we shall often simply refer to $\td\mu_c(\omega)$ as the spectral measure when no confusion arises.} by $l_n$. 
Furthermore, we denote the Jacobi matrix constructed from these Lanczos coefficients to be $J_c(r)$, so that $(J_c)_{n,n+1}=(J_c)_{n+1,n}=l_{n+1}$, $n=0,1, 2, \cdots$, while all the diagonal elements of $J_c(r)$ are zero. In terms of this Jacobi matrix, the Cauchy transform $G_{\mu_c}(z)$ can be expressed as the $00$-th matrix element of an inverse matrix in the Krylov basis, $G_{\mu_c}(z)=\bitd{(zI-J_c)^{-1}}_{00}$. Using the formula for the derivative of the inverse of a matrix, it is easy to see that $G_{\mu_c}^\prime(z)=\bitd{(zI-J_c)^{-2}}_{00}$. Therefore, we have the following relation between the AGPN and the matrix elements of the Jacobi matrix (which is written in the Krylov basis)
\begin{equation}\label{AGPN_lsquare}
    \agpn(r) = \alpha^4(r) M_c(r) \bift{J_c^{-2}}_{00}~=\alpha^4(r) M_c(r) ||J_c^{-1}(r)e_0||^2~,
\end{equation}
where in the final expression we have expressed $\bift{J_c^{-2}}_{00}$ as the $l^2$-norm of $J_c^{-1}e_0$, $e_0$ being the column matrix $e_0=(1, 0,0, \cdots)^T$ (recall that $J_c$ is a real symmetric matrix). This establishes the desired relation between the AGPN and the Lanczos coefficients obtained from the continuous part of the full spectral measure, which are the elements of the Jacobi matrix $J_c$. When the correlation function $C_X(t)=\braket{X(t)X}$ has a vanishing infinite-time saturation value, the discrete part of the total spectral measure also vanishes, and $J_c$ represent the Jacobi matrix constructed from the Lanczos coefficients associated with the GFO. 

\textbf{For the LRM model.} We now apply the general connection between the AGPN and this Jacobi matrix to the case of the LRM model, for which we have already derived the expressions for the Lanczos coefficients associated with the continuous part of the full measure (see eq. \eqref{ln_final}), and calculate the analytical expression for the AGPN in this model. The ratio of these $l_n$ coefficients 
are given by (with $v=\text{min}(r,r^{-1})$)
\begin{equation}
    \frac{l_{2n}}{l_{2n+1}}=v ~~(n \geq 1)~,~~\text{and}~~~\frac{l_{2n+1}}{l_{2n+2}}=\frac{1}{v}~ ~(n \geq 0)~.
\end{equation}
Consider the relation $J_cY=e_0$, we want to find out the components of $Y=J^{-1}_ce_0$ for computing the $l^2$-norm \eqref{AGPN_lsquare}. The $n$-th row of the relation $JY=e_0$ is given by,
\begin{equation}
    l_nY_{n-1}+l_{n+1}Y_{n+1}=\delta_{n0}~, ~~l_0 \equiv0~.
\end{equation}
Since the even rows only involve the odd components, while the odd rows only involve the even components of $Y$, this system splits into two independent chains. 

First, consider the equations for the even rows, i.e., the odd components. From  the zeroth row equation, we have $Y_1=1/l_1$. On the other hand, for the row $n=2k, k\geq 1$, we have $l_{2k}Y_{2k-1}+l_{2k+1}Y_{2k+1}=0$, hence, we have, $y_{2k+1}=-\frac{l_{2k}}{l_{2k+1}}Y_{2k-1}=-v Y_{2k-1}$. Iterating this relation, we get the expression for the odd components,
\begin{equation}
    Y_{2k+1}=(-1)^k\frac{v^k}{l_1} = \frac{(-1)^k}{2}v^k\sqrt{1+v^2}~,
\end{equation}
where we have used the expression for $l_1$ derived previously in \S \ref{ssec_cont_LC}. 

Next, from the equation for the odd row indices, we can determine the even components as follows. For the $2k+1$th row, we have, $l_{2k+1}Y_{2k}+l_{2k+2}Y_{2k+2}=0$, hence,
$Y_{2k+2}=-\frac{l_{2k+1}}{l_{2k+2}}Y_{2k}=-\frac{1}{v}Y_{2k}$. Iterating this relation, we get
\begin{equation}
    Y_{2k}= \frac{(-1)^k}{v^k}Y_0~,
\end{equation}
where the first component $Y_0$ is not fixed by any row equation (since all the diagonal entries of the Jacobi matrix $J_c$ are zero). To fix the value of this component, we notice that, since $v<1$, the even components grow like $v^k$, and hence the sum $\sum_k Y^2_{2k}=Y_0^2 \sum_k v^{-k}$ diverges, unless $Y_0=0$. However, $J^{-1}$ is a bounded operator with finite $l^2$ norm, so we must choose $Y_0=0$, making all the even components vanish. 

Now we can compute the required expression for the norm $||J_c^{-1}e_0||^2$:
\begin{equation}
    ||J_c^{-1}e_0||^2=\sum_{n \ge 0}Y_{n}^2 = \sum_{k \geq 0}Y^2_{2k+1}=\frac{1+v^2}{4(1-v^2)}~.
\end{equation}
Using this result in \eqref{AGPN_lsquare}, we have the AGPN to be 
\begin{equation}
    \agpn(r)/\alpha^4(r)=\frac{(1+v^2)^2}{8(1-v^2)}~,~~v=\text{min}(r,r^{-1}).
\end{equation}
This is the correct expression for the AGPN, derived previously in \cite{Lrmt1} from direct integration of the spectral function. We shall discuss the significance of this expression further towards the end of this section. 

\subsection{AGPN from polynomial mapping: for spectral measures supported on several disjoint intervals}\label{ssec_AGPN_Tmap}
Having established the general relation between the AGPN and the Jacobi matrix, we now turn to an alternative approach to calculating the AGPN for spectral measures having support on several disjoint intervals, without having to first calculate the Lanczos coefficients. The basic idea is to directly apply the polynomial mapping to the relation between the AGPN and the spectral measure and rewrite the resulting expression as an integral over measures supported on a single interval. 

As in the previous section for computations of the Lanczos coefficients, we consider a polynomial mapping $T(\omega): \mcE \rightarrow \mcE_0$, where $\mcE_0=[-1,1]$. According to the formula, \eqref{mapping_def}, then the AGPN above can be rewritten as 
\begin{equation}\label{AGPN_map}
    \agpn(r) =\alpha^4(r) M_c(r)  \sum_{i=1}^{N}\int_{\mcE_0}\frac{w_i(x)}{\bitd{T_i^{-1}(x)}^2}~\td \mu_0(x)~,~~~x \in \mcE_0=[-1,1]~,
\end{equation}
where $\mu_0(x)$ is a continuous spectral measure having support over the interval $\mcE_0=[-1,1]$, and for convenience we shall often denote the inverse branches of the function $T$ on the real line as $\omega_i(x)=T_i^{-1}(x), i=1,2,\cdots N$.

As is convenient, we shall again choose the weights to be equal constants, $w_1(x)=1/N$, so that the formula for the AGPN reduces to 
\begin{equation}\label{AGPN_map2}
    \agpn(r) =\frac{\alpha^4(r) M_c(r)}{N}  \sum_{i=1}^{N}\int_{\mcE_0}\frac{\td \mu_0(x)}{\omega_i(x)^2}~,~~~x \in \mcE_0=[-1,1]~.
\end{equation}
This is the general expression for the AGPN, under a polynomial mapping with $N$ inverse branches on the real line, when the weight factors $w_i$ for each branch are chosen to be equal. 
This shows that, the AGPN, which originally is an integral over the complicated measure $\td \mu(\omega)$ having support on several disjoint intervals on the real line, reduces to an average of integrals over all branches of the inverse polynomial map, with the integral being over a simpler single-cut distribution supported over $[-1,1]$.  

\textbf{AGPN for symmetric two-cut spectral functions.}
Let us now apply the general construction of the previous subsection for the special case where the measure  $\td \mu_c(\omega)$ has support over two symmetric, disjoint intervals around $\omega=0$, i.e.,  is an even function. In that case, the polynomial mapping function is an even quadratic function of $\omega$, which indicates that the two inverse branches of the map $T(\omega)=x$ are related by $\omega_{+}(x)=-\omega_{-}(x)$. Therefore, the AGPN takes the following very simple expression
\begin{equation}\label{AGPN_branch}
    \agpn(r) =\alpha^4(r) M_c(r) \int_{-1}^{1} \frac{\td \mu_0(x)}{\omega_+(x)^2}~.
\end{equation}
The original expression for the AGPN in \eqref{FS_to_correl} shows that if the spectral measure $\td \mu_c(\omega)$ has nonzero support at zero frequency for some specific value of the parameter $r$, then the AGPN can diverge. This corresponds to gap closing in the spectral function.
In terms of the polynomial mapping, this therefore corresponds to the situation when the inverse branches of the polynomial mapping $\omega_i(x)$ approach and then touch zero (note that the measure $\td \mu_0(x)$ is continuous across zero).\footnote{This mechanism will be discussed in detail in the next subsection.} 

We can write this explicitly in terms of the polynomial map in a more meaningful form. Suppose the quadratic map is written as $T(\omega)=A \omega^2+B$, where $A$ and $B$ are two constants (which can depend on the Hamiltonian parameter, $r$) so that we have the two inverse branches $\omega_{\pm}(x)=\sqrt{\frac{x-B}{A}}$. Consequently, from \eqref{AGPN_branch}, the formula for the AGPN reduces to\footnote{The Cauchy transform $G_{\mu_0}$ evaluated at this specific point may not be well-defined for some specific measure $\mu_0(z)$. In that case, the formula \eqref{AGPN_quadratic} should be properly interpreted as a limit, i.e., the AGPN is proportional to the limiting value of the Cauchy transform. For the LRM model, for which we evaluate this explicitly below, one encounters a $0/0$ form, and we need to evaluate the limiting value, $\lim_{z \rightarrow B} G_{\mu_0}(z)$. } 
\begin{equation}\label{AGPN_quadratic}
    \agpn(r) = A \alpha^4(r) M_c(r) \int_{-1}^{1} \frac{\td \mu_0(x)}{x-B}=-A\alpha^4(r) M_c(r)G_{\mu_0}(B)~,
\end{equation}
where $G_{\mu_0}(z)$ denotes the Cauchy transform of the distribution $\td \mu_0(x)$ \cite{Potters}. This relation shows that the AGPN is just proportional to the  Cauchy transform of the transformed measure $\td \mu_0(x)$ evaluated at the zero-frequency image of the polynomial mapping function $B=T(0)$. This is one of the most important results of the present section.

\textbf{For the LRM model spectral function: calculation of the AGPN.}  For the LRM model $X$ operator spectral function, we have already determined the polynomial mapping $T(\omega)$, the transformed measure $\td \mu_0(x)$, and its Cauchy transform (see respectively, eqs. \eqref{T_map_LRMT}, \eqref{BS_measure}, and \eqref{Cauchy_BS}). As before, to compactly write the cases $0<1<1$ and $r>1$, we shall use the variable $v=\text{min}(r,r^{-1})$. Now, noting that for the polynomial mapping function in \eqref{T_map_LRMT}, $A=\frac{1}{4 \beta(v)}$, and $B=-\frac{1}{\beta(v)}$, we have from \eqref{AGPN_quadratic},
\begin{equation}\label{AGPN_Gmu0}
    \agpn(r)/\alpha^4(r)  = -\frac{M_c(v) }{4 \beta(v)}G_{\mu_0}\bift{-1/\beta(v)}~,~~v=\text{min}(r,r^{-1})~.
\end{equation}
As we have shown in Appendix \ref{sec_dmu0_MPdist}, using the mapping between the measure $\td \mu_0(x)$ and the Marchenko-Pastur (MP) distribution in random matrix theory, this AGPN can be written to be equal to (apart from some $r$-dependent proportionality terms) the first inverse moment of the MP distribution, and hence the trace of the inverse of a matrix drawn from the  Wishart ensemble.

To explicitly evaluate the expression for the AGPN, we need to choose the correct branch of the Cauchy transform so that $G_{\mu_0}(z) \sim 1/z$  as $z \rightarrow \infty$. Therefore, in the present case we set $\sqrt{z^2-1}=\text{sign}(z)|\sqrt{z^2-1|}$ for $|z|>1$, so that the  expression for the AGPN reduces to
\begin{equation}\label{AGPN_Cinf}
    \agpn(r)/\alpha^4(r)=\frac{(1+v^2)^2}{8(1-v^2)}=\frac{M_c(v)^2}{4 C^{\infty}(v)}=\frac{1}{4 C^{\infty}(v)}\bift{1-C^\infty_X(v)}^2~,~~\text{where}~~v=\text{min}(r,r^{-1})~.
\end{equation}
In the final relation above, we have written the scaled AGPN in terms of the infinite-time average value of the correlation function $C_X(t)$. 
Hence, we have 
\begin{equation}\label{AGP_N_final}
    \agpn(r)=\begin{cases} \frac{1}{8(1-r^2)}~,& ~\text{for}~~0<r<1~\\
    \frac{1}{8r^2(r^2-1)}~,~& ~\text{for}~~r >1~.
    \end{cases}
\end{equation}
This is exactly the expression for the AGPN, which was obtained in \cite{Lrmt1} by directly integrating the spectral function $\mc{S}(\omega)$, and shows a divergence at $r=1$ due to the closing of the gap in the spectral function at this value of the parameter. We refer to \cite{Lrmt1} for a more complete discussion on this gap-closing phase transition in the global spectrum of the LRM model and how the AGPN captures it through the said divergence, as well as a comparison of the $q \rightarrow \infty$ expression \eqref{AGP_N_final} with the numerical results for finite values of $q$ (see also the discussion in \S \ref{ssec_gap_divergence} below). 

\textbf{AGPN for spectral measures having support on multiple disjoint intervals.}
As we have seen in formula \eqref{AGPN_quadratic}, the AGPN can be expressed in terms of the Cauchy transform of a spectral measure, evaluated at a specific value. Before concluding this section, we note that a similar expression can be derived in a more general scenario where the measure $\td \mu_c(\omega)$ appearing in \eqref{FS_to_correl} has support over multiple disjoint intervals. In that case, combining \eqref{FS_to_correl} with \eqref{Gmuc_Gmu0} (this is the relation between the Cauchy transforms of the spectral measures before and after the polynomial mapping),  we have the following generic formula\footnote{Note that, for this formula to work, we need that $T(0) \notin [-1,1]$, since the Cauchy transform of $\mu_0(\omega)$ is not defined on its support on the real line (which, we recall, is $[-1,1]$). }
\begin{equation}
    \frac{\agpn}{\alpha^4 M_c} = - G^\prime_{\mu_c}(0) = - W^\prime(0) G_{\mu_0}\bift{T(0)} -W(0)T^\prime(0)G_{\mu_0}^\prime\bift{T(0)}~.
\end{equation}
When each branch has equal weight, we have $W=T^\prime/N$. Consider, when $T$ is a degree $N$ polynomial, its expansion $T(\omega)=\sum_{i=0}^N T_j \omega^j$. Then $W(0)=T_1/N$ and $W^\prime(0)=2T_2/N$. Therefore, the formula for the AGPN reduces to
\begin{equation}
    \frac{\agpn}{\alpha^4 M_c} = - \frac{1}{N} \Bitd{T_1^2G_{\mu_0}^\prime\bift{T_0} + 2 T_2 G_{\mu_0}\bift{T_0}}~.
\end{equation}
This shows that, for a spectral measure $\td \mu_c(\omega)$ which has an image in the bounded interval $[-1,1]$, the AGPN is determined by the Cauchy transform of the transformed measure and its derivative, both of which are being evaluated at the image of the polynomial mapping at zero frequency.

\subsection{Gap-closing in the spectral measure and AGPN divergence}\label{ssec_gap_divergence}

The calculation in the previous subsection shows that, for the LRM model spectral measure, which is symmetric, has support over two disjoint intervals and has a gap-closing phase transition, the corresponding AGPN diverges at this transition point (which is $v=1$ for the LRM model). We now try to generalise this argument and see if, for a generic symmetric spectral function with support over two disjoint intervals with a gap-closing transition, the corresponding AGPN diverges at the gap-closing point. The discussion in the following consists of two parts. First, we shall use the polynomial mapping and the behaviour of the transformed spectral measure to see when the AGPN diverges. And secondly, we shall directly make use of an ansatz measure $\mu_c$ to derive scaling properties of the AGPN. As we shall show, our analysis establishes that a gap-closing in the spectral measure does not necessarily imply a divergence in the AGPN at that point on the parameter space of the Hamiltonian. 

Consider a symmetric spectral measure $ \mu_c(\omega)$ with support over two disjoint intervals on the real line $[-\bmb, -\bma]\cup [\bma,\bmb]$ (with $0<\bma <\bmb$), and the following quadratic mapping function which maps this spectral measure to a new measure (denoted as $\mu_0(x)$, as before) supported on $[-1,1]$:
\begin{equation}
    T(\omega)=A\omega^2+B~,~\text{where}~~~A=\frac{2}{\bmb^2-\bma^2},~~~\text{and}~~B=-\frac{\bma^2+\bmb^2}{\bmb^2-\bma^2}~,
\end{equation}
are two constants. Gap-closing transition occurs at $\bma \rightarrow0$. Since the initial measure $\mu_c$ is symmetric, the two inverse branches $\omega_\pm(x)=\pm \sqrt{(x-B)/A}$ carry equal weights, so that the transformed density can be written as
\begin{equation}
    \mu_0(x)=\frac{\mu_c(\omega(x))}{A \omega(x)}~,~~\omega(x)=\sqrt{\frac{x-B}{A}}~.
\end{equation}
Utilising this transformation in the AGPN \eqref{FS_to_correl}, we have,\footnote{Note that $M_c(r)$, being the total mass of the continuous part of the spectral measure, is a regular non-vanishing function of the parameter $r$.}
\begin{equation}
    \frac{\agpn(r)}{\alpha^2(r) M_c(r)}=A\int_{-1}^{1} \frac{\td \mu_0(x)}{x-B} = -A G_{\mu_0}(B)~,
\end{equation}
where we have written the final expression in terms of the Cauchy transform of $\mu_0$, and this is essentially the same expression as the one in \eqref{AGPN_quadratic}. 

Now, we investigate how the AGPN behaves as the gap in the spectral measure closes. To this end, it is useful to define a positive parameter $\delta=-(B+1)=|B+1|=\frac{2 \bma^2}{\bmb^2-\bma^2}$. In the limit $\bma \rightarrow 0$, when the gap closes, this parameter behaves as $\delta \sim A \bma^2 \rightarrow 0$. We shall assume that in the gap-closing limit the spectral measure behaves as $\mu_c^*(\omega) \simeq C |\omega|^\eta$ near $
\omega=0$, where $C>0$ is a constant. At the transition point $B_*=-1$, and $A_*>0$, so that relation between variables before and after the mapping is given by $x+1=A_*\omega^2$. This indicates that the transformed measure behaves in this limit as $\mu_0^*(x) \simeq A_*\omega^{\eta-1}/C=C_0 (x+1)^{(\eta-1)/2}$, where $C_0$ is a redefined constant. In this limit, the AGPN is finite if $\int_{-1}^{1} \frac{\td \mu_0^*(x)}{x+1} < \infty$. Near $x=-1$, the integrand behaves as $(x+1)^{(\eta-3)/2}$, implying that the AGPN integral would not diverge when $\eta>1$, whereas, when $\eta <1 $, the AGPN diverges in the gap-closing limit (for $\eta=1$, this divergence is logarithmic).\footnote{For the LRM spectral measure the transformed spectral measure, in the gap-closing limit $v \rightarrow 1$ is $\mu_0^*(x)=\pi^{-1} \sqrt{(1-x)/(1+x)}$, so that the near the edge $x=-1$ it behaves as $\mu_0^*(x)=\pi^{-1} \sqrt{2/(1+x)}$, hence $\eta=0$ and the AGPN diverges. This agrees with our observation that the LRM model measure remains finite and nonzero at $\omega=0$ at the transition point, so that the AGPN diverges.} 

\begin{figure}[h!]
		\centering
		\includegraphics[width=1.\textwidth]{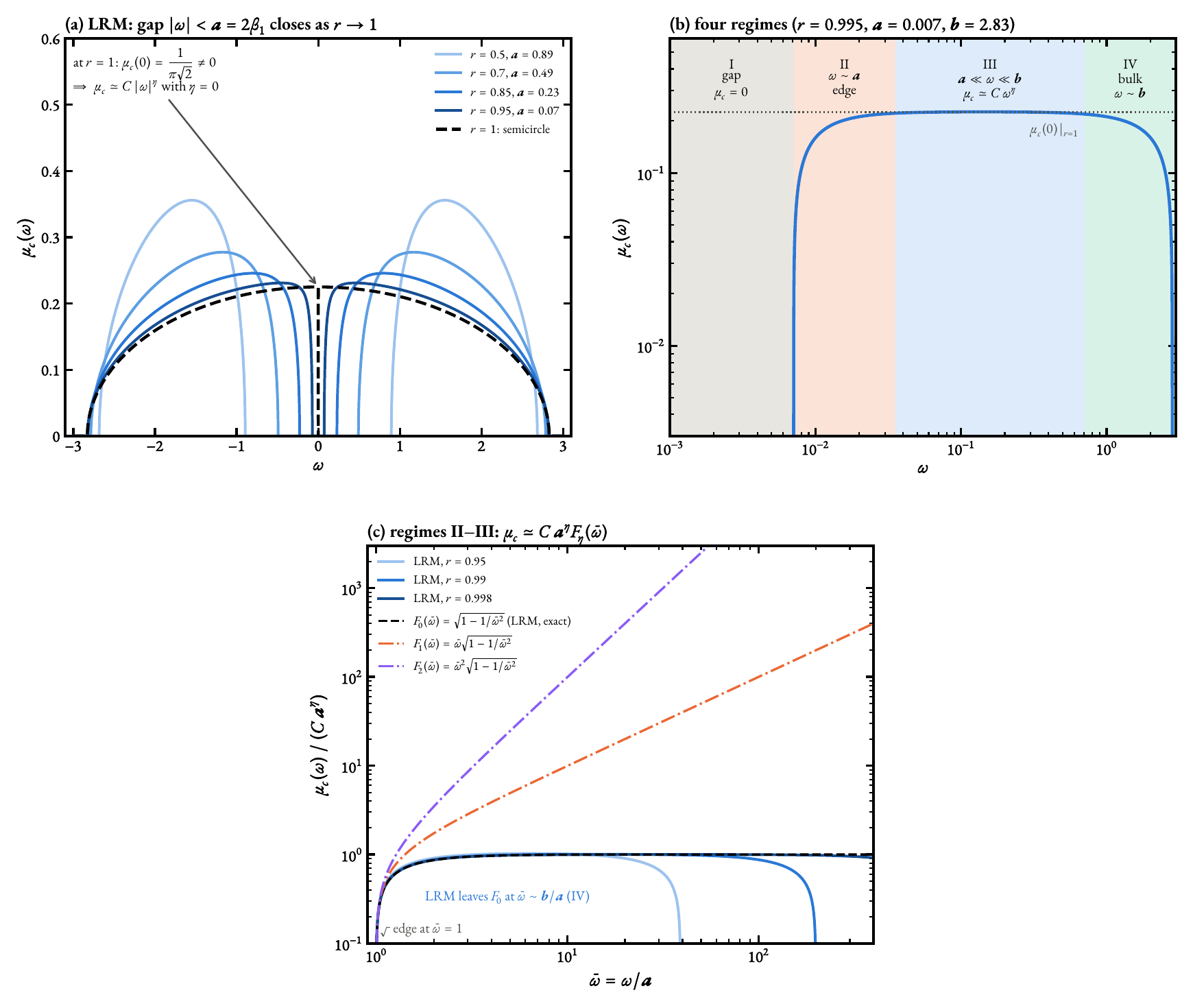}
		\caption{Spectral measure of the LRM model and schematic plots of different regimes of spectral measures for other classes of measures. Panel (a) shows the plots of the LRM model measure $\mu_c(\omega)$ (see eq. \eqref{muc_ab_LRM}) for different values of the parameter $r$. The gap in the measure closes at $r=1$, where the measure is a semicircle distribution, which is shown by the black dashed curve. Panel (b) illustrates four different characteristic regimes of a spectral function discussed in the main text (only the positive-frequency part is shown, since we assume that the measure is symmetric). Finally, panel (c) compares the ansatz different classes of spectral function with varying $\eta$, where the LRM measure corresponds to the case $\eta=0$.}
		\label{fig:spectral_regions}
	\end{figure}

This rough argument in the previous paragraph uses the spectral function after the polynomial mapping. 
We now perform a more careful analysis of the scaling law and divergence of the AGPN integral for a given behaviour of the continuous part of the spectral measure $\mu_c$. To this end, it would be useful to think separately of four different regions in a symmetric two-cut spectral measure $\mu_c(\omega)$, which are the following: (I) The spectral gap, $|\omega|< \bma$, and the measure is zero; (II) The inner edge region, where we shall assume that the spectral measure has a square root growth which is controlled by the parameter $\bma$; (III) An intermediate region, where $\bma \ll \omega \ll \bmb$. This region is not sensitive to the gap or its closing, and we shall assume that the spectral measure is $C \omega^\eta$ in this region. For the LRM model, $\eta=0$, and the spectral measure is flat in this region. (IV) Finally, the outer edge region corresponds to $\omega \sim \bmb$, which is again not sensitive to the gap closing.\footnote{This division of $\mu_c$ into four regions and the discussion in the following are done with the LRM spectral measure in mind. It is possible that for some specific operator the associated $\mu_c$ is more general than what is assumed in the discussion here. However, we hope that the argument is general enough to capture behaviour of wide classes of spectral measures and the corresponding AGPN.}  
For the LRM model spectral measure, these regions are illustrated in panels (a) and (b) of Fig. \ref{fig:spectral_regions}.

Now, to proceed further, we propose the following ansatz for the spectral function in regions II and III for small values of $\bma$: $\mu_c^{(\bma)}(\omega)\simeq C \bma^\eta \mc{F}_\eta (\omega/\bma)$, where, as before, $C>0$ (independent of $\bma$) and $\eta$ are two constants which are different for different classes of spectral measures. Since near $\omega=0$, the only scale is $\bma$, $\mc{F}_\eta$ is a function of this, and also note that $\mu_c^{(\bma)}(\omega)$ essentially represents a family of spectral measures near the critical point $\bma=0$. For $\omega>\bma$, the measure should reduce to $C \omega^\eta$ according to the specifications in the previous paragraph, so that the function $\mc{F}_\eta$ behaves as $\mc{F}_\eta(\bome) \sim \bome^\eta$ for $\bome \gg 1$, where we have defined $\bome=\omega/\bma$ (this form therefore ensures smooth matching with region III).  To see the consistency of this discussion, we recall that for the LRM model this spectral measure is given by (here $\bma=2\beta_1$ and $\bmb=2\beta_2$)
\begin{equation}\label{muc_ab_LRM}
    \mu_c(\omega)=\frac{\bmb}{4 \pi \beta^2}\sqrt{1-\frac{\bma^2}{\omega^2}}\sqrt{1-\frac{\omega^2}{\bmb^2}}~, ~~\bma<|\omega|<\bmb~.
\end{equation}
Clearly, here $\eta=0$, and $\mc{F}_0(\bome)=\sqrt{1-1/\bome^2}$, whereas the second square root factor corresponds to the behaviour in region IV. As can be seen from panel (c) of Fig. \ref{fig:spectral_regions}, the curve of $\mu_c(\omega)/C$ as a function of $\bome$ gradually collapses into $\mc{F}_0(\bome)$ in this region (shown by the dashed black curve).

\begin{figure}[h!]
		\centering
		\includegraphics[width=1.\textwidth]{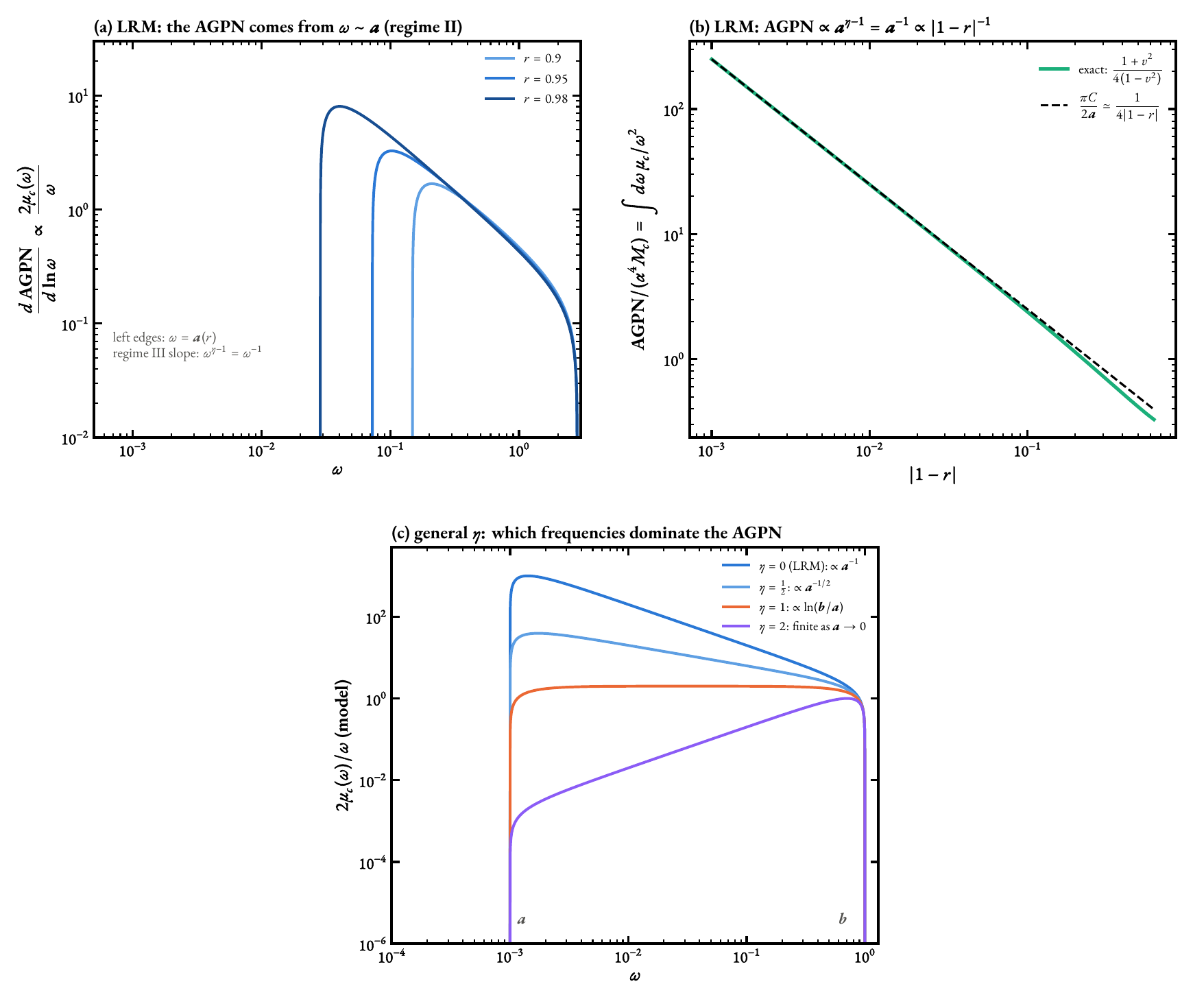}
		\caption{Illustration of scaling of the AGPN for different classes of spectral measures. Panel (a) and (b) show the derivative of the AGPN with respect to the logarithmic frequency and the AGPN, respectively, for the LRM model. The black dashed line in panel (b) shows an approximate formula for the AGPN we derived in the main text from scaling analysis close to the gap-closing transition point. The plots in panel (c) show the integrand of the AGPN integral (on a log-frequency scale) for different classes of spectral measures with varying $\eta$. }
		\label{fig:AGPN_scaling}
	\end{figure}

We now substitute this form for $\mu_c^{(\bma)}(\omega)$ in the AGPN integral and find out its scaling with $\bma$. The integral for the AGPN takes the form
\begin{equation}
    \frac{\agpn(r)}{\alpha^2(r) M_c(r)}=\int_{\mcE}~\frac{\td\mu_c(\omega)}{\omega^2} \simeq 2 C \bma^\eta \int_{\bma}^{\bmb}\frac{\mc{F}(\omega/\bma)}{\omega^2}~ \td \omega=2 C \bma^{\eta-1}  \int_{1}^{\bmb/\bma}\frac{\mc{F}(\bome)}{\bome^2}~\td \omega.
    \end{equation}
Now we use $\mc{F}_\eta(\bome) \sim \bome^\eta$ for $\bome \gg 1$ so that AGPN (written in terms of logarithmic variable) is $\propto \int \td \log \omega \frac{\mu_c(\omega)}{\omega} \propto \int \td \log \omega~  \omega^{\eta-1}$ and separate three cases (see panel (c) of Fig. \ref{fig:AGPN_scaling}). When $\eta<1$, the integrand grows towards small frequency, and hence the integral is dominated by region II, $\omega \sim \bma$. The AGPN scales as $\bma^{\eta-1}$, and hence diverges in the gap-closing limit $\bma \rightarrow 0$. On the other hand, for $\eta>1$, the integral is dominated by region IV, $\omega \sim \bmb$, and the AGPN stays finite at the gap-closing transition. Finally,  when $\eta=1$, the integrand in the log frequency scale is flat so that the AGPN scales as $\sim \log (\bmb/\bma)$.

For the LRM model spectral measure $\eta=0$, so that we have the AGPN $\propto 2C \bma^{-1} \int_{1}^{\bmb/\bma} \sqrt{1-\bome^2}\bome=\frac{\pi C}{2 \bma}$. Since $\bma=2 \beta_1 \simeq \sqrt{2} |1-r|$ near the gap-closing point, we see that the AGPN scales as $\sim \frac{\pi C}{2 \bma}=\frac{\bmb}{8 \beta^2 a} \simeq 
\frac{1}{4|1-r|}$. This agrees with scaling obtained from the exact expression for the AGPN we have derived in \eqref{AGP_N_final} (see panels (a) and (b) of Fig. \ref{fig:AGPN_scaling}).

The previous discussion makes it apparent that the spectral measure can have a gap-closing transition without the corresponding AGPN being divergent at that limit. Specifically, if at the closing point the continuous measure vanishes faster than linearly in frequency, then there is not enough spectral weight at low frequency for AGPN to diverge. The gap closing in the spectral measure is necessary, but not sufficient for the divergence of the AGPN.\footnote{A more in-depth discussion on this issue and construction of examples of spectral measures where this fact is manifested are out of scope of the present paper, and we leave them for a future study.}

\section{Conclusion and discussion}\label{sec_conclusions}

The physical observation that has played a central role in the present work is the fact that the spectral measure computed from the two-point time correlation function of the GFO ($C_X(t)=\braket{X(t)X}$) associated with a given parameter-dependent quantum mechanical Hamiltonian determines both the Lanczos coefficients (which quantify the growth of this operator under Heisenberg time evolution) as well as the AGPN, which is commonly studied as a measure of the sensitivity of the energy eigenstates to changes in the Hamiltonian parameters. The spectral measure, in general, can have continuous and discrete parts, where the infinite-time saturation value of the correlation function $C_X(t)$, if it is non-zero, determines the strength of the discrete part.\footnote{As we have discussed in \S \ref{ssec_inf_av}, in writing this statement we have assumed that the spectral measure does not have any atom away from zero frequency. This is the case for the LRM model.} Both quantities studied in this paper, namely the set of Lanczos coefficients and the AGPN, are determined by this spectral measure; however, while the full measure contributes to the final values of the Lanczos coefficients, it is only the continuous part that determines the AGPN.

For the specific LRM model we have focused on as the physical example in this work, the spectral function associated with the corresponding GFO, for generic values of the Hamiltonian parameter $r \neq 1$, has support on two disjoint intervals on the real line, rather than a single continuous support. This makes finding polynomials orthogonal with respect to this measure mathematically more challenging. Nevertheless, this task can be performed by utilising a well-studied procedure from the mathematics literature, where one uses a polynomial function to map the spectral measure supported on several intervals to a single interval, and subsequently finds the required orthogonal polynomials and recurrence coefficients by inverse mapping \cite{geronimo1988orthogonal}.\footnote{See also the recent work \cite{Murugan:2026rfa}, where a different approach based on the Riemann-Hilbert formulation of orthogonal polynomials was adapted to approach this mathematical problem. } There is also an additional complication that one encounters for the present model, which is that the autocorrelation function, for generic values of $r$, saturates to a nonzero constant value, thereby contributing a delta function to the spectral function along with the continuous part. We take this discrete part into account by following the so-called Uvarov modification procedure \cite{uvarov1969connection}. The upshot of the entire procedure is that for generic values of $r \neq 1$, the even- and odd-indexed Lanczos coefficients branch out into two asymptotically constant sequences, which merge onto a single constant value at $r=1$, thereby capturing the gap closing the phase transition in the global spectrum of the LRM model. We can also determine the set of orthonormal polynomials corresponding to this spectral measure in terms of the Chebyshev polynomials of the second kind. 

The connection between the Lanczos coefficients and the AGPN that we have alluded to above can be illustrated clearly for this model by deriving the analytical expression for the AGPN directly from the Lanczos coefficients associated with the continuous part of the total spectral measure.  To this end, we have first derived a generic expression for the AGPN in terms of the Jacobi matrix $J_c$ whose elements are these Lanczos coefficients and subsequently used it to derive the analytical expression for the AGPN. It was shown that the gap in the spectral measure, which gives rise to quasiperiodicity in the Lanczos coefficients, causes the AGPN to diverge at the gap-closing phase transition.   

This general theory of polynomial mapping can also be directly applied to determine the AGPN (which is an integral over the continuous part of the spectral measure) without having to first compute the Lanczos coefficients.  In this approach, we expressed the relation between the AGPN and the spectral measure of the GFO as a sum of simple integrals over a transformed probability measure supported on a single interval, subsequently utilised this generic strategy for the LRM model, and showed that it reproduces the analytical expression for the AGPN previously derived in \cite{Lrmt1}. This expression for the AGPN diverges at the point $r=1$, signalling the closure of the spectral gap and hence the phase transition in the  macroscopic spectrum of the model. 

\textbf{Future directions.} We shall conclude by pointing out a few interesting directions along which the results presented in this paper can be pursued further. 

Firstly, in this paper, we have dealt with the situation where the system is imagined to be at an infinite temperature, so that the inner product in the space of operators is given by the Hilbert-Schmidt inner product. As the next step, it would be interesting to calculate the finite-temperature correlation function of the GFO by considering the Wightman inner product, which was used in \cite{Parker:2018yvk}, and calculate the corresponding Lanczos coefficients to understand the effect of the temperature. 

Secondly, in this paper, we have focused on a specific example where the continuous part of the spectral function has support over two disjoint intervals on the real line. It would be interesting to study examples where the spectral function has support over more than two disjoint intervals on the real line. In that case, the general mathematical theory of polynomial mapping discussed in \S \ref{ssec_Tmap_theory} remains valid, and a natural question one can ask is whether the AGPN can be related to the Cauchy transform of the spectral function or any of its descendants. 

Finally, we note that we have fixed the inner product on the operator Hilbert space to be the Hilbert-Schmidt inner product, so that the system is assumed to be at infinite temperature. As a natural generalisation, we can consider the LRM model in equilibrium at finite temperature and work out the corresponding spectral measure, orthogonal polynomials and the Lanczos coefficients. In that case, there are different choices of the inner product that one can use to incorporate the finite temperature density matrix \cite{viswanath1994recursion}. As is natural in quantum field theory, \cite{Parker:2018yvk} employed the Wightman inner product, as this allows one to relate the bound on chaos derived in \cite{Parker:2018yvk}
 with the finite-temperature bound in \cite{Maldacena:2015waa}. We hope to explore the finite-temperature physics of the LRM model in future.

\begin{center}
	\bf{Acknowledgments}
\end{center}

The work of Ankit Gill is supported by the Armenian Higher Education and Science Committee under the ARPI Remote Laboratory program Grant No. 24RL-1C024 and research project 26PostDoc-1C006.
The work of Kunal Pal is supported by the YST Program at the APCTP through the Science and Technology Promotion Fund and Lottery Fund of the Korean Government. This was also supported by the Korean Local Governments -
Gyeongsangbuk-do Province and Pohang City.

We thank ChatGPT and Claude for very useful discussions on the topic of the present paper, for suggesting important relevant references, and for help in verifying calculations, specifically those presented in Sections \ref{ssec_Lanczos} and \ref{sec_AGPN_mapping}. The final versions of Figs. \ref{fig:polynomial_map}, \ref{fig:spectral_regions} and \ref{fig:AGPN_scaling} were generated using Claude. The results presented in the manuscript were derived and verified by the authors, and they take full responsibility for their accuracy and correctness.

\appendix

\section{Weights of the polynomial mapping from the continuous measure}\label{sec_weights}
Here we shall briefly discuss the derivation of an expression for the weight factors $w_i$ in terms of the measure $\mu_c$ supported on several disjoint intervals and the mapping function.  We start from the defining relation \eqref{mapping_def}, and concentrate on a branch $\mcE_i$, on which the mapping function $T$ is monotonic and has inverse relation $y_i=T^{-1}_i(x)$. Now consider changing the variable from $y$ to $x=T(y)$, so that $\td y=\td x/|T^\prime(y)|$, and hence the LHS of \eqref{mapping_def}, for this branch, can be rewritten as 
\begin{equation}
    \int_{\mcE_i} f(y) \mu_c(y) ~\td y = \int_{\mcE_0} f\bift{T^{-1}_i(x)}\frac{\mu_c(y_i)}{|T^\prime(y_i)|} \td x~. 
\end{equation}
Now summing over all the branches and comparing with the right-hand side, we see that since the equality must be valid for every function $f$, the integrands must agree branch by branch
\begin{equation}
    w_i(x) \mu_0(x) = \frac{\mu_c(y_i)}{|T^\prime(y_i)|}~.
\end{equation}
Now, again summing this relation over all branches, and using the fact that $\sum_i w_i=1$, we have the following relation between measures before and after the transformation,
\begin{equation}
    \mu_0(x)=\sum_i \frac{\mu_c(y_i)}{|T^\prime(y_i)|}~.
\end{equation}
Dividing the previous two relations, and eliminating $\mu_0$, we see that $w_i(x)$ is the conditional probability that a point with $T(y)=x$ lies on the $i$-th branch,
\begin{equation}\label{weights2}
    w_i(x) = \frac{\mu_c(y_i)/|T^\prime(y_i)|}{\sum_i \mu_c(y_i)/|T^\prime(y_i)|}~.
\end{equation}

We already have an expression for $w_i$ in \eqref{weights1}, and equating these two expressions, we get back the relation between the two measures we derived previously,
\begin{equation}
    \mu_c(y)= |W(y)| \mu_0(T(y)),~~~y \in \mcE_i~.
\end{equation}

For the two-cut LRM model spectral measure,  $|T^\prime(y_1)|=|T^\prime(y_2)|$. Hence, from the symmetry of the measure, it follows from \eqref{weights2} that $w_1=w_2=1/2$. This is the choice we have used in the main text.

\section{Discrete part of the spectral measure and Lanczos coefficients}\label{sec_atom_LC}
In the main text, we have discussed the effect of the discrete part of the total spectral measure $\td \mu(\omega)$, which comes from the non-zero infinite-time average value of the autocorrelation function of the initial operator, on the final Lanczos coefficients (see \S \ref{ssec_discre_LC}, where we took into account this discrete part through the Uvarov modification procedure). In this section we shall discuss a few points related to this connection from a different perspective. 

To begin with, consider the following unitary map between the space of functions in $P_n \in L^2(\mu)$ and the space of sequences $e_n \in l^2(\mb{N}_0)$: $\mc{U}: L^2(\mu) \rightarrow l^2(\mb{N}_0)$, so that we have 
\begin{equation}\label{L2_l2_norm}
    ||f||^{2}_{L^2(\mu)} = \int |f(\omega)|^2 ~\td \mu(\omega) = \sum_{n=0}^\infty|c_n|^2 = ||\mc{U}f||^2_{l^2}~,
\end{equation}
where\footnote{Since, for the purpose of the present paper, we are considering the spectral measure induced by a Hermitian initial operator under a self-adjoint Liouvillian superoperator with respect to the Hilbert-Schmidt inner product, the measure is real, and hence the orthogonal polynomials can always be chosen to have real coefficients.}
\begin{equation}\label{Uf_n}
    c_n= (\mc{U}f)_n=\int P_n^*(\omega) f(\omega)~ \td \mu(\omega)~.
\end{equation}
Here $P_n(\omega)$ denotes a complete set of polynomials orthogonal with respect to $\mu$. The action of the map $\mc{U}$ on an element of the orthogonal basis gives the standard unit vectors in $l^2$: $\mc{U}P_n=e_n$, where $e_n=(0,0, \cdots 1, 0, \cdots)$, i.e., has $1$ in the $n$-th position. 

Now, denoting by $M_\omega$ the operation of multiplication by $\omega$, $(M_\omega f)(\omega)=\omega f(\omega)$, we can write the recurrence relation for the orthogonal polynomials as (we have assumed that the diagonal Lanczos coefficients are zero, which is the case for the models considered in the main text): $M_\omega P_n(\omega)=b_{n+1}P_{n+1}(\omega)+b_n P_{n-1}(\omega)$. Applying both sides of this relation by $\mc{U}$, we have: $\mc{U}M_\omega P_n(\omega) =J e_n $, where $J$ is the Jacobi matrix with zero diagonal elements and the $b_n$ coefficients as the sub-diagonal coefficients. This relation, along with the fact that $\mc{U}P_n=e_n$, therefore indicates that $\mc{U}M_\omega \mc{U}^{-1}=J$, i.e.,  multiplication by $\omega$, expressed in the basis of orthonormal polynomials $P_n$ is represented by the Jacobi matrix $J$, which is also the tridiagonal representation of the initial operator in the Krylov basis. 

Next, we want to relate the zero mode of the Jacobi matrix to the discrete part of the spectral measure. This can be achieved by using the above construction as follows.  The zero mode of $J$ satisfies $J\psi=0$, i.e., $b_{n+1}\psi_{n+1}+b_n\psi_{n-1}=0$. On the other hand, substituting $\omega=0$ in the recurrence relation for the orthonormal polynomials (see e.g., \eqref{recurrence_orthonormal}, with $x=\omega$), we see that $P_n(0)$ satisfies the same relation as $\psi_n$, so that $\psi_n=P_n(0)$. It would be useful in the following to use the indicator function defined in \eqref{indicator}, which can be seen to satisfy the properties: $M_{\omega}\chi_{(0)}=0$ (since $M_\omega$ is just multiplication by $\omega$) and $J(\mc{U} \chi_{(0)})=0$ (this follows from the relation $\mc{U}M_\omega \mc{U}^{-1}=J$ we have established in the previous paragraph). The second property indicates that $\mc{U} \chi_{(0)}$ is a zero mode of the Jacobi matrix (provided it is non-zero), or in other words,  $\mc{U} \chi_{(0)}$ is proportional to $\psi$. The proportionality constant can be determined by noting from \eqref{Uf_n} that $(\mc{U} \chi_{(0)})_n= \mu(\{0\}) P_n(0)$. Hence, we have the following relation: $\mc{U} \chi_{(0)}= \mu(\{0\}) \psi$. 

We now compute the measure at $\omega=0$ as follows. We have the following relation 
\begin{equation}
    \mu(\{0\})=||\chi(0)||^2_{L^2(\mu)} = ||\chi(0)||^2_{L^2(\mu)}=\mu(\{0\})^2 ||\psi||^2_{l^2}~,
\end{equation}
where we have used \eqref{L2_l2_norm} and $\mc{U} \chi_{(0)}= \mu(\{0\}) \psi$. Assuming that the zero-mode sequence is square summable (which must be the case if there is an atom at $\omega=0$ with $\mu(\{0\})>0$), we then have
\begin{equation}\label{mu0_psi}
    \mu(\{0\})= \frac{|\psi_0|^2}{||\psi||^2_{l^2}} = \Bift{\sum_{n=0}^\infty |P_n(0)|^2}^{-1}~,
\end{equation}
where we used the fact that $\psi_0=P_0(0)=1$. This is the generic relation between the value of the spectral measure at the discrete atom at $\omega=0$ and the polynomials orthonormal with respect to the full measure. 

As the next step, we express $\mu(\{0\})$ in terms of the Lanczos coefficients, which are the elements of the Jacobi matrix: $J_{n.n+1}=J_{n+1,n}=b_{n+1}$ and $J_{nn}=a_n=0$. Also the condition $(J\psi)_{n}=0$ takes the form $b_n \psi_{n-1} + b_{n+1}\psi_{n+1}=0$, and we shall assume that $b_0=0$. To express $\mu(\{0\})$ in terms of the Lanczos coefficients, from the relation \eqref{mu0_psi} derived above, we need to express the $l^2$ norm of the zero mode in terms of the Lanczos coefficients. To this end, we start from the zeroth row of the condition $J\psi=0$, which gives $b_1 \psi_1=0$. Assuming $b_1 \neq 0$, we then have $\psi_1=0$. Continuing this for even rows, we see that components $\psi_{2k+1}=0$ for all values of $k$\footnote{This can be seen directly from that relation $\psi_n=P_n(0)$, and the fact that, since the spectral measure is symmetric, the odd-indexed polynomials vanish at $\omega=0$. } On the other hand, for the odd rows $n=2k-1$ (with $K \geq 1$) we have $b_{2k-1} \psi_{2k-2}+b_{2k}\psi_{2k}=0$, so that $\psi_{2k}=-\frac{b_{2k-1}}{b_{2k}}\psi_{2k-2}$. Iterating this relation, starting from $\psi_0=1$ gives\footnote{This relation is known in the literature. Here we make use of this in the context of the LRM model and have presented the derivation above for completeness. We also refer to \cite{Menzler:2026exw} for a recent work where this formula has been employed in the context of the so-called Krylov edge spectroscopy. }
\begin{equation}\label{psi_2k}
    \psi_{2k} = (-1)^k \prod_{j=1}^k \frac{b_{2j-1}}{b_{2j}}~.
\end{equation}
Therefore, we arrive at the following relation between the Lanczos coefficients and the spectral measure at $\omega=0$,
\begin{equation}\label{mu_0_bn}
    \mu(\{0\})= \frac{|\psi_0|^2}{||\psi||^2_{l^2}} = \Bift{\sum_{k \geq0 } \psi_{2k}^2}^{-1}=\Bift{\sum_{k \geq0} \Bitd{ \prod_{j=1}^k \frac{b_{2j-1}}{b_{2j}}}^2}^{-1}~.
\end{equation}

\textbf{For the LRM model.} We shall now apply this general relation derived above for the set of Lanczos coefficients in \eqref{bn_even} and \eqref{bn_odd} for the LRM model to show that the weight of the discrete delta atom at $\omega=0$ in the spectral measure is given by the infinite-time saturation value of the correlation function: $C_X^\infty(v)=(1-v^2)/2$ (recall that $v=\text{min}(r, r^{-1})$). Since $b_1/b_2=1$, we have $\psi_2^2=1$. For $j \geq 2$, we have from \eqref{bn_even} and \eqref{bn_odd}, 
\begin{equation}
    \frac{b^2_{2j-1}}{b^2_{2j}}=v^2\frac{1+v^{2j-4}}{1+v^{2j}}~.
\end{equation}
Therefore, for $k \geq 2$, we have 
\begin{equation}\label{psi_2k_LRMT}
    \psi_{2k}^2=v^{2(k-1)}\prod_{j=2}^k \frac{1+v^{2j-4}}{1+v^{2j}} = \frac{2 v^{2(k-1)}(1+v^2)}{(1+v^{2k-2})(1+v^{2k})}~.
\end{equation}
Since with $k=1$, the above formula gives the correct result $\psi_2^2=1$, this formula holds for all $k \geq 1$. Substituting these expressions for $\psi_{2k}^2$ in \eqref{mu_0_bn} (with $\psi_0^2=1$, and $v<1$), and evaluating the resulting summation, we have $\sum_{k \geq0 } \psi_{2k}^2=2/(1-v^2)$, so that the spectral weight at the zero frequency is $\mu(\{0\})=(1-v^2)/2$ -- this is just the infinite-time saturation value of the correlation function $C_X(t,v)$ (see eq. \eqref{CX_saturation}).  When $r=1$, we have $v=1$, so that $\psi_{2k}^2=1$ $\forall k$, and hence the infinite sum in $\mu(\{0\})$ diverges, thereby making the discrete part of the measure, and hence the infinite-time saturation value of the correlation function, zero. 

\section{Spectral measure at the origin and the infinite-time saturation value of the Krylov basis wavefunctions}\label{sec_inftime_wavefun}

In this section, which is a continuation of Appendix \ref{sec_atom_LC}, we shall discuss the connection between the weight of the discrete part of the spectral measure $\mu(\{0\})=C_X^\infty$ and the infinite-time average of the semi-infinite Krylov chain wavefunctions, as well as elaborate on some physical consequences of the presence of a gap in the continuous part of the spectral measure. 

Let us go back to the general situation discussed in \S \ref{ssec_Lanzos_measure}, i.e.,  the growth of an initial quantum operator under time evolution in terms of the Krylov basis generated by the Liouvillian superoperator starting from the initial operator. Consider the wavefunction on the semi-infinite Krylov chain \cite{Parker:2018yvk}, written in terms of the orthonormal polynomials $P_n(\omega)$ as, 
\begin{align}\label{phi_n_t}
    \phi_n(t)=i^{-n} \avgc{O_n|O(t)} &= i^{-n} \int P_n(\omega) e^{i \omega t} \td \mu(\omega)\nonumber\\
    &=i^{-n} \Bitd{C^\infty_O P_n(0)+ \underbrace{\int_{\mc{S}_\omega} P_n(\omega) e^{i \omega t} \td \hat{\mu}_c(\omega)}_{:=\phi_n^c(t)}}~,
\end{align}
where in the expression in the second line we have separated the contribution of the discrete and continuous parts of the total spectral measure (see \eqref{spectral_X_norm}), and the second integral is over the support of the continuous part of the distribution, which we have denoted as $\phi_n^c(t)$.\footnote{Note that the spectral function can have support over disjoint intervals. If there is a gap at the origin, then the integral does not have support at $\omega=0$. } We define the finite-time average of the wavefunction as (here $T$ is finite)
\begin{align}\label{phin_bar_T}
    \bar{\phi}_n^T:=\frac{1}{T}\int_{0}^T \phi_n(t) ~\td t &= i^{-n} \int P_n(\omega) g_T(\omega) ~\td \mu(\omega)\nonumber\\
    &=i^{-n} \Bitd{C^\infty_O P_n(0)+ \int_{\mc{S}_\omega} P_n(\omega) g_T(\omega)~\td \hat{\mu}_c(\omega)}~,
\end{align}
where $g_T(\omega)$ was defined previously in the main text; see eq. \eqref{gT_omega}.

Next, we want to take the $T \rightarrow \infty$ limit of the finite-time averaged wavefunctions by utilising Lebesgue's dominated convergence theorem \cite{royden1988real, rudin}. First, for each fixed frequency, $P_n(\omega)g_T(\omega)  \rightarrow P_n(\omega)\chi_{0}(\omega)$ in the infinite-time limit. Secondly, since $|g_T(\omega)| \leq 1$, we have $|P_n(\omega)g_T(\omega)| \leq |P_n(\omega)|$. Furthermore, since the spectral measure has bounded support, and $P_n(\omega)$ are polynomials orthonormal with respect to it, $P_n(\omega)$ are bounded on the support, $\int |P_n(\omega)| \td\mu(\omega) < \infty $. Thus, all the hypotheses of the dominated convergence theorem are satisfied \cite{royden1988real, rudin}, and we have the following expression for the infinite-time average of the Krylov chain wavefunctions
\begin{equation}
   \bar{\phi}_n^\infty=\lim_{T \rightarrow \infty}  \bar{\phi}_n^T = i^{-n} \int P_n(\omega) \chi_{(0)}(\omega) ~\td \mu(\omega)=i^{-n} P_n(0) \mu(\{0\})=i^{-n} \psi_n \mu(\{0\})~.
\end{equation}
Thus, if there is no discrete atom at zero frequency, the infinite-time average values of all the Krylov-chain wavefunctions vanish. On the other hand, when there is a discrete part in the spectral measure, the infinite-time averages of the wavefunctions are proportional to the components of the zeroth mode of the Jacobi matrix times the weight of the discrete part (which, in turn, is nothing but the infinite-time average value of the autocorrelation function of the initial operator, i.e., $i^n \phi_0$). We have established previously, for a Jacobi matrix with all zero diagonal entries, that the odd components of the zero mode vanish, while the even ones can be expressed in terms of the $b_n$ coefficients as in the formula
\eqref{psi_2k}. Therefore, the infinite-time average of all the odd wavefunctions vanishes: $\bar{\phi}_{2k+1}^\infty=0$, and that of the even-indexed ones can be written in terms of the Lanczos coefficients as
\begin{equation}
    \bar{\phi}_{2k}^\infty = \mu(\{0\}) \prod_{j=1}^k \frac{b_{2j-1}}{b_{2j}}~, ~~ k \geq 0~.
\end{equation}
For the LRM model, where the exact expressions for all the Lanczos coefficients are known (eqs. \eqref{bn_even} and \eqref{bn_odd}), we have already evaluated this product and derived the expression for the even components of the zero mode in \eqref{psi_2k_LRMT}, so that the expression for the infinite-time average of the Krylov chain wavefunctions is given by
\begin{equation}
    \bar{\phi}_{2k}^\infty(v) = \frac{1-v^2}{2} \Bitd{\frac{2 v^{2(k-1)}(1+v^2)}{(1+v^{2k-2})(1+v^{2k})}}^{1/2}~.
\end{equation}

We can also estimate the rate of convergence of the time-average of the wavefunction and the effect of the gap in the support of the continuous part of the spectral measure at the origin. For every nonzero frequency, we have $|g_T(\omega)|= \frac{|e^{i \omega T}-1|    }{|\omega|T}\leq \frac{2}{|\omega|T}$. 
Now assume that the continuous part of the spectral measure has a gap at the origin, of width $2 d$.\footnote{The following argument is valid for any spectral measure whose continuous part has a gap at $\omega=0$. For the LRM model, where the spectral function has support over two disjoint intervals, $d=\beta_1(r)$. }
Due to this spectral gap, $|\omega| \geq 2 d$, and thus, $|g_T(\omega)|\leq  \frac{1}{d T}$ throughout the support. Using this inequality in the expression in the second line of \eqref{phin_bar_T}, along with the fact that the continuous part $\hat{\mu}_c(\omega)$ of the measure is a positive function which is dominated by the full measure $\mu(\omega)$, we have, from the Cauchy-Schwarz inequality, the following bound 
\begin{align}
    |\bar{\phi}_n^T-i^{-n} C^\infty_O P_n(0)| \leq \frac{1}{d T} \int_{\mc{S}_\omega}|P_n(\omega)| ~\td \hat{\mu}_c(\omega) \leq \frac{\sqrt{M_c}}{dT}\Bift{\int_{\mc{S}_\omega}|P_n(\omega)|^2 ~\td \hat{\mu}_c(\omega) } \leq \frac{\sqrt{M_c}}{dT}~,
\end{align}
where $M_c$ denotes the total mass of the continuous part of the measure, and hence is equal to $M_c=1-C^\infty_O$. Since, $\mu$ is a normalised probability measure, $M_c<1$\footnote{For the LRM model $X$ operator, $M_c(v)=(1+v^2)/2$ ($v<1$), see eq. \eqref{C_int_Mc}. }, and hence, for all values of $n$ we have the following estimate of the `rate' of convergence to the infinite-time saturation value
\begin{equation}
    |\bar{\phi}_n^T-i^{-n} C^\infty_O P_n(0)| \leq \frac{1}{dT}~,~~\forall n~.
\end{equation}
Note that the presence of the gap at $\omega=0$ is important in establishing the bound, namely, without the gap the frequency could take values arbitrarily close to zero, and the factor of $1/|\omega|$ in $G_T(\omega)$ would prevent the preceding argument from producing a uniform bound.

It is also interesting to ask what happens at the infinite-time limit, without the average. To this end, we note that the function $P_n(\omega) \hat{\mu}_c(\omega)$ is absolutely integrable. This follows from the fact that, since the spectral measure has a compact support, the orthogonal polynomials $P_n(\omega)$ are bounded functions on it, so that
\begin{equation}
    \int_{\mc{S}_\omega} |P_n(\omega) \hat{\mu}_c(\omega)| \td \omega \leq \text{sup}_{\omega \in \mc{S}_\omega}  |P_n (\omega)|  \int_{\mc{S}_\omega} |\hat{\mu}_c(\omega)| \td \omega < \infty~.
\end{equation}
Utilising this observation that $P_n(\omega) \hat{\mu}_c(\omega) \in L^1(\mb{R})$ in \eqref{phi_n_t} we have, from the Riemann-Lebesgue lemma, $\lim_{t \rightarrow \infty} \phi_n^c(t) =0$, therefore, for each fixed $n$ the Krylov wavefunctions, in the infinite-time limit converges to $\lim_{t \rightarrow \infty} \phi_n(t) =i^{-n}C^{\infty}_O \psi_n$. 

\textbf{Atoms away from zero frequency and the spectral measure.}
We now briefly discuss the nature of spectral functions with discrete atoms away from zero frequency. First, note that, in contrast to atoms at zero frequency, which, as we have discussed in the main text, contribute a constant non-decaying amount to the autocorrelation function, atoms away from zero give rise to persistent oscillations, since the autocorrelation function corresponding to \eqref{measure_generic} can be written as
\begin{equation}
    C_0(t)=C_O^\infty+2 \sum_{k} c_k \cos{\omega_k t}+C_c(t)~,
\end{equation}
where $C_c(t)$ denotes the contribution of the (absolutely) continuous part of the measure. This term typically decays out in the long-time limit, leaving the cosine part. 

As a very simple example with a two-level system, consider the one-parameter class of Hamiltonians $H(r)=(r/2)\sigma_z$ and the initial operator $O=\sigma_x$ constructed from Pauli matrices, so that the Liouvillian superoperator is $\mc{L}=[H,O]=ir\sigma_y$. The Heisenberg-evolved initial operator is $O(t)=\cos{(r t)}\sigma_x-\sin{(r t)}\sigma_y$, whereas, the autocorrelation function is $C_0(t)=\avgc{\sigma_x|\sigma_x(t)}=\cos{(r t)}$. The corresponding spectral measure therefore is purely discrete with two atoms away from the origin: $\mu(\omega)=\frac{1}{2}(\delta(\omega-r)+\delta(\omega+r))$. 

The AGPN, even though it is not affected by the atom at zero frequency, gets contributions from discrete parts at non-zero frequencies, if they are present. For the spectral measure in \eqref{measure_generic}, the AGPN integral takes the form
\begin{equation}
    \frac{\agpn(r)}{\alpha^4(r)} = \int_{\mcE} \frac{\td \hat{\mu}_c(\omega)}{\omega^2} + 2 \sum_{k}\frac{c_k}{\omega_k^2}~.
\end{equation}
It will be interesting to investigate the effect of these discrete atoms in some realistic examples. We hope to return to this problem in future work.

\section{Lanczos coefficients without the Uvarov modification procedure}\label{sec_LC_altn}
In \S \ref{ssec_discre_LC} we derived the expressions for the Lanczos coefficients (see eqs. \eqref{bn_even}  and \eqref{bn_odd}) and the orthonormal polynomials corresponding to the full spectral measure including the discrete atom by employing the Uvarov modification procedure. In the present section, we shall show that, due to the specific symmetry property of the spectral measure \eqref{spectral_X_norm}, it is in fact possible to determine the Lanczos coefficients directly from the recurrence relation of the polynomials orthonormal with respect to the transformed measure. We shall also discuss the utility of the Uvarov method, and why it will be unavoidable in other situations.

Consider a spectral measure $\mu(y)$, and the associated orthonormal polynomials $P_n(y)$, $\braket{P_n(y), P_m(y)}_\mu=\delta_{nm}$. We shall assume that the spectral measure is symmetric, so that the corresponding orthonormal polynomials have definite parity ($P_{2k}(y)$ are even functions of $y$, whereas $P_{2k+1}(y)$ are odd functions, $k=0,1,2\cdots$). We begin by noticing that the Jacobi matrix $J_\mu$ corresponding to these polynomials is the matrix of multiplication by the variable $y$ in the orthonormal basis $\{P_n\}$. This can be seen easily from the recurrence relation $yP_n(y)=b_{n+1}P_{n+1}(y)+a_nP_n(y)+b_nP_{n-1}(y)$, which implies that $\braket{P_m(y), yP_n(y)}_\mu=b_{n+1}\delta_{m,n+1}+a_n \delta_{m,n}+b_{n}\delta_{m,n-1}=(J_\mu)_{mn}$, thereby establishing the claim in the previous sentence. From now on we shall assume that the diagonal elements of the Jacobi matrix $J_\mu$ are all zero, i.e., $a_n=0$.

Next, we find out the entries of the square of the  Jacobi matrix. Applying the recurrence relation twice, we have $\braket{P_m(y), y^2P_n(y)}=b_{n+1}b_{n+2} \delta_{m,n+2}+(b_{n+1}^2 +b_{n}^2)\delta_{m,n}+b_{n}b_{n-1} \delta_{m,n-2}$. Therefore, the only nonzero components of the matrix $J_\mu^2$ are the following: $(J_\mu^2)_{nn}=b_{n+1}^2 +b_{n}^2$ and $(J_\mu^2)_{n,n+2}=(J_\mu^2)_{n+2,n}=b_{n+1}b_{n+2}$. This indicates that $J_\mu^2$ never connects an odd index to an even index, and hence, this matrix splits into an even block and an odd block. Let us denote these two blocks, respectively, as $\mc{J}^e$ and $\mc{J}^o$. We shall focus on the odd-block matrix $\mc{J}^o$,\footnote{The reason why we consider the odd-block matrix is discussed below.} whose elements are written as, with $n=2k+1$, $k=0,1,2, \cdots$, 
\begin{equation}\label{odd_block_bn}
    (\mc{J}^o)_{kk}=b_{2k+1}^2+b_{2k+2}^2~,~~\text{and}~~(\mc{J}^o)_{k,k+1}=b_{2k+2}b_{2k+3}~.
\end{equation}
This matrix is thus tridiagonal. 

The idea now is to find out the spectral measure and the polynomials which are orthonormal with respect to it such that the corresponding Jacobi matrix is $\mc{J}^o$. In other words, denoting this to-be-determined measure by $\nu(s)$ and the corresponding Jacobi matrix by $J_\nu$ we want to find out $\nu$ such that $\mc{J}^o=J_\nu$. This can be achieved by using the symmetry property of the polynomials $P_n(y)$. The polynomials $P_{2k+1}(y)$, $k=0,1, \cdots$ are odd functions of $y$, hence $P_{2k+1}/y$ are even function, and hence a polynomial in $y^2=s$. We now introduce a degree $k$ polynomial $Q_k(y)$ such that $P_{2k+1}(y)=yQ_{k}(y^2)$. We consider the measure $\nu(s)$ defined in the following way (the integrals appearing on the two sides of the following relations are defined in the domain of support of the respective measures) 
\begin{equation}
    \int f(y^2) y^2 \td \mu(y) =\int f(s) \td \nu(s)~
\end{equation}
for all functions $f$, and argue that this is the sought-after measure. Note that due to the $y^2$ factor on the Left-hand side, if the measure $\mu(y)$ contains an atom at $y=0$, it does not contribute to the integral and is solely determined by the continuous part of the measure, i.e., if $\td \mu(\omega)= M_c(r)\bift{\td \mu_{c}(\omega)+\Lambda(r)\delta(\omega) ~\td \omega}$ (see eq. \eqref{spectral_X_norm}), we have
\begin{equation}\label{nu_measure}
    \int f(y^2) y^2 \td \mu(y)=M_c \int f(y^2) y^2 \td \mu_c(y) = \int f(s) \td \nu(s)~.
\end{equation}

From the orthonormality of the odd-indexed polynomials, we have 
\begin{equation}
    \braket{P_{2k+1}(y), P_{2l+1}(y)}_\mu = \int y^2 Q_k(y^2) Q_l(y^2) ~\td \mu(y) = \int Q_m(s)Q_l(s) \td \nu(s) =\delta_{kl}~,
\end{equation}
indicating that the polynomials $Q_k(s)$ are orthonormal with respect to the measure $\nu(s)$. With this identification, we can now see that the elements of the odd-block squared Jacobi matrix can be written as 
\begin{equation}
    (\mc{J}^o)_{lk} = \braket{P_{2l+1}(y), y^2P_{2k+1}(y)}_\mu= \int y^4 Q_k(y^2) Q_l(y^2) ~\td y = \int s~ Q_k(s)Q_l(s) ~\td s ~,
\end{equation}
indicating that the Jacobi matrix of Lanczos coefficients associated with auxiliary measure $\nu(s)$ is equal to the odd-block squared Jacobi matrix, i.e., $J_\nu=\mc{J}^o$. If the orthonormal polynomials corresponding to the measure $\nu(s)$ are known, the corresponding Lanczos coefficients can be found from the recurrence relation, which are the elements of  $\mc{J}^o$. Finally, the required $b_n$ coefficients can be determined using the relations in \eqref{odd_block_bn}. 

Let us now apply this procedure for the LRM model spectral function and first determine the auxiliary measure $\nu(s)$. The mapping function is $x=T(y)$, so that $y^2=s=4(\beta x+1)$. We have already determined that under the change of variable $y$ to $x$, the continuous part transforms to the measure in \eqref{BS_measure}. Now from \eqref{nu_measure} we have 
\begin{equation}
    \td \nu(s(x))= y^2M_c \td \mu_0(x) = \frac{4}{\pi}\sqrt{1-x^2} \td x~.
\end{equation}
Therefore, the measure $\nu(s(x))$, in the variable $x$ is twice the normalised semicircle distribution. Since an overall constant to the measure does not affect the Lanczos coefficients, we shall drop this factor of two. The polynomials orthonormal with respect to the semicircle measure are the Chebyshev polynomials of the second kind, $U_n(x)$, which satisfy the recurrence relation \eqref{Ch2nd_recurrence}. However, we need to change the variable from $ x$ to $ s$, in terms of which the recurrence relation takes the form 
\begin{equation}
    sU_n(s) = 4 U_n(s) +2 \beta \bift{U_{n+1}(s)+U_{n-1}(s)}~
\end{equation}
so that the nonzero coefficients of the Jacobi matrix $J_\nu$ are
\begin{equation}
    (J_\nu)_{nn} =4 ~,~~\text{and}~~ (J_\nu)_{n,n+1}=2\beta ~,~~\forall n \geq 0~.
\end{equation}
Substituting these in \eqref{odd_block_bn} we see that the Lanczos coefficients corresponding to $\mu$ satisfy the relations 
\begin{equation}
    b_{2k+1}^2+b_{2k+2}^2 = 4~,~~b_{2k+2}b_{2k+3}=2\beta ~,~~\forall k \geq 0~.
\end{equation}
Supplied with the initial condition $b_1=\sqrt{2}$ (which we already know from the moments computation in \S \ref{ssec_Lanzos_measure}) it can be seen from these two relations through induction that the odd and the even $b_n$ sequences are given by the expressions in \eqref{bn_even} and \eqref{bn_odd}.\footnote{Note that the Lanczos sequence in \eqref{ln_final} also satisfies these two conditions. The only difference between these and the Lanczos sequence $b_n$ associated with the full measure is the initial condition: the sole effect of the atom is to change the initial value of the sequence.} This concludes our derivation of the Lanczos coefficients of the full spectral measure including the atom at $y=0$. 

The previous procedure also explains why the odd-block of the squared Jacobi matrix was used to find the Lanczos coefficients. For the even-block, we can define a measure $\tilde{\nu}$ as 
\begin{equation}
    \int f(y^2) \td \mu(y) = \int f(s) \td \tilde{\nu}(s)~,
\end{equation}
so that (we recall that $P_{2k}(y)=p_k(y^2)$ from \S \ref{ssec_cont_LC})
\begin{equation}
    (\mc{J}^e)_{lk} = \braket{P_{2l}(y), y^2P_{2k}(y)}_\mu= \int y^2 p_{k}(y^2) p_l(y^2) ~\td \mu(y) = \int s~ p_k(s)p_l(s) ~\td \tilde{\nu}(s) ~,
\end{equation}
indicating that the Jacobi matrix associated with the measure $\tilde{\nu}$ is equal to the tridiagonal matrix $\mc{J}^e$. However, in contrast with the odd-block case above, the transformed measure $\td \tilde{\nu}$ retains the discrete part of the full measure $\td \mu$ (the odd-block measure avoids this due to the $y^2$ factor).  Therefore, without the Uvarov modification step, the Lanczos coefficients associated with the transformed measure are not known.

To summarise the previous discussion, for a symmetric measure, the corresponding Jacobi matrix only links even sites with odd sites (zero diagonal elements) so that the square of the Jacobi matrix splits into even and odd blocks. The elements in the odd block are the elements of the Jacobi matrix, in the variable $s=y^2$, of the auxiliary measure $y^2 \td \mu(y) $ (up to an overall constant normalisation, which does not affect the Lanczos coefficients), and the factor of $y^2$ means that the discrete part does not have any contribution, indicating that, as far as the odd block is concerned, the $\mu$ and $\mu_c$ give the same coefficients. Therefore, one has $ b_{2k+1}^2+b_{2k+2}^2 =l_{2k+1}^2+l_{2k+2}^2= 4~,~b_{2k+2}b_{2k+3}=l_{2k+2}l_{2k+3}=2\beta,~~\forall k \geq 0$.  On the other hand, the even-block measure still captures the atom, making it unsuitable for determining the $b_n$ coefficients without the Uvarov modification.

We note that this `shortcut' works in the present case because of a few features of the spectral measure of the LRM model. Firstly, the discrete atom is at the symmetry point $y=0$ of the measure, and this is also the critical point of the map $T(y)$.  This is the reason why the odd-block measure does not `see' the atom. If, e.g., a spectral measure has an atom at $y_0 \neq 0$ or has a symmetric pair of atoms at $\pm y_0$, then the discrete part(s) would have affected both the even and odd block measures. In these cases, the shortcut described above bypassing the Uvarov modification would not be useful. Secondly, the fact that the atom-free measure is a semicircle, whose corresponding recurrence coefficients and orthonormal polynomials are known, helps us to solve for the required $b_n$ coefficients. For a general non-symmetric spectral measure with an atom, one needs to use the Uvarov modification for computing the change in the Lanczos  coefficients due to this discrete piece.

\textbf{Lanczos coefficients from Mo\"bius map.} As we have seen in \S \ref{ssec_discre_LC}, the recursion of the odd sequence $x_k=b_{2k+1}^2$ is encoded in the map $x_{k+1}=F(x_k)$ where $F(x)=4\beta^2/(4-x)$. This is a Mo\"bius map, and it is possible to use this map again to show that the even and odd $b_n$ sequences are given by \eqref{bn_even} and \eqref{bn_odd}. Using the facts that the fixed points satisfy the relations $x_++x_-=4$ and $x_+x_-=4\beta^2$, we see that 
\begin{equation}
    \frac{F(x)-x_-}{F(x)-x_+} = \frac{x_-}{x_+} \frac{x-x_-}{x-x_+}~.
\end{equation}
Thus, if we consider a variable $\varpi_k=(x_k-x_-)/(x_k-x_+)$, then under the action of the map this gets multiplied by a constant at each step $\varpi_{k+1}=\Upsilon \varpi_k$, where $\Upsilon=x_-/x_+=v^2$. At the starting point of the recursion, $x_0=b_1^2=2$, and the value $2$ is the midpoint of two fixed points, so that $\varpi_0=-1$, and the previous observation indicates that $\varpi_k=-v^{2k}$. Now inverting the definition of $\varpi_k$, and substituting $\varpi_k=-v^{2k}$ along with the expressions for $x_{\pm}$, we have 
$b_{2k+1}^2=l_e^2 (1+v^{2k-2})/(1+v^{2k})$ and $b_{2k+2}^2=l_o^2 (1+v^{2k+2})/(1+v^{2k})$. These are the correct odd and even sequences we derived previously. 

\section{Relation of the transformed measure under polynomial mapping with the Marchenko-Pastur distribution}\label{sec_dmu0_MPdist}
In this section, we show that under an affine rescaling of the variable $x$, the measure $\td \mu_0(x)$ in \eqref{BS_measure} is just the well-known MP distribution studied in random matrix theory. Consider a transformation of variables, $\lambda=1+v^2+2 v x$. A little algebra then shows that under this transformation, the distribution $\td \mu_0(x)$ changes to the following
\begin{equation}
    \td \mu(\lambda)=\frac{1}{2\pi v^2 \lambda}\sqrt{\bift{(1+v)^2-\lambda}\bift{\lambda-(1-v)^2}} ~\td \lambda~.
\end{equation}
This is the same as the MP distribution, 
\begin{equation}
    \td \mu_{\text{MP}}(\lambda)=\frac{1}{2\pi c \lambda}\sqrt{\bift{\lambda_+-\lambda}\bift{\lambda-\lambda_{-}}} ~\td \lambda~,
\end{equation}
with $c=v^2=\text{min}(r,r^{-1})^2$, and $\lambda_{\pm}=(1\pm\sqrt{c})^2$. The MP distribution is the asymptotic average eigenvalue distribution of the Wishart random matrix ensemble. Specifically, consider an $N\times M$ random matrix $\mc{M}$ whose elements are independent and identically distributed random variables with zero mean and unit variance. Then the $N \times N $ random matrices $\mc{W}=M^{-1}\mc{M}\mc{M}^\dagger$ with correlated entries constitute a Wishart (also called Laguerre) ensemble (here $c=N/M\leq 1$ is kept fixed when the limits $N,M \rightarrow \infty$ are taken) \cite{Potters, livan2018introduction}. 

Therefore, the measure $\td \mu_0(x)$ can be thought of as the asymptotic ensemble-averaged eigenvalue distribution of a random matrix drawn from the Wishart ensemble. Furthermore, the AGPN, which we showed in eq. \eqref{AGPN_Gmu0} to be related to the Cauchy transform of the measure $\td \mu_0(x)$ can now be related to the Cauchy transform of the MP distribution as
\begin{equation}
    \agpn(r)/\alpha^4(r)=-\frac{M_c(v)^2}{2}G_{MP}(0)=\frac{M_c(v)^2}{2}m^{MP}_{-1}~,
\end{equation}
where $m_1^{MP}$ denotes the inverse first moment of the MP distribution. Now, using the fact that $m_1^{MP}=1/(1-c)$, where $c=v^2$ for the present case, we get back the expression for the AGPN in 
\eqref{AGPN_Cinf}. The divergence of the AGPN at $v=1$ (i.e., $r=1$) can now be identified as the point when one of the edges of the MP distribution goes to zero ($\lambda_-=1-v^2 \rightarrow0$). This can be understood from the fact that the inverse first moment is $N^{-1} \text{Tr} \mc{W}^{-1}$, and hence, being a sum over inverse eigenvalues of the Wishart matrix, is dominated by the lowest eigenvalues, which approach zero as $v \rightarrow 1$, making the AGPN divergent.

\bibliography{reference}

@article{PhysRevE.98.062140,
  title = {Localized mode and nonergodicity of a harmonic oscillator chain},
  author = {Ishikawa, Fumihiro and Todo, Synge},
  journal = {Phys. Rev. E},
  volume = {98},
  issue = {6},
  pages = {062140},
  numpages = {8},
  year = {2018},
  month = {Dec},
  publisher = {American Physical Society},
  doi = {10.1103/PhysRevE.98.062140},
  url = {https://link.aps.org/doi/10.1103/PhysRevE.98.062140}
}

@article{Dehesa,
title = {Lanczos method of tridiagonalization, Jacobi matrices and physics},
journal = {Journal of Computational and Applied Mathematics},
volume = {7},
number = {4},
pages = {249-259},
year = {1981},
issn = {0377-0427},
doi = {https://doi.org/10.1016/0771-050X(81)90052-8},
url = {https://www.sciencedirect.com/science/article/pii/0771050X81900528},
author = {Jesus S. Dehesa},
}

@book{viswanath1994recursion,
  title={The recursion method: application to many body dynamics},
  author={Viswanath, VS and M{\"u}ller, Gerhard},
  volume={23},
  year={1994},
  publisher={Springer Science \& Business Media}
}

@article{Pollock:2025acf,
    author = "Pollock, Kl{\'e}e and Kroth, Jonathan D. and Pagliaroli, Nathan and Iadecola, Thomas and Riddell, Jonathon",
    title = "{Energy dynamics in a class of local random matrix Hamiltonians}",
    eprint = "2502.05045",
    archivePrefix = "arXiv",
    primaryClass = "cond-mat.stat-mech",
    doi = "10.1103/5469-njfq",
    journal = "Phys. Rev. Res.",
    volume = "7",
    number = "3",
    pages = "033129",
    year = "2025"
}

@article{Gill:2025upp,
  title = {Geometry of quantum states in random matrix ensembles and the chaos-integrability transition},
  author = {Gill, Ankit and Kim, Keun-Young and Pal, Kunal and Pal, Kuntal},
  journal = {Phys. Rev. D},
  volume = {114},
  issue = {6},
  pages = {066021},
  numpages = {30},
  year = {2026},
  month = {Sep},
  publisher = {American Physical Society},
  doi = {10.1103/zhpp-s6fj},
  url = {https://link.aps.org/doi/10.1103/zhpp-s6fj}
}

@article{Lrmt1,
    author = "Gill, Ankit and Pal, Kunal and Pal, Kuntal",
    title = "{Spectral and dynamical properties of local random matrix Hamiltonians}",
    eprint = "2612.XXXXX",
    archivePrefix = "arXiv",
    primaryClass = "quant-ph",
    month = "12",
    year = "2026"
}

@article{Pollock:2025uem,
    author = "Pollock, Kl{\'e}e and Kroth, Jonathan D. and Riddell, Jonathon and Iadecola, Thomas",
    title = "{Group word dynamics from local random matrix Hamiltonians and beyond}",
    eprint = "2510.23716",
    archivePrefix = "arXiv",
    primaryClass = "cond-mat.stat-mech",
    month = "10",
    year = "2025"
}

@article{voiculescu1986addition,
  title={Addition of certain non-commuting random variables},
  author={Voiculescu, Dan},
  journal={Journal of functional analysis},
  volume={66},
  number={3},
  pages={323--346},
  year={1986},
  publisher={Elsevier}
}

@article{speicher2019lecture,
  title={Lecture Notes on" Free Probability Theory"},
  author={Speicher, Roland},
  journal={arXiv preprint arXiv:1908.08125},
  year={2019}
}

@article{Kim:2025fqw,
    author = "Kim, Keun-Young and Pal, Kuntal",
    title = "{Density of states of quantum systems from free probability theory: a brief overview}",
    eprint = "2512.03850",
    archivePrefix = "arXiv",
    primaryClass = "quant-ph",
    month = "12",
    year = "2025"
}

@article{Pandey:2020tru,
    author = "Pandey, Mohit and Claeys, Pieter W. and Campbell, David K. and Polkovnikov, Anatoli and Sels, Dries",
    title = "{Adiabatic eigenstate deformations as a sensitive probe for quantum chaos}",
    eprint = "2004.05043",
    archivePrefix = "arXiv",
    primaryClass = "quant-ph",
    doi = "10.1103/PhysRevX.10.041017",
    journal = "Phys. Rev. X",
    volume = "10",
    number = "4",
    pages = "041017",
    year = "2020"
}

@article{Collins:2022klx,
    author = "Collins, Benoit and Yin, Zhi and Zhao, Liang and Zhong, Ping",
    title = "{The spectrum of local random Hamiltonians}",
    eprint = "2210.00855",
    archivePrefix = "arXiv",
    primaryClass = "math-ph",
    doi = "10.1088/1751-8121/acb4c8",
    journal = "J. Phys. A",
    volume = "56",
    number = "3",
    pages = "035201",
    year = "2023"
}

@article{Oganesyan,
  title = {Localization of interacting fermions at high temperature},
  author = {Oganesyan, Vadim and Huse, David A.},
  journal = {Phys. Rev. B},
  volume = {75},
  issue = {15},
  pages = {155111},
  numpages = {5},
  year = {2007},
  month = {Apr},
  publisher = {American Physical Society},
  doi = {10.1103/PhysRevB.75.155111},
  url = {https://link.aps.org/doi/10.1103/PhysRevB.75.155111}
}

@article{PhysRevLett.110.084101,
  title = {Distribution of the Ratio of Consecutive Level Spacings in Random Matrix Ensembles},
  author = {Atas, Y. Y. and Bogomolny, E. and Giraud, O. and Roux, G.},
  journal = {Phys. Rev. Lett.},
  volume = {110},
  issue = {8},
  pages = {084101},
  numpages = {5},
  year = {2013},
  month = {Feb},
  publisher = {American Physical Society},
  doi = {10.1103/PhysRevLett.110.084101},
  url = {https://link.aps.org/doi/10.1103/PhysRevLett.110.084101}
}

@article{Guhr:1997ve,
    author = "Guhr, Thomas and Muller-Groeling, Axel and Weidenmuller, Hans A.",
    title = "{Random matrix theories in quantum physics: Common concepts}",
    eprint = "cond-mat/9707301",
    archivePrefix = "arXiv",
    reportNumber = "H-V27-1997",
    doi = "10.1016/S0370-1573(97)00088-4",
    journal = "Phys. Rept.",
    volume = "299",
    pages = "189--425",
    year = "1998"
}

@article{che2019local,
  title={Local spectral statistics of the addition of random matrices},
  author={Che, Ziliang and Landon, Benjamin},
  journal={Probability Theory and Related Fields},
  volume={175},
  number={1},
  pages={579--654},
  year={2019},
  publisher={Springer}
}

@article{cicuta2001phase,
  title={Phase transitions and random matrices},
  author={Cicuta, Giovanni M},
  journal={Random matrix models and their applications},
  volume={40},
  pages={95--109},
  year={2001}
}

@book{rudin,
  title={Real and complex analysis},
  author={Rudin, Walter},
  year={1987},
  publisher={McGraw-Hill Book Company }
}

@article{kolodrubetz2017geometry,
  title={Geometry and non-adiabatic response in quantum and classical systems},
  author={Kolodrubetz, Michael and Sels, Dries and Mehta, Pankaj and Polkovnikov, Anatoli},
  journal={Physics Reports},
  volume={697},
  pages={1--87},
  year={2017},
  publisher={Elsevier}
}

@book{royden1988real,
  title={Real analysis},
  author={Royden, Halsey Lawrence and Fitzpatrick, Patrick},
  volume={32},
  year={1988},
  publisher={Macmillan New York}
}

@article{Nandy:2024evd,
    author = "Nandy, Pratik and Matsoukas-Roubeas, Apollonas S. and Mart{\'\i}nez-Azcona, Pablo and Dymarsky, Anatoly and del Campo, Adolfo",
    title = "{Quantum dynamics in Krylov space: Methods and applications}",
    eprint = "2405.09628",
    archivePrefix = "arXiv",
    primaryClass = "quant-ph",
    reportNumber = "RIKEN-iTHEMS-Report-24",
    doi = "10.1016/j.physrep.2025.05.001",
    journal = "Phys. Rept.",
    volume = "1125-1128",
    pages = "1--82",
    year = "2025"
}

@article{Rabinovici:2025otw,
    author = "Rabinovici, Eliezer and S{\'a}nchez-Garrido, Adri{\'a}n and Shir, Ruth and Sonner, Julian",
    title = "{Krylov Complexity}",
    eprint = "2507.06286",
    archivePrefix = "arXiv",
    primaryClass = "hep-th",
    reportNumber = "CERN-TH-2025-128",
    month = "7",
    year = "2025"
}

@article{Jeong:2026gdc,
    author = "Jeong, Hyun-Sik and Pedraza, Juan F.",
    title = "{Quantum Chaos and Spread of States in Krylov Subspace: A Topical Review}",
    eprint = "2608.26825",
    archivePrefix = "arXiv",
    primaryClass = "hep-th",
    reportNumber = "APCTP Pre2026 - 007, IFT-UAM/CSIC-26-117",
    month = "8",
    year = "2026"
}

@article{Maldacena:2015waa,
    author = "Maldacena, Juan and Shenker, Stephen H. and Stanford, Douglas",
    title = "{A bound on chaos}",
    eprint = "1503.01409",
    archivePrefix = "arXiv",
    primaryClass = "hep-th",
    doi = "10.1007/JHEP08(2016)106",
    journal = "JHEP",
    volume = "08",
    pages = "106",
    year = "2016"
}

@article{Menzler:2026exw,
    author = "Menzler, Heiko Georg and Jha, Rishabh",
    title = "{Krylov Edge Spectroscopy of Symmetry-Protected Topological Phases}",
    eprint = "2609.10676",
    archivePrefix = "arXiv",
    primaryClass = "quant-ph",
    month = "9",
    year = "2026"
}

@book{chihara2011introduction,
  title={An introduction to orthogonal polynomials},
  author={Chihara, Theodore S},
  year={2011},
  publisher={Courier Corporation}
}

@book{szeg1939orthogonal,
  title={Orthogonal polynomials},
  author={Szego, Gabor},
  volume={23},
  year={1939},
  publisher={American Mathematical Soc.}
}

@article{Parker:2018yvk,
    author = "Parker, Daniel E. and Cao, Xiangyu and Avdoshkin, Alexander and Scaffidi, Thomas and Altman, Ehud",
    title = "{A Universal Operator Growth Hypothesis}",
    eprint = "1812.08657",
    archivePrefix = "arXiv",
    primaryClass = "cond-mat.stat-mech",
    doi = "10.1103/PhysRevX.9.041017",
    journal = "Phys. Rev. X",
    volume = "9",
    number = "4",
    pages = "041017",
    year = "2019"
}

@article{geronimo1986orthogonal,
  title={Orthogonal polynomials with asymptotically periodic recurrence coefficients},
  author={Geronimo, JS and Van Assche, Walter},
  journal={Journal of Approximation Theory},
  volume={46},
  number={3},
  pages={251--283},
  year={1986},
  publisher={Elsevier}
}

@article{geronimo1988orthogonal,
  title={Orthogonal polynomials on several intervals via a polynomial mapping},
  author={Geronimo, JS and Van Assche, Walter},
  journal={Transactions of the American Mathematical Society},
  volume={308},
  number={2},
  pages={559--581},
  year={1988}
}

@article{marcellan1999orthogonal,
  title={Orthogonal polynomials and quadratic transformations},
  author={Marcell{\'a}n, Francisco and Petronilho, Jos{\'e}},
  journal={Portugaliae Mathematica},
  volume={56},
  number={1},
  pages={81--114},
  year={1999},
  publisher={Lisboa, Gazeta de matematica [etc.]}
}

@article{aptekarev1986asymptotic,
  title={Asymptotic properties of polynomials orthogonal on a system of contours, and periodic motions of Toda lattices},
  author={Aptekarev, Alexander Ivanovich},
  journal={Mathematics of the USSR-Sbornik},
  volume={53},
  number={1},
  pages={233--260},
  year={1986}
}

@article{barrucand1966cubic,
  title={On cubic transformations of orthogonal polynomials},
  author={Barrucand, Pierre and Dickinson, David},
  journal={Proceedings of the American Mathematical Society},
  volume={17},
  number={4},
  pages={810--814},
  year={1966}
}

@article{bessis1983orthogonality,
  title={Orthogonality properties of iterated polynomial mappings},
  author={Bessis, Daniel and Moussa, Pierre},
  journal={Communications in Mathematical Physics},
  volume={88},
  number={4},
  pages={503--529},
  year={1983},
  publisher={Springer}
}

@article{bessis1988function,
  title={Function weighted measures and orthogonal polynomials on Julia sets},
  author={Bessis, Daniel and Geronimo, JS and Moussa, Pierre},
  journal={Constructive Approximation},
  volume={4},
  number={1},
  pages={157--173},
  year={1988},
  publisher={Springer}
}

@article{peherstorfer1991bernstein,
  title={On Bernstein-Szeg{\"o} orthogonal polynomials on several intervals. II. Orthogonal polynomials with periodic recurrence coefficients},
  author={Peherstorfer, Franz},
  journal={Journal of Approximation Theory},
  volume={64},
  number={2},
  pages={123--161},
  year={1991},
  publisher={Elsevier}
}

@article{peherstorfer1990bernstein,
  title={On Bernstein--Szeg{\"o} orthogonal polynomials on several intervals},
  author={Peherstorfer, Franz},
  journal={SIAM Journal on Mathematical Analysis},
  volume={21},
  number={2},
  pages={461--482},
  year={1990},
  publisher={SIAM}
}

@article{uvarov1969connection,
  title={The connection between systems of polynomials orthogonal with respect to different distribution functions},
  author={Uvarov, Vasilii Borisovich},
  journal={USSR Computational Mathematics and Mathematical Physics},
  volume={9},
  number={6},
  pages={25--36},
  year={1969},
  publisher={Elsevier}
}

@article{Murugan:2026rfa,
    author = "Murugan, Jeff and Van Zyl, Hendrik J. R. and Watanabe, Masataka",
    title = "{Spectral Topology and Universal Krylov Dynamics}",
    eprint = "2608.07258",
    archivePrefix = "arXiv",
    primaryClass = "hep-th",
    month = "8",
    year = "2026"
}

@article{turchi1982band,
  title={Band gaps and asymptotic behaviour of continued fraction coefficients},
  author={Turchi, P and Ducastelle, F and Treglia, G},
  journal={Journal of Physics C: Solid State Physics},
  volume={15},
  number={13},
  pages={2891--2924},
  year={1982}
}

@book{pettifor2012recursion,
  title={The Recursion Method and Its Applications: Proceedings of the Conference, Imperial College, London, England September 13--14, 1984},
  author={Pettifor, David G and Weaire, Denis L},
  year={2012},
  publisher={Springer Science \& Business Media}
}

@article{Muck:2022xfc,
    author = {M\"uck, Wolfgang and Yang, Yi},
    title = "{Krylov complexity and orthogonal polynomials}",
    eprint = "2205.12815",
    archivePrefix = "arXiv",
    primaryClass = "hep-th",
    doi = "10.1016/j.nuclphysb.2022.115948",
    journal = "Nucl. Phys. B",
    volume = "984",
    pages = "115948",
    year = "2022"
}

@article{milovanovic2023symbolic,
  title={Symbolic computation of recurrence coefficients for polynomials orthogonal with respect to the Szeg{\H{o}}-Bernstein weights.},
  author={Milovanovic, Gradimir V},
  journal={Math. Found. Comput.},
  volume={6},
  number={3},
  pages={460--473},
  year={2023}
}

@article{Avdoshkin:2022xuw,
    author = "Avdoshkin, Alexander and Dymarsky, Anatoly and Smolkin, Michael",
    title = "{Krylov complexity in quantum field theory, and beyond}",
    eprint = "2212.14429",
    archivePrefix = "arXiv",
    primaryClass = "hep-th",
    doi = "10.1007/JHEP06(2024)066",
    journal = "JHEP",
    volume = "06",
    pages = "066",
    year = "2024"
}

@article{Camargo:2022rnt,
    author = "Camargo, Hugo A. and Jahnke, Viktor and Kim, Keun-Young and Nishida, Mitsuhiro",
    title = "{Krylov complexity in free and interacting scalar field theories with bounded power spectrum}",
    eprint = "2212.14702",
    archivePrefix = "arXiv",
    primaryClass = "hep-th",
    doi = "10.1007/JHEP05(2023)226",
    journal = "JHEP",
    volume = "05",
    pages = "226",
    year = "2023"
}

@article{Iizuka:2023fba,
    author = "Iizuka, Norihiro and Nishida, Mitsuhiro",
    title = "{Krylov complexity in the IP matrix model. Part II}",
    eprint = "2308.07567",
    archivePrefix = "arXiv",
    primaryClass = "hep-th",
    doi = "10.1007/JHEP11(2023)096",
    journal = "JHEP",
    volume = "11",
    pages = "096",
    year = "2023"
}

@article{Angelinos:2025drf,
    author = "Angelinos, Nikolaos and Chakraborty, Debarghya and Dymarsky, Anatoly",
    title = "{Temperature dependence in Krylov space}",
    eprint = "2508.19233",
    archivePrefix = "arXiv",
    primaryClass = "hep-th",
    doi = "10.1088/1751-8121/ae7167",
    journal = "J. Phys. A",
    volume = "59",
    number = "23",
    pages = "235204",
    year = "2026"
}

@article{Tang:2023ocr,
    author = "Tang, Haifeng",
    title = "{Operator Krylov complexity in random matrix theory}",
    eprint = "2312.17416",
    archivePrefix = "arXiv",
    primaryClass = "hep-th",
    month = "12",
    year = "2023"
}

@article{livan2018introduction,
  title={Introduction to random matrices theory and practice},
  author={Livan, Giacomo and Novaes, Marcel and Vivo, Pierpaolo},
  journal={Monograph Award},
  volume={63},
  number={54},
  pages={914},
  year={2018}
}

@book{voiculescu1992free,
  title={Free random variables},
  author={Voiculescu, Dan V and Dykema, Ken J and Nica, Alexandru},
  volume={1},
  year={1992},
  publisher={American Mathematical Soc.}
}

@book{mingo2017free,
  title={Free probability and random matrices},
  author={Mingo, James A and Speicher, Roland},
  volume={35},
  year={2017},
  publisher={Springer}
}

@book{Potters,
  title={A First Course in Random Matrix Theory},
  author={Potters, Marc and Bouchaud,  Jean-Philippe},
  year={2020},
  publisher={Cambridge University Press}
}

@book{nica2006lectures,
  title={Lectures on the combinatorics of free probability},
  author={Nica, Alexandru and Speicher, Roland},
  volume={13},
  year={2006},
  publisher={Cambridge University Press}
}

@book{haakebook,
  title={Quantum Signatures of Chaos},
  author={Haake, Fritz},
  year={2010},
  publisher={Springer-Verlag Berlin}
}

@article{stockmann2007quantum,
  title={Quantum chaos},
  author={St{\"o}ckmann, Hans-J{\"u}rgen},
  journal={Quantum Chaos},
  year={2007}
}

@article{Zakrzewski:2023jpb,
    author = "Zakrzewski, Jakub",
    title = "{Quantum Chaos and Level Dynamics}",
    eprint = "2302.05934",
    archivePrefix = "arXiv",
    primaryClass = "cond-mat.dis-nn",
    doi = "10.3390/e25030491",
    journal = "Entropy",
    volume = "25",
    number = "3",
    pages = "491",
    year = "2023"
}
\bibliographystyle{JHEP}

\end{document}